%% file: main.tex
\documentclass[11pt]{article}
\usepackage[T1]{fontenc}
\usepackage{lmodern}
\usepackage[letterpaper,margin=1in]{geometry}
\usepackage{amsmath,amssymb,amsthm,booktabs,tabularx,enumitem,microtype,xcolor,float}
\usepackage{tikz,algorithm,algpseudocode}
\makeatletter
\providecommand*{\theHALG@line}{}
\renewcommand*{\theHALG@line}{\thealgorithm.\arabic{ALG@line}}
\makeatother
\newcommand{\AlgLine}[1]{\phantomsection\label{#1}}
\usepackage[colorlinks=true,linkcolor=black,citecolor=black,urlcolor=blue!55!black]{hyperref}
\usepackage{url}
\setlist{topsep=3pt,itemsep=2pt,parsep=0pt,leftmargin=*}
\newtheorem{theorem}{Theorem}
\newtheorem{lemma}{Lemma}
\newtheorem{corollary}{Corollary}
\newtheorem{proposition}{Proposition}

\theoremstyle{definition}
\newtheorem{definition}{Definition}
\theoremstyle{plain}
\input{sections/definitions}
\usepackage[numbers,sort&compress]{natbib}
\graphicspath{{figures/}}
\hypersetup{
  pdftitle={Online Throughput with Equal Slack: Processing Times and Weights},
  pdfauthor={Zheyu Zhou and Xuanze Li},
  pdfkeywords={Online scheduling, throughput maximization, equal slack, restarts}
}
\title{Online Throughput with Equal Slack:\\ Processing Times and Weights}
\author{%
  \begin{tabular}{@{}c@{\hspace{3em}}c@{}}
    Zheyu Zhou & Xuanze Li \\
    \normalfont\small\texttt{zheyu.zhou@mail.utoronto.ca} &
    \normalfont\small\texttt{xuanze.li@mail.utoronto.ca}
  \end{tabular}\\[4pt]
  \normalfont\small Department of Mechanical \& Industrial Engineering, University of Toronto}
\date{}
\begin{document}
\maketitle
\input{sections/abstract}
\begin{center}
\small
\begin{tabular}{@{}l@{\quad}l@{}}
\textbf{Keywords} & Online scheduling, throughput maximization, equal slack, restarts \\
\textbf{MSC 2020} & 68W27, 90B35, 68Q25 \\
\textbf{ACM CCS} & Theory of computation \(\rightarrow\) Online algorithms, Scheduling algorithms
\end{tabular}
\end{center}
\begingroup
\setlength{\intextsep}{7pt plus 2pt minus 2pt}
\setlength{\textfloatsep}{12pt plus 2pt minus 2pt}
\setlength{\abovecaptionskip}{6pt}
\input{sections/intro}
\input{sections/model_setup}
\input{sections/unit_two}
\input{sections/unit_three}
\input{sections/weighted}
\input{sections/ai_disclosure}
\bibliographystyle{plainnat}
\bibliography{refs}
\clearpage
\endgroup
\appendix
\input{sections/two_lengths}

\input{sections/app_pw}
\input{sections/app_ub}
\input{sections/app_regions}

\input{sections/app_weighted}
\end{document}

%% file: sections/definitions.tex
\usetikzlibrary{arrows.meta,calc}
\definecolor{runink}{HTML}{24465A}
\definecolor{runfill}{HTML}{E1EDF1}
\definecolor{cutink}{HTML}{88491E}
\tikzset{
  run/.style={draw=runink,fill=runfill,line width=.55pt},
  tentative/.style={draw=runink,dashed,line width=.65pt,fill=white},
  cut/.style={draw=cutink,densely dashed,line width=.65pt},
  across/.style={-{Stealth[length=1.7mm]},draw=runink,line width=.6pt}
}
\newcommand{\jobslot}[5]{%
  \path[#4] (#1,#3) rectangle (#2,{#3+.43});
  \node at ({(#1+#2)/2},{#3+.215}) {#5};}
\newcommand{\ALG}{\mathrm{ALG}}
\newcommand{\OPT}{\mathrm{OPT}}
\newcommand{\TwoLength}{\textnormal{\textsc{TwoLength}}}
\newcommand{\RaceReserve}{\textnormal{\textsc{RaceReserve}}}
\newcommand{\VisiblePlan}{\textnormal{\textsc{VisiblePlan}}}
\newcommand{\QueueReplace}{\textnormal{\textsc{QueueReplace}}}
\newcommand{\at}{\mathbin{@}}
\newcommand{\SoonerOnly}{\textnormal{\textsc{SoonerOnly}}}
\newcommand{\SoonerOrFarDouble}{\textnormal{\textsc{SoonerOrFarDouble}}}
\newcommand{\DoubleOrSooner}{\textnormal{\textsc{DoubleOrSooner}}}
\newcommand{\EarlyDouble}{\textnormal{\textsc{EarlyDouble}}}
\newcommand{\ExpiringPairOrHeaviest}{\textnormal{\textsc{ExpiringPairOrHeaviest}}}
\newcommand{\WeightJump}{\textnormal{\textsc{WeightJump}}}
\newcommand{\SegmentReset}{\textnormal{\textsc{SegmentReset}}}
\newcommand{\Dclass}{\mathcal D}
\newcommand{\Bclass}{\mathcal B}

%% file: sections/abstract.tex
\begin{abstract}
We study deterministic online throughput scheduling on one machine
when all jobs have the same slack. Each job reveals its length and weight
at release; a job released at time \(r\) may start, or restart from
scratch after an interruption, at any time in \([r,r+H]\), where \(H>0\)
is fixed and known. We maximize the total weight of completed jobs; the
strict ratio is the infimum, over nonempty inputs, of online reward
divided by the offline optimum.

For unit weights, the optimal ratio is exactly \(2/3\) when at most two
distinct lengths occur, even if they are learned only on arrival. An
algorithm knowing only \(H\) also guarantees \(2/3\) for any number of
lengths if every two unequal lengths sum to at least \(H\), and for each
announced menu \(\{x,y,L\}\) with \(0<x<y<H\le L\) and \(x+y\ge H\) the
optimum is \(2/3\). Conversely, for each \(H>0\) a fixed menu of three
lengths with at most six jobs per input rules out any ratio above \(3/5\)
for unrestricted lengths. With the \(1/2\) guarantee of shortest remaining
processing time, the optimal ratio lies in \([1/2,3/5]\). Families of announced three-length menus have optimal ratio
exactly \(3/5\). Both menu results hold even if every listed
length must occur.

For D-benevolent weights, given by one positive nonincreasing function
of length per input, the worst case ranges over functions and jobs. With unrestricted lengths the optimum is \(1/4\). For
each target above \(1/4\), one function, fixed and announced before the
algorithm is chosen, makes every algorithm fall short of the target on
some input that uses it. When all lengths are at
most \(\kappa H\), we determine the exact ratios of two algorithms, one
for \(0<\kappa\le1\) and one for \(\kappa>1\); the resulting guarantee
exceeds \(1/4\) for every finite cap, and at \(\kappa=2\) the second
algorithm has ratio \(3/10\). For equal lengths and arbitrary
positive weights, a nonpreemptive algorithm guarantees \(1/2\) whenever
the common length is at most \(H\).
\end{abstract}

%% file: sections/intro.tex
\section{Introduction}\label{sec:intro}

Consider a single machine that receives jobs over time. Each job reveals
its processing time, which we call its \emph{length}, when it is released,
and it may start at any time within a window of length \(H\) after its
release. An interruption erases all progress, but the job can start again
from scratch as long as its original window is still open. How much of
the offline optimum can a deterministic online algorithm earn when every
job has the same slack \(H\)? For each fixed, known \(H>0\) we compare the
online reward with the offline optimum on every nonempty input, with
no additive loss unless stated otherwise.

With rational input data, offline equal-slack throughput is polynomial-time
solvable for unit weights and weakly NP-hard for arbitrary weights~\cite[Thm.~1]{bohm-megow-schloter}. Online, shortest remaining processing
time (SRPT) guarantees \(1/2\) with unit weights even when slacks differ
between jobs~\cite[Thms.~1 and~3]{hoogeveen-potts-woeginger}. The matching
upper bound, however, begins with two jobs of different slacks, so it
leaves open whether equal slack permits a better guarantee.

\paragraph{Our results.}
Table~\ref{tab:front-results} summarizes our results for unit
weights, and Table~\ref{w:overview} in Section~\ref{w:section} those for
weighted jobs. Both tables separate guarantees of specific algorithms from
upper bounds that hold for every deterministic algorithm.

Our main positive result for unit weights concerns inputs with at most two
distinct lengths, which the algorithm learns only as jobs arrive: the
optimal ratio is exactly \(2/3\) (Theorem~\ref{front:two}). The same
guarantee holds for arbitrarily many lengths as long as any two unequal
lengths sum to at least \(H\) (Theorem~\ref{front:pair}). In particular,
if all lengths are at least \(2H/3\), the strict and asymptotic optima are
both \(2/3\) (Corollary~\ref{front:threshold}).

Our main negative result is an upper bound of \(3/5\) for every
deterministic algorithm. For each \(H>0\), an adversary tree known to the
algorithm in advance, with three possible lengths and at most six jobs
per leaf, caps the strict ratio at
\(3/5\) for at most three lengths, and hence for unrestricted inputs
(Theorem~\ref{front:fork}). Separated copies give the same asymptotic cap
(Appendix~\ref{ub:six-construction}). Together with the guarantee \(1/2\)
of SRPT, the optimal strict ratio for unrestricted lengths therefore lies
in \([1/2,3/5]\). The answer can depend on the slack alone: for the
announced lengths \(\{8,12,39\}\) the optimum is \(2/3\) at \(H=20\) but
\(3/5\) at \(H=25\), even if all three lengths must occur
(Theorems~\ref{front:pair} and~\ref{front:fork}). For three lengths we
also give \(3/5\) guarantees on several parameter regions
(Theorems~\ref{front:y}--\ref{front:short}). Finally, algorithms that
target a fixed fraction \(\beta\in(1/2,2/3]\) of the offline optimum of
the jobs revealed so far are held to \(4/7\) with three lengths
(Proposition~\ref{front:quota}).

For weighted jobs we study D-benevolent weights, where each input assigns
weights through one positive nonincreasing function of length, and the
worst case ranges over both the function and the jobs. With unrestricted
lengths the optimal ratio is exactly \(1/4\). The upper bound holds even
if, for each target above \(1/4\), a single function is fixed and announced
before the algorithm is chosen (Theorem~\ref{w:baseline}). When all lengths
are at most \(\kappa H\), we determine the exact ratios of two algorithms,
one for \(0<\kappa\le1\) and one for \(\kappa>1\)
(Theorems~\ref{w:short} and~\ref{w:finite}). Both exceed \(1/4\) for every
finite cap (Corollary~\ref{w:limit}). For equal lengths at most \(H\) and
arbitrary weights, a nonpreemptive algorithm guarantees \(1/2\)
(Theorem~\ref{w:equal}).

Numbers in parentheses in Tables~\ref{tab:front-results}
and~\ref{w:overview} refer to algorithms. Briefly, \TwoLength{} replays
its earlier decisions once a second length appears, \RaceReserve{} can
reserve a pair of jobs, \VisiblePlan{} replans after short completions,
and \QueueReplace{} shortens waiting reservations.

\begin{table}[tbp]
\centering\small
\begin{tabularx}{\linewidth}{@{}X l p{.28\linewidth}@{}}
\toprule
Inputs at fixed \(H\) & Guarantee and algorithm & Upper bound and scope \\
\midrule
At most two hidden lengths, \(\mathcal I_2\) & \(2/3\), \TwoLength{} (\ref{alg:two}) & Exact for the class \\
Pairwise sums, \(\mathcal P\) & \(2/3\), \RaceReserve{} (\ref{alg:race}) & Exact for the class \\
Announced \(M=\{x,y,L\}\), \(0<x<y<H\le L\), \(x+y\ge H\)
& \(2/3\), \RaceReserve{} (\ref{alg:race}) & Exact on each menu \\
Announced F1--F3 menus (Thm.~\ref{front:fork}) & \(3/5\), \VisiblePlan{} (\ref{alg:visible}) & Exact on each menu \\
Two short lengths in Y, arbitrary long lengths
& \(3/5\), \VisiblePlan{} (\ref{alg:visible}) & Exact for the whole class \\
Two short lengths in Z passing a test in Thm.~\ref{front:z}, arbitrary long lengths
& \(3/5\), \VisiblePlan{} (\ref{alg:visible}) & Lower bound only in this row \\
Three short lengths, \(z\le2x\)
& \(3/5\), \QueueReplace{} (\ref{alg:queue}) & Lower bound only in this row \\
At most three hidden lengths, \(\mathcal I_3\)
& \(1/2\), SRPT\textsuperscript{a} & \(\rho^*_3\le3/5\) for the class \\
\bottomrule
\end{tabularx}
\caption{Strict deterministic bounds for unit weights at fixed \(H>0\).
The class \(\mathcal P\) has value \(2/3\). The per-menu value holds for
every \(M=\{x,y,L\}\) with \(0<x<y<H\le L\) and \(x+y\ge H\), including the
boundary shared by P and Y. For these menus and for F1--F3, the values
remain valid when every length must occur. Menu F1 also gives the class
upper bound for Y and for its union with the certified part of Z.
\textsuperscript{a}Shortest remaining processing time~\cite[Thm.~1]{hoogeveen-potts-woeginger}.}
\label{tab:front-results}
\end{table}

\paragraph{Techniques.}
Our unit-weight guarantees compare the online schedule with an offline
schedule one group of online completions at a time: exchange arguments
bound how many jobs the offline schedule loses per group. Our weighted
guarantees charge each offline start to an online attempt. Several of our
upper bounds use a common release history on which the algorithm must
commit to an action before it can tell which of two continuations follows.

\paragraph{Related work.}
For unit weights, equal lengths and arbitrary deadlines, the optimal
deterministic ratio with restarts is \(2/3\), also in continuous time~\cite[Sec.~2, Thms.~4.2 and~4.4]{chrobak-jawor-sgall-tichy}.
Goldwasser studies nonpreemptive utilization for two lengths under
a relative slack condition~\cite[Sec.~2 and Table~2]{goldwasser-patience}.
Under permanent revocation an interrupted job is lost for good. For unit
weights, at most \(k\) lengths and arbitrary individual slacks, the optimal
deterministic ratio in that model is \(1/(k+1)\)~\cite[Thms.~1 and~3, Cor.~4]{borodin-he-mottu}.
Table~\ref{w:comparison} in Appendix~\ref{w:transfers} compares weighted
results with restarts across slack assumptions.

\paragraph{Organization.}
Section~\ref{sec:model} defines the model. Section~\ref{sec:unit-two}
treats two hidden lengths and pairwise sums, Section~\ref{sec:unit-three}
presents the \(3/5\) upper bound and the three-length menus, and
Section~\ref{w:section} turns to weighted jobs. The appendices contain
the full proofs.

%% file: sections/model_setup.tex
\section{Model and problem setup}\label{sec:model}

\subsection{Jobs in the real-time model with restarts}

We work in continuous time with preemption and restarts~\cite[Sec.~1]{hoogeveen-potts-woeginger}. A finite input \(I\), possibly
empty, arrives at a single machine. Job \(J_j\) has release time
\(r_j\ge0\), processing time \(p_j>0\), which we call its \emph{length},
deadline \(d_j\), slack \(d_j-r_j-p_j\) and latest start
\(\ell_j=d_j-p_j\). Jobs have unit weight unless weights are specified.
With common slack \(H>0\),
\[
  d_j = r_j+p_j+H, \qquad \ell_j = r_j+H.
\]
By default the algorithm knows only \(H\) in advance. It learns \(p_j\),
and hence \(d_j\) and \(\ell_j\), when \(J_j\) is released. When we compare
with individual nonnegative slacks, each job also reveals its deadline at
release. The algorithm is told neither the number of jobs nor when the
input ends.

\begin{figure}[tbp]
\centering
\input{figures/model.tex}
\caption{The real-time model with restarts for a single job \(J_j\).
The dashed attempt is interrupted in \([r_j,\ell_j]\) and its progress
is lost. The restart begins within the window and runs for all
\(p_j\) units, finishing before the deadline \(d_j=\ell_j+p_j\).}
\label{fig:model}
\end{figure}
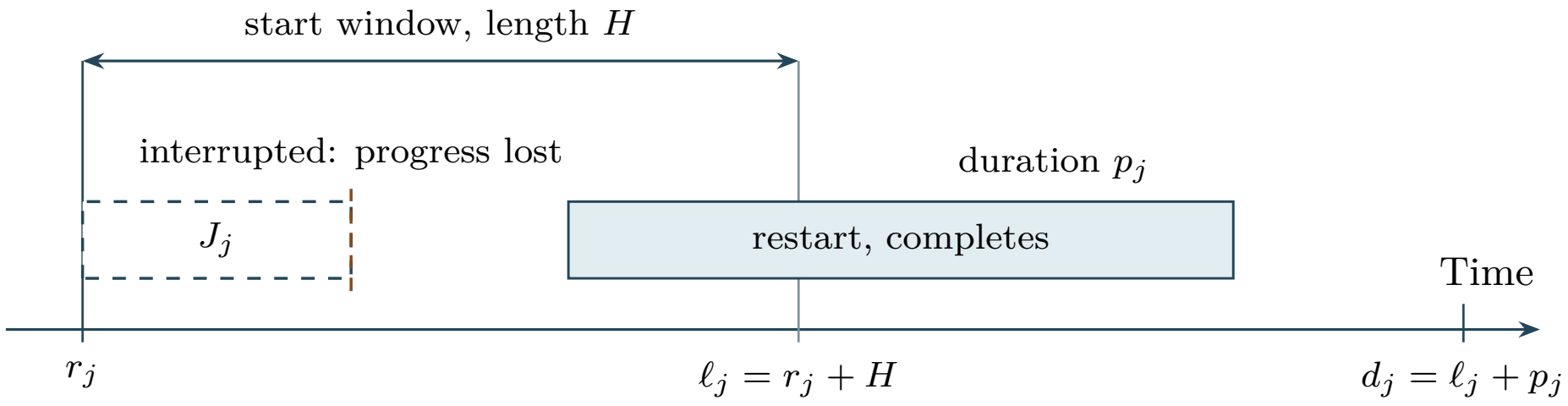

\paragraph{Attempts, interruptions and restarts.}
The machine is either idle or working on one job. Each attempt on \(J_j\)
must start in the closed window \([r_j,\ell_j]\), but it may run past
\(\ell_j\). An attempt started at \(t\) succeeds after uninterrupted work
on \([t,t+p_j)\) and then finishes by \(d_j\). An interruption erases all
progress, and the job can restart from scratch while the current time is
still in its original start window (Figure~\ref{fig:model}). Each job
identity earns at most one completion.

\paragraph{Simultaneous events.}
When several events occur at the same time \(t\), we first credit any
completion at \(t\), then reveal the whole batch released at \(t\), and
only then let the algorithm decide. Each job carries a globally unique
index, revealed with its batch; the index does not depend on future
releases and stays fixed across attempts. Unspecified ties are broken by
earlier release and then by smaller original index. A job is
\emph{startable} at time \(t\) if it is released, unfinished and
\(t\le\ell_j\). The \emph{incumbent} is the job currently running, and
it is never counted among the waiting jobs. We write \(F\) for the
projected finish of a job: the start of its current attempt plus \(p_j\)
for the incumbent, and \(t+p_j\) for a fresh start at \(t\).

\subsection{Online algorithms and the offline optimum}

The machine starts empty. At every real time a deterministic online
algorithm either runs a job or idles. Its decisions may depend only on
\(H\), the history revealed so far, its own state and any information
explicitly announced in advance. We write \(\ALG(I)\) for the number of
jobs it completes on \(I\). Every guarantee in this paper covers every
fixed \(H>0\) and every finite input of the stated class, including all
batches and ties. Local arguments apply at every reachable state that
satisfies their hypotheses. Comparisons with individual slacks use the
same event order.

We write \(\OPT(I)\) for the maximum number of jobs that can be completed
when \(I\) is known in advance. The successful attempts of any schedule
form a feasible nonpreemptive schedule of the same value, so \(\OPT(I)\)
is attained without restarts and \(\ALG(I)\le\OPT(I)\). Both values are
zero on the empty input. On a nonempty input at least one job can start
at its release, so \(\OPT(I)>0\).

\subsection{Competitive ratio}

We measure the fraction of the offline optimum that an online algorithm
earns, with targets \(\rho\in(0,1]\) as in~\cite[Eq.~(1)]{hoogeveen-potts-woeginger}.

\begin{definition}\label{def:ratio}
Let \(\mathcal I\) be an instance class containing a nonempty input.
A deterministic online algorithm \(\ALG\) is
\emph{asymptotically \(\rho\)-competitive} on \(\mathcal I\) if there
is a constant \(b\ge0\), independent of the input, such that
\[
  \ALG(I) \;\ge\; \rho\,\OPT(I)-b \qquad \text{for every } I\in\mathcal I.
\]
It is \emph{strictly \(\rho\)-competitive} if this holds with \(b=0\).
Its \emph{strict competitive ratio} on \(\mathcal I\) is
\[
  \rho(\ALG;\mathcal I) =
  \inf_{\substack{I\in\mathcal I\\ \OPT(I)>0}}
  \frac{\ALG(I)}{\OPT(I)} \in[0,1].
\]
The \emph{optimal strict competitive ratio} is
\(\rho^*(\mathcal I)=\sup_{\ALG}\rho(\ALG;\mathcal I)\), where the
supremum ranges over the deterministic online algorithms.
The asymptotic ratio of an algorithm is the supremum in \([0,1]\)
of the factors it guarantees with some such \(b\). The optimal
asymptotic ratio is the supremum of these ratios over deterministic
online algorithms.
\end{definition}

All bounds are strict unless explicitly called asymptotic. Each of our
strict guarantees uses a single algorithm on the whole class. A strict
upper bound \(\beta\) means that for each algorithm and each
\(\beta'>\beta\) there is a finite input with
\(\ALG(I)<\beta'\OPT(I)\). Because the algorithm is deterministic, we can
simulate it on each prefix before choosing a continuation.

Our upper bounds use forks and trees. A \emph{fork} consists of alternative
continuations of a common release history, and a \emph{leaf} is a
complete input. When arrivals stop, later completions still count. In a
\emph{public tree} the algorithm may know the entire finite tree before
play begins, and only the batches it observes distinguish the leaves.
The \emph{value} of a tree is the supremum, over such algorithms, of their
minimum ratio over the nonempty leaves. For each target, our public upper
bounds have the quantifier order \(\exists T\,\forall\ALG\,\exists I\in T\).
A tree can bound the optimum of a class without determining it. Upper
bounds cited from other work hold in the usual deterministic sense, with
a bad input for each algorithm, and need not come from public trees.

Scaling releases, lengths and \(H\) by a common factor \(c>0\) maps each
feasible schedule to one with the same number of completions. It also
turns any deterministic online algorithm into one for the scaled inputs,
which simulates the original decisions in the original time units. Hence
the optimal ratios are invariant under uniform scaling. In particular,
\(\rho^*_{cH}(cM)=\rho^*_H(M)\) for \(c>0\), where \(\rho^*_H(M)\) is the
optimum for slack \(H\) and the announced menu \(M\) of
Definition~\ref{def:classes}.

\subsection{The instance classes we study}\label{sec:classes}

Fix the known slack \(H>0\). A length is \emph{short} if it is less than
\(H\) and \emph{long} otherwise. A \emph{menu} \(M\) is a nonempty finite
set of positive lengths.

\begin{definition}\label{def:classes}
\leavevmode
\begin{enumerate}
\item \emph{Hidden lengths.} For each fixed integer \(k\ge1\), let
\(\mathcal I_k\) contain all inputs with at most \(k\) distinct lengths.
An algorithm can be designed for this class. It receives only \(H\)
in advance, with neither the number of lengths nor their values
announced. Write \(\rho^*_k=\rho^*(\mathcal I_k)\).
\item \emph{Announced menus.} Let \(\mathcal I_{H,M}\) contain all
inputs of slack \(H\) whose lengths belong to \(M\).
Let \(\mathcal I^{=}_{H,M}\subseteq\mathcal I_{H,M}\) additionally
require every length of \(M\) to occur. The algorithm knows \(M\)
in both classes. With \(H\) fixed, write \(\mathcal I_M\) and
\(\mathcal I^{=}_M\), and put
\(\rho^*(M)=\rho^*_H(M)=\rho^*(\mathcal I_M)\).
\item \emph{Pairwise sums.} Let \(\mathcal P\) be the class of
inputs in which any two unequal lengths sum to at least \(H\).
The number of distinct lengths is unrestricted. Only \(H\) is
announced.
\end{enumerate}
\end{definition}

An algorithm for \(\mathcal I_k\) works on every announced menu with at
most \(k\) lengths, even if it ignores the announcement. Hence
\[
  \rho^*_k \;\le\; \inf_{0<|M|\le k}\rho^*(M).
\]
With a single length, the first-in, first-out algorithm (FIFO) starts the
oldest startable job whenever the machine is free and runs it to
completion. FIFO is optimal (Lemma~\ref{le:fifo}), so \(\rho^*_1=1\).
For the unrestricted class \(\mathcal I_\infty\) we write
\(\rho^*(\mathcal I_\infty)\) for the optimal strict ratio. SRPT guarantees
\(1/2\) here~\cite[Thm.~1]{hoogeveen-potts-woeginger}. At each batch or
completion it finds a shortest startable waiting job. If there is none,
it keeps its current action. If the machine is idle, it starts that job;
otherwise it switches exactly when that job's full length is less than
the incumbent's remaining work. With the stated tie rule, SRPT is optimal
on menus whose lengths are all long (Lemma~\ref{le:long}).

The slack matters even when the menu is announced. For
\(M=\{8,12,39\}\), \(\rho^*_{20}(M)=2/3\) by Theorem~\ref{front:pair},
while \(\rho^*_{25}(M)=3/5\) by Theorem~\ref{front:fork} (family F1).
Both values remain valid when every length must occur.

\paragraph{Parameters for short lengths.}
For two short lengths \(0<x<y<H\) together with one or more long lengths,
write \(r=y/x\) and \(h=H/x\), and divide the parameter plane into three
regions:
\[
\begin{array}{@{}ll@{}}
  \mathrm{P}: & x+y\ge H,\\
  \mathrm{Y}: & x+y\le H \text{ and } y\le 2x,\\
  \mathrm{Z}: & x+y<H \text{ and } y>2x.
\end{array}
\]
Region P is the pairwise-sum condition. Regions P and Y share the
boundary \(x+y=H,\ y\le2x\). The exact per-menu result in P
(Theorem~\ref{front:pair}) concerns two short lengths and \emph{one}
long length. For three short lengths \(x<y<z<H\), we write \(R=z/x\).

%% file: figures/model.tex
\begin{tikzpicture}[x=1mm,y=1mm,font=\fontsize{8}{10}\selectfont,inner sep=1.2pt]
  \def\Release{14}
  \def\Latest{70}
  \def\Deadline{122}
  \def\Interrupt{35}
  \def\Restart{52}
  \def\Finish{104}

  \draw[across,{Stealth[length=1.7mm]}-{Stealth[length=1.7mm]}]
    (\Release,31) -- (\Latest,31)
    node[midway,above=1mm] {start window, length $H$};
  \draw[across] (8,10) -- (128,10);
  \node[anchor=south east,font=\fontsize{9}{11}\selectfont] at (128,13) {Time};
  \draw[draw=runink,line width=.5pt] (\Release,9)--(\Release,31);
  \draw[draw=runink!60,line width=.5pt] (\Latest,9)--(\Latest,14)
    (\Latest,20)--(\Latest,31);
  \draw[draw=runink,line width=.5pt] (\Deadline,9)--(\Deadline,12);
  \node[below=1mm] at (\Release,9) {$r_j$};
  \node[below=1mm] at (\Latest,9) {$\ell_j=r_j+H$};
  \node[below=1mm] at (\Deadline,9) {$d_j=\ell_j+p_j$};

  \path[tentative] (\Release,14) rectangle (\Interrupt,20);
  \node at ({(\Release+\Interrupt)/2},17) {$J_j$};
  \draw[cut] (\Interrupt,13) -- (\Interrupt,21);
  \node[above=1mm] at (\Interrupt,21) {interrupted: progress lost};
  \path[run] (\Restart,14) rectangle (\Finish,20);
  \node at ({(\Restart+\Finish)/2},17) {restart, completes};
  \node[above=1mm] at (90,20) {duration $p_j$};

  \pgfresetboundingbox
  \path[use as bounding box] (0,0) rectangle (136,40);
\end{tikzpicture}%

%% file: sections/unit_two.tex
\section{Two hidden lengths and pairwise sums}\label{sec:unit-two}

This section presents the exact value \(2/3\) for two hidden lengths and
its extension to pairwise sums. Appendices~\ref{sec:two}
and~\ref{pw:section} contain the proofs.

\subsection{Two hidden lengths}\label{sec:front-two}

\TwoLength{} (Algorithm~\ref{alg:two}) needs only \(H\) in advance. It
runs FIFO until the input reveals a second length. It then selects one
of three algorithms according to the two lengths \(s<L\) and replays the
history under that algorithm. The replay is consistent because all three
algorithms execute FIFO while only one length is present: no fresh job
can finish sooner or shorten a slot, and skipped jobs expire before FIFO
reaches them. The replay therefore recovers the same incumbent and start
time (Lemma~\ref{le:fifo}).
\begin{algorithm}[H]
\small\caption{\TwoLength{} (outline with subroutines in Appendix~\ref{sec:two})}\label{alg:two}
\begin{algorithmic}[1]
\State Use FIFO until the revealed prefix first contains two lengths
\State At that batch time \(T\), select the algorithm for \(s<L\)
\Statex \quad If \(s\ge H\), use SRPT (\ref{alg:earliest})
\Statex \quad If \(s<H,\ 2L\le3s\), reserve a feasible pair (\ref{alg:near})
\Statex \quad If \(s<H,\ 2L>3s\), group shorter and longer jobs (\ref{alg:separated})
\State Replay only events strictly before \(T\) under the selected algorithm to \(T^-\)\AlgLine{alg:two:replay}
\State Keep the actual attempt and its start time. Apply the completion and batch at \(T\) just once
\State Continue with the selected algorithm
\end{algorithmic}
\end{algorithm}

\begin{theorem}\label{front:two}
For every \(H>0\), \TwoLength{} is strictly \(\tfrac23\)-competitive on \(\mathcal I_2\).
The optimal strict competitive ratio is \(\rho^*_2=2/3\).
\end{theorem}

\begin{samepage}
For example, let \(H=5\) and start a length-\(6\) job at time \(0\).
When a length-\(3\) job arrives at time \(2\), the lengths satisfy
\(2L>3s\), so \TwoLength{} selects grouping. The replay keeps the two
units of work already done, so the first job finishes at \(6\) and the
second runs from \(6\) to \(9\), starting before its latest start \(7\).
In the proof, each group with two online completions costs at most three
offline jobs. The matching upper bound uses a different pair of lengths,
with both lengths present on each leaf (Theorem~\ref{ub:two}).\par
\end{samepage}

\subsection{Pairwise sums and long lengths}\label{sec:front-pair}

In \(\mathcal P\) at most one \emph{low} length \(x<H/2\) can occur,
since two unequal low lengths would sum to less than \(H\). \RaceReserve{}
(Algorithm~\ref{alg:race}) works in groups, each ending with one or two
online completions. Within a group it races for the earliest finish. It
may first run a longer job when the leader can still start after it, and
it cancels this reservation in favor of two low jobs when a feasibility
test succeeds. The algorithm records all short lengths, even while
committed to a job. At each group end it reconsiders all unfinished jobs,
and it waits if none can start.
\begin{algorithm}[tbp]
\small\caption{\RaceReserve{} (outline with full algorithm in Appendix~\ref{pw:section})}\label{alg:race}
\begin{algorithmic}[1]
\State \textbf{Race.} At group start or a batch during an uncommitted race, rank the incumbent and startable
\Statex \quad waiting jobs by \(F\), favoring the incumbent on ties. Let \(g\) lead with finish \(f\)
\State If \(f<\ell_g\), seek the first longer \(J\) with \(F_J\le\ell_g\). If found, run \(J\) and store \(g,f,\tau=t,C=F_J\)
\State Without a reservation run \(g\), committing if low. Its completion ends the group
\State \textbf{Cancel.} At \(b=\tau\) and each later batch \(b<C\), test for a pair if \(x\) is known and
\Statex \quad either the short lengths seen are exactly \(\{x\}\) or \(b+x<C\). Otherwise keep \(J\)
\State \quad Test the oldest low startable at \(b\), then the oldest other known low startable at \(b+x\)
\State \quad If both exist, run them at \(b,b+x\) and end the group. Otherwise keep \(J\)
\State \textbf{Keep.} At \(C\) minimize \(r_j+p_j\) over \(\tau<r_j\le C\) with \(r_j+p_j<f\). Use \(j=g\) if none
\State Let \(F_*\) be this minimum (or \(f\) for \(g\)) and \(E_0=C+p_j\)
\State At \(C\) before dispatch and at later arrivals while running \(j\), if \(x\) is known,
\State \quad \(x<p_j<H\) and \(E_0>F_*+2x\), set \(R=E_0-2x\) and check as follows
\State \qquad Check once at \(C\) even if \(R\le C\), then only at arrivals \(C<t<R\)
\State \qquad If any low \(i\) with \(r_i<R\) is startable, start the oldest such job and finish it
\State Otherwise start or continue \(j\). End the group at the second completion
\end{algorithmic}
\end{algorithm}

\begin{samepage}
\begin{theorem}[Pairwise sums]\label{front:pair}
\RaceReserve{}, given only \(H\), is strictly \(\tfrac23\)-competitive
on \(\mathcal P\). For every announced menu
\(M=\{x,y,L\}\) with \(0<x<y<H\le L\) and \(x+y\ge H\), \(\rho^*(M)=\rho^*(\mathcal I^{=}_M)=\tfrac23\).
\end{theorem}

The proof maintains a feasible offline schedule of the remaining jobs
that excludes every job already credited online. A group with one online
completion removes at most one job from it, and a group with two
completions removes at most three, which gives \(2/3\). For the matching
bound on the menu, an isolated length-\(x\) job followed by \(N\)
separated forks on \(y\) and \(L\) forces every length to occur and gives
a ratio of at most \((1+2N)/(1+3N)\).
\par
\end{samepage}

\begin{corollary}\label{front:threshold}
Fix \(H>0\). On the class of all finite unit-weight inputs with
\(p_j\ge 2H/3\) for every job, the optimal deterministic strict and
asymptotic ratios are both \(2/3\). Only \(H\) is given in advance,
and the number of distinct processing times is unrestricted.
\end{corollary}
The guarantee follows from Theorem~\ref{front:pair}, since any two
unequal lengths of at least \(2H/3\) sum to more than \(H\).
Appendix~\ref{pw:threshold} gives the matching fork and its repetition.

%% file: sections/unit_three.tex
\section{The \texorpdfstring{\(3/5\)}{3/5} upper bound and three-length menus}\label{sec:unit-three}

This section shows that no deterministic algorithm can guarantee more than
\(3/5\), determines several announced three-length menus of value exactly
\(3/5\), gives \(3/5\) guarantees on regions of short lengths, and
identifies a limitation of quota rules. Appendices~\ref{ub:section}
and~\ref{app:regions} contain the proofs.

\subsection{A six-job fork and exact menus}\label{sec:front-fork}

\begin{theorem}\label{front:fork}
For every \(H>0\), there is a public tree on a fixed three-length menu,
with at most six jobs per leaf, on which each deterministic algorithm has
\(\ALG(I)\le\tfrac35\,\OPT(I)\) on some leaf \(I\).
For each of the following families, the announced menu
\(M=\{x,y,L\}\), with \(0<x<y<H\le L\), satisfies
\(\rho^*(M)=\rho^*(\mathcal I^{=}_M)=\tfrac35\).
\[
\begin{array}{@{}ll@{}}
\mathrm{F1} & y=3x/2,\quad 4H/13<x<H/3,\quad L>2H-2x,\\
\mathrm{F2} & H/3<x<y,\quad x+y<H,\quad L>H+x,\\
\mathrm{F3} & 5x/3<y<2x,\quad 3x<H<(5x+y)/2,\quad L>2H-2x.
\end{array}
\]
\end{theorem}

\begin{figure}[!htb]
\centering
\input{figures/fork31.tex}
\caption{Offline optima \(2,5,5\) on the F3 fork for \(H=31\)
(Theorem~\ref{front:fork}). Jobs \(A,B,C,D\) have lengths \(46,17,17,10\).
Here \(r_J\) gives the release, \(J\at s\) the start, and \(\ell_J\)
the latest start. Early and Late require incompatible online actions
on \((33,34)\) to beat \(3/5\) after winning Stop.}
\label{fig:front-fork}
\end{figure}
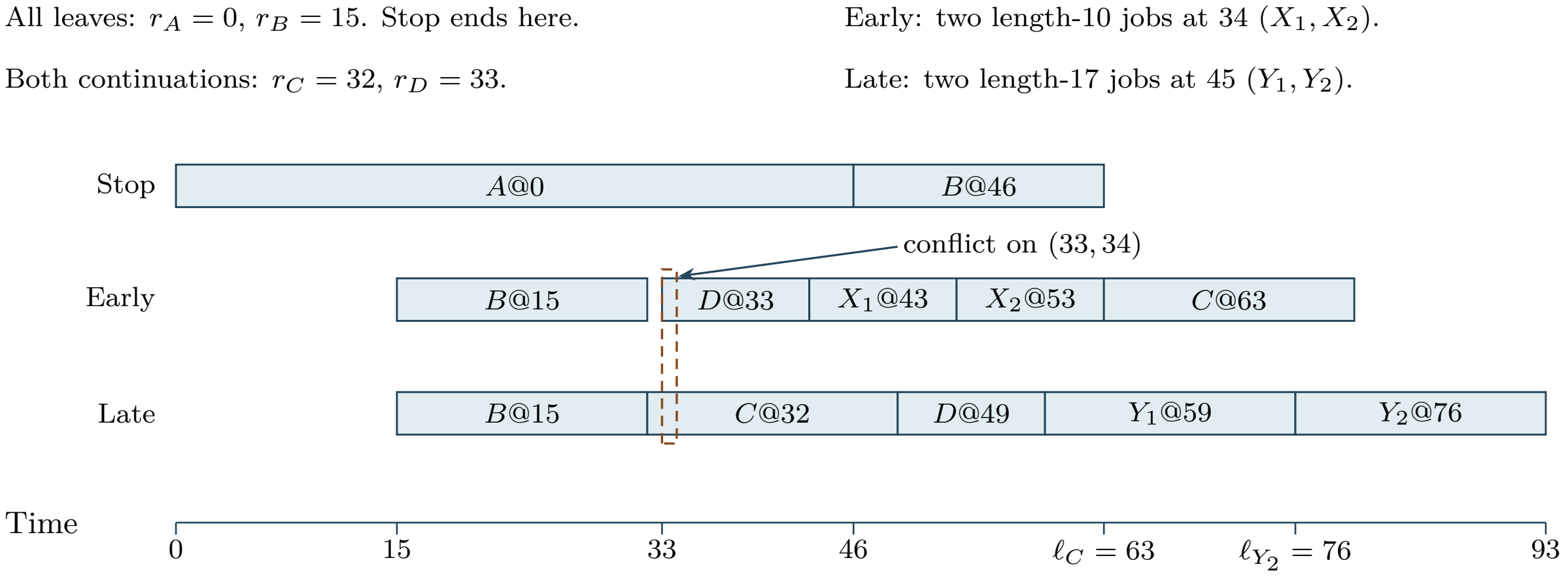

Figure~\ref{fig:front-fork} shows the idea. To beat \(3/5\) on the Stop
leaf, the algorithm must complete both jobs. Since \(15+17>31=\ell_A\) and
\(\ell_B=46\), this forces \(A\) to run from time \(0\) until the common
reveal at \(32\), which is too late to restart it.

On each continuation the algorithm then needs four completions. On Early,
completing \(A\) delays the start of a third short job until at least
\(46+20>65\). Without \(A\), a length-\(17\) job among the first three
pushes the fourth start to \(32+17+20>65\) or later. Hence all three
length-\(10\) jobs must precede a length-\(17\) job starting by \(63\),
which forces \(D\) to start at \(33\). On Late, four short jobs must start
by \(76\), so the first must start by \(76-17-17-10=32\). That job is
\(B\) or \(C\), and it runs until at least \(49\). Hence Late needs \(A\),
\(B\) or \(C\) running on \((33,34)\), before the two histories differ.
No algorithm can meet both requirements, so it scores at most \(3/5\) on
one of the three leaves.

Scaling and repeating the \(H=25\) fork of Theorem~\ref{ub:six} gives the
strict and asymptotic \(3/5\) caps on \(\mathcal I_3\) and
\(\mathcal I_\infty\), with at most six jobs per block. The proof for the
families (Theorem~\ref{ub:families}) allows seven jobs on the Early leaf
of F2 and also covers inputs in which every length must occur.
Theorem~\ref{front:y} supplies the matching \(3/5\) guarantee on F1--F3.

\subsection{Guarantees for three-length regions}\label{sec:front-regions}

For two short lengths in region Y we use \VisiblePlan{}
(Algorithm~\ref{alg:visible} in Appendix~\ref{y:section}). While it runs
a long job, it may let one short job wait. A second startable short job
starts a short phase, in which the algorithm plans a sequence of short
jobs but commits only to the first job of each plan.

\begin{samepage}
\begin{theorem}\label{front:y}
Suppose every short job has length in \(\{x,y\}\), with
\(0<x<y<H\), \(x+y\le H\) and \(y\le2x\). All other lengths may be
arbitrary values at least \(H\). \VisiblePlan{}, given only \(H\),
is strictly \(\tfrac35\)-competitive on this class.
\end{theorem}

The machine finishes every short job it starts. For each short arrival,
the proof recomputes a virtual continuation after the locked prefix and
counts the number \(s\) of length-\(x\) positions among the completed
jobs, the running job and the best visible suffix. If a new length-\(x\)
job leaves \(s\) unchanged, every waiting position already has length
\(x\), since otherwise the newcomer could replace a longer job. This
restricts the offline starts that the proof must count
(Appendix~\ref{y:section}).
\par
\end{samepage}

\begin{samepage}
\begin{theorem}\label{front:z}
In Z, let \(r=y/x>2\), \(h=H/x>r+1\), and let the remaining
lengths be arbitrary values at least \(H\). Given only \(H\),
\VisiblePlan{} is strictly \(\tfrac35\)-competitive for \(2<r<5\)
if any one of the band, quadratic or finite tests in
Theorem~\ref{z:main} holds. For every fixed \(2<r<5\), sufficiently
large \(h\) suffices. For every fixed menu
\(\{x,y,L\}\) in Z with \(r\ge5\), there is an input \(I\) on which
its score satisfies \(\ALG(I)<\tfrac35\,\OPT(I)\).
\end{theorem}

Theorem~\ref{z:main} in Appendix~\ref{z:section} states the band,
quadratic and finite tests in full. For example, the bands in
Table~\ref{z:table} certify every \(2<r\le4\) with \(h\ge r+50\), and
Figure~\ref{z:region} compares the three tests across Z.
\par
\end{samepage}

\begin{figure}[tbp]
\centering\small
\begin{tikzpicture}
\node[inner sep=0,anchor=south west] at (0,0) {\includegraphics{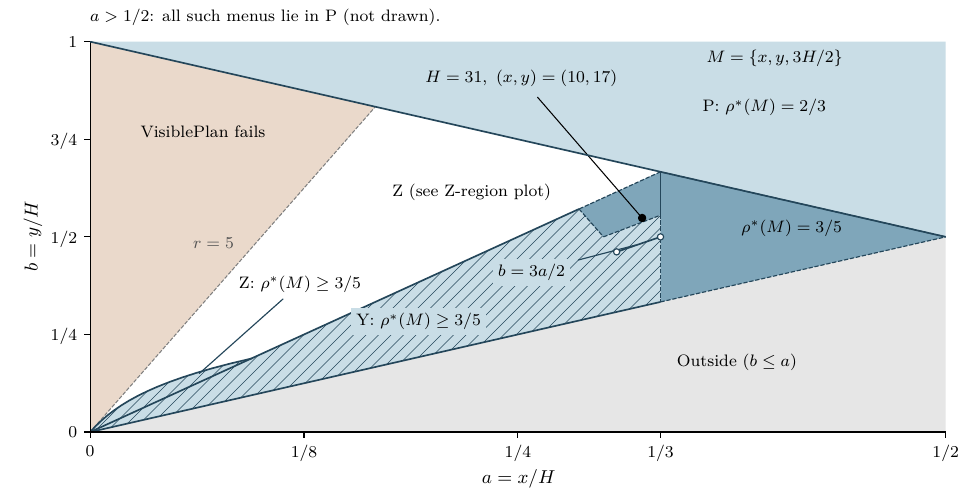}};
\node[anchor=east,fill=white,inner sep=1bp,font=\footnotesize\bfseries]
  at (237.5bp,108.3bp) {F1};
\end{tikzpicture}
\caption{Exact values and selected guarantees for
\(M=\{x,y,3H/2\}\), with axes \(a=x/H\), \(b=y/H\).
For \(0<a<b<1\), P (\(a+b\ge1\)) has value \(2/3\), including
the omitted \(a>1/2\) region. Hatching guarantees \(3/5\) in Y and
part of Z (Theorems~\ref{front:pair}, \ref{front:y} and~\ref{front:z}).
The open F1 segment and the dark F2 and F3 interiors, excluding their
dashed edges, have value \(3/5\) (Theorem~\ref{front:fork}). In Z at
\(b\ge5a\), \VisiblePlan{} fails and the optimum remains undetermined
(Proposition~\ref{z:failure}). The dot copies only the short coordinates
\((10/31,17/31)\) of Figure~\ref{fig:front-fork}, where \(L=46\).}
\label{fig:front-map}
\end{figure}

Figure~\ref{fig:front-map} summarizes the results for two short lengths
and one long length on the slice \(L=3H/2\).
For three short lengths we use \QueueReplace{}
(Algorithm~\ref{alg:queue} in Appendix~\ref{s3:section}), which uses only
\(H\) and the revealed prefix. It keeps a queue of reservations and always
finishes the running attempt. If a new job cannot be appended, some
reservation must still be waiting, because the running job has less than
\(H\) work left. The new job then replaces the earliest longest waiting
reservation if that reservation is longer. The replacement keeps the same
start and advances only the later reservations.

\begin{samepage}
\begin{theorem}\label{front:short}
Let all jobs have lengths in \(\{x,y,z\}\), where \(0<x<y<z<H\).
If \(z\le2x\), \QueueReplace{}, given only \(H\), is strictly
\(\tfrac35\)-competitive for every such \(H\) and every middle
length \(y\).
\end{theorem}

Each queue slot yields one completion, even if the job occupying it
changes. The proof counts the slots of length at most a given threshold.
If an arriving job of such a length leaves this count unchanged, it could
not be appended, and no waiting slot exceeds the threshold, since the
algorithm would otherwise have replaced a longer slot. The start windows
then limit the offline starts (Appendix~\ref{s3:section}).
\par
\end{samepage}

\subsection{A limitation of public-prefix quotas}\label{sec:front-quota}

\begin{samepage}
One natural way to aim for \(3/5\) on \(\mathcal I_3\) is to pursue a
fixed fraction \(\beta\) of the offline count so far. We formalize this
as a public-prefix quota rule. The input is divided into segments: the
first batch starts a segment, and so does any batch arriving at or after
the largest deadline of the current segment. At each release or
completion, the rule credits any finish and then reveals the whole batch.
For a new segment it resets the counts before adding the batch. Let \(O\)
be \(\OPT\) on all jobs revealed in this segment, \(c\) the number of
online completions in it, and \(B_t\) the maximum total, including \(c\),
attainable from the current state without further arrivals. If
\(B_t=c\), the rule waits for a release. Otherwise it minimizes the time
of the \(k\)th further success on these jobs, where
\(k=\max\{1,\min(B_t,\lceil\beta O\rceil)-c\}\), and immediately runs the
first successful attempt of a minimizing plan until the next release or
completion. Only continuing an attempt retains its progress.

\begin{proposition}\label{front:quota}
Fix \(H>0\) and \(1/2<\beta\le2/3\). With unit weights, every
deterministic public-prefix quota rule has strict and asymptotic ratios
at most \(4/7\) on \(\mathcal I_3\), for all minimizing ties.
On \(\mathcal I_4\) both ratios are at most \(1/2\) if every selected
fresh start has the earliest projected finish among minimizing fresh starts.
Each bound holds even on a specific announced menu.
\end{proposition}
\end{samepage}
Appendix~\ref{ub:quota} proves Proposition~\ref{front:quota} and shows
why the tie condition matters for these rules.

%% file: figures/fork31.tex
\begin{tikzpicture}[x=1mm,y=1mm,font=\fontsize{8}{10}\selectfont,inner sep=1.4pt]
  \begin{scope}[shift={(20mm,0mm)},x=1.49mm,y=10mm]
    \node[anchor=west] at (-12,6.25) {All leaves: $r_A=0$, $r_B=15$. Stop ends here.};
    \node[anchor=west] at (-12,5.63) {Both continuations: $r_C=32$, $r_D=33$.};
    \node[anchor=west] at (45,6.25) {Early: two length-10 jobs at 34 ($X_1,X_2$).};
    \node[anchor=west] at (45,5.63) {Late: two length-17 jobs at 45 ($Y_1,Y_2$).};
    \node[anchor=east] at (-1,4.565) {Stop};
    \jobslot{0}{46}{4.35}{run}{$A@0$}
    \jobslot{46}{63}{4.35}{run}{$B@46$}
    \node[anchor=east] at (-1,3.415) {Early};
    \jobslot{15}{32}{3.20}{run}{$B@15$}
    \jobslot{33}{43}{3.20}{run}{$D@33$}
    \jobslot{43}{53}{3.20}{run}{$X_1@43$}
    \jobslot{53}{63}{3.20}{run}{$X_2@53$}
    \jobslot{63}{80}{3.20}{run}{$C@63$}
    \node[anchor=east] at (-1,2.265) {Late};
    \jobslot{15}{32}{2.05}{run}{$B@15$}
    \jobslot{32}{49}{2.05}{run}{$C@32$}
    \jobslot{49}{59}{2.05}{run}{$D@49$}
    \jobslot{59}{76}{2.05}{run}{$Y_1@59$}
    \jobslot{76}{93}{2.05}{run}{$Y_2@76$}
    \draw[cut] (33,1.96) rectangle (34,3.72);
    \draw[across] (49,3.95) -- (34.1,3.65);
    \node[anchor=west] at (49,3.96) {conflict on $(33,34)$};
    \draw[draw=runink,line width=.5pt] (0,1.16)--(93,1.16);
    \foreach \t/\labeltext in {0/0,15/15,33/33,46/46,
        63/{\ell_C=63},76/{\ell_{Y_{\scriptstyle 2}}=76},93/93} {
      \draw[draw=runink,line width=.5pt] (\t,1.16)--(\t,1.04);
      \node[below] at (\t,1.04) {$\labeltext$};}
    \node[anchor=west,font=\fontsize{9}{11}\selectfont] at (-12,1.16) {Time};
  \end{scope}
  \pgfresetboundingbox
  \path[use as bounding box] (0,0) rectangle (164.08,70);
\end{tikzpicture}%

%% file: sections/weighted.tex
\section{Weighted throughput with equal slack}\label{w:section}

\input{sections/weighted_model}

Table~\ref{w:overview} collects our bounds for weighted jobs. Our main
weighted algorithms (Algorithm~\ref{alg:weighted}) compare finish times
and weights; with equal lengths, only the weight test can trigger a
switch.

\input{sections/weighted_overview}

\begin{figure}[htbp]
\centering\includegraphics{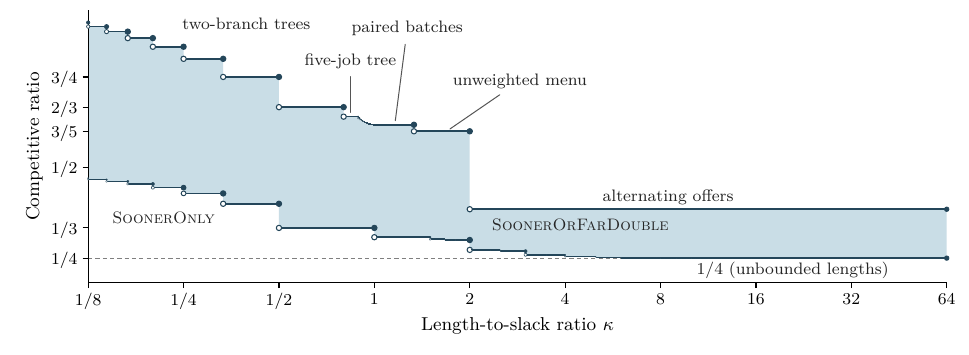}
\caption{Bounds on the optimal strict deterministic ratio
\(\rho_D^*(\kappa)\) for D-benevolent inputs with \(p_j\le\kappa H\).
The length cap \(\kappa\) is on a log scale. Shading runs from the
indicated algorithms' exact ratios to the public-tree upper bounds
in Table~\ref{w:overview}. At each visible jump a filled dot gives
the bound at the endpoint and an open dot its right-hand limit.
Steps finer than the printed stroke coalesce. The dashed line marks
the unrestricted value \(1/4\).}\label{w:profile}
\end{figure}

Figure~\ref{w:profile} plots the bounds for \(\Dclass_\kappa\). For
example, at \(\kappa=2\), \SoonerOrFarDouble{} guarantees \(3/10\) and a
public tree gives the upper bound \(3/5\). We first treat unrestricted
lengths, then length caps and equal lengths, and finally upper bounds for
all deterministic algorithms. Appendix~\ref{w:app} contains the proofs.

\subsection{Unrestricted lengths}\label{w:unrestricted}

On D-benevolent inputs, \DoubleOrSooner{} uses both switching tests of
Borodin, He and Mottu at threshold two~\cite[Alg.~3, Thm.~12]{borodin-he-mottu}: it switches for an earlier
finish or for more than twice the weight. On these inputs an earlier
finish requires a shorter, hence no lighter, job. Borodin, He and Mottu
guarantee \(1/5\) for general slacks. Algorithm~\ref{alg:weighted} states
\DoubleOrSooner{} together with two variants. Each variant is applied
with the stated ties at every batch or completion.
\begin{algorithm}[H]
\small\caption{\SoonerOnly{}, \DoubleOrSooner{} and \SoonerOrFarDouble{}}\label{alg:weighted}
\begin{algorithmic}[1]
\State Choose a startable waiting \(j\) by highest weight, shortest length, then smallest original index\AlgLine{alg:weighted:choice}
\State If none, keep the current action and return. If idle with a candidate, start \(j\) and return
\State For incumbent \(i\) with finish \(F\), let \(E\) be the test \(t+p_j<F\)\AlgLine{alg:weighted:finish}
\State \SoonerOnly{} switches exactly on \(E\)
\State \DoubleOrSooner{} switches exactly on \(E\) or \(w_j>2w_i\)\AlgLine{alg:weighted:double}
\State \SoonerOrFarDouble{} switches exactly on \(E\) or \((F-t>H\text{ and } w_j>2w_i)\)\AlgLine{alg:weighted:far}
\end{algorithmic}
\end{algorithm}

\begingroup
\begin{theorem}\label{w:baseline}
If shorter jobs are no lighter and \(r_i<r_j\Rightarrow\ell_i\le\ell_j\),
\DoubleOrSooner{} guarantees \(1/4\), even for unequal nonnegative
slacks. For each fixed common \(H>0\), the optimal ratio on the entire
D-benevolent class with unrestricted lengths is \(1/4\).
The worst case ranges over functions and jobs. For every target above
\(1/4\), one function and one finite tree using it can be fixed and
announced before the algorithm is chosen. Each deterministic algorithm
then misses the target on some leaf.
\end{theorem}
For the guarantee, divide the online run into chains, each starting
after idleness or a completion and ending at the next completion, and
split each chain into groups at switches that more than double the
weight. An offline job already credited online at its offline start is
charged to its own online completion; any other offline job is charged
to the current group. Within a group the projected finish never increases
and is no later than the offline job's finish, so every job charged to
the group in this way runs offline just before the group ends. There can
be only one such job, and the switching test bounds its weight by twice
the group's terminal weight.

Let \(W_0,\ldots,W_k=W\) be the groups' terminal weights. Exceeding
\(2W\) in the final group requires a charge to the completed job and a
heavier job. The heavier job takes at most as long as the winner and
its offline run reaches the online finish. It arrived after the winning
attempt began, or it would have prevented that choice. The completed job
starts offline at or after its online finish, so ordered latest starts
keep the heavier job eligible at that finish. We transfer only the excess
to the next chain, which starts at least that heavy. Including an
incoming transfer of at most \(W_0\),
the chain pays at most \(2\sum_{i=0}^k W_i+W_0\le4W\) by strict doubling.

For \(H=0\), Woeginger gives both the D guarantee and the equal-length
upper bound~\cite[Thm.~3.4 and Cor.~5.2]{woeginger-intervals}.
Appendix~\ref{w:transfers} perturbs the lengths and transfers the
upper-bound tree to positive slack. In that tree, taking an offer
sacrifices the incumbent, while offline can keep the preceding rejected
offer on each continuing branch.
\par
\endgroup

\subsection{Length caps}\label{w:caps}

When all lengths are at most \(\kappa H\), guarantees above \(1/4\)
become possible.

\begingroup
\begin{theorem}\label{w:short}
Fix common slack \(H>0\) and suppose \(p_j\le\kappa H\) for all jobs,
where \(0<\kappa\le1\). Put \(m=\lfloor1/\kappa\rfloor\).
\SoonerOnly{} guarantees \(m/(2m+1)\) when shorter jobs are no lighter.
This is its exact ratio on \(\Dclass_\kappa\).
\end{theorem}
In the proof, an unfinished job that starts offline during a lighter
online chain can still start at the beginning of each of the next \(m\)
chains, unless it is completed earlier. Counting jobs above each weight
threshold then gives the guarantee. A batch that ties the current finish,
followed by \(m\) arrivals, shows that the ratio is tight.
\par
\endgroup

\begin{samepage}
\begin{theorem}\label{w:finite}
For each real \(\kappa>1\), the exact ratio of \SoonerOrFarDouble{}
on \(\Dclass_\kappa\) is \(1/C(\kappa)\), where
\[
 C(q)=
 \begin{cases}
 (10-4^{\,1-k})/3,\quad k=\lceil1/(2-q)\rceil, &1<q<2,\\[2pt]
 4-\displaystyle\sum_{j\ge1}2^{\,1-\lceil jq\rceil}, &q\ge2 .
 \end{cases}
\]
With fixed common slack \(H>0\) and \(p_j\le\kappa H\) for every job,
the guarantee holds whenever shorter jobs are no lighter.
\end{theorem}
The proof splits each chain into groups at switches that pass the extra
weight test, including switches that also improve the finish, and lets an
offline start charge its group. The length cap forces at least
\(\lfloor s/\kappa\rfloor\) of any \(s\) consecutive nonfinal groups to
receive no such charge, and the final group passes any excess above twice
its completed weight to the next chain. For tightness,
Appendix~\ref{w:exactproof} gives two families of finite inputs: one takes
\(\eta\downarrow0\) and then \(n\to\infty\), and the other takes
\(\eta,\sigma\downarrow0\). Thus \(1/C(\kappa)\) is the infimum of the
algorithm's ratios.
\par
\end{samepage}

\begingroup
\begin{proposition}\label{w:zero}
For every \(\kappa>1\), \SoonerOnly{} has ratio zero on \(\Dclass_\kappa\).
\end{proposition}
For example, take \(H=1\), a job of length \(2\) and weight \(1\)
released at time \(0\), and a job of length \(3/2\) and weight \(W\)
released at \(r_j=1/2\). The second job's fresh finish \(r_j+p_j=2\) ties
the incumbent's finish \(F=2\), so \SoonerOnly{} keeps running the
lighter job past \(\ell_j=3/2\), and the ratio is at most \(1/W\). For
general \(\kappa>1\), Appendix~\ref{w:charging} places the same tie
within the required cap. In this example the extra weight test of
\SoonerOrFarDouble{} switches if \(W>2\).
\par
\endgroup

\begingroup
\begin{corollary}\label{w:limit}
For every finite \(\kappa>0\), \(\rho_D^*(\kappa)>1/4\), and
\(\lim_{\kappa\to\infty}\rho_D^*(\kappa)=1/4\).
\end{corollary}
Theorems~\ref{w:short} and~\ref{w:finite} give guarantees above \(1/4\)
for every finite cap. Conversely, each finite tree in
Theorem~\ref{w:baseline} uses only lengths up to some finite multiple of
\(H\), so the optimal ratio tends to \(1/4\) as \(\kappa\to\infty\).
\par
\endgroup

\subsection{Equal lengths}\label{w:equal-section}

Here \(p\) is the common length and \(h=H/p\). With equal lengths a
fresh attempt cannot finish before the incumbent, so the finish test of
Algorithm~\ref{alg:weighted} never applies. \EarlyDouble{}
(Algorithm~\ref{alg:early}) keeps the candidate selection of
Algorithm~\ref{alg:weighted} and only the early weight test.
\begin{algorithm}[H]
\small\caption{\EarlyDouble{}}\label{alg:early}
\begin{algorithmic}[1]
\State At releases and completions, use Algorithm~\ref{alg:weighted}, line~\ref{alg:weighted:choice}
\State If none, keep the current action and return. If idle with a candidate, start \(j\) and return
\State If busy, switch exactly when \(F-t>H\) and \(w_j>2w_i\)\AlgLine{alg:early:switch}
\end{algorithmic}
\end{algorithm}

\begingroup
\begin{corollary}\label{w:early}
On \(\Bclass(h)\) for \(0<h<1\), \EarlyDouble{} has exact ratio \(1/C(1/h)\).
\end{corollary}
The matching inputs of Theorem~\ref{w:finite} retain their
switches and offline spacings when all lengths are made equal.
\par
\endgroup

When the slack is at least \(p\), that is, \(h\ge1\),
\ExpiringPairOrHeaviest{} (Algorithm~\ref{alg:expiring}) checks whether
two jobs that are about to lose their chance to start outweigh the
heaviest individual job, and it runs the selected job to completion.
\begin{algorithm}[H]
\small\caption{\ExpiringPairOrHeaviest{}}\label{alg:expiring}
\begin{algorithmic}[1]
\State At idle dispatch \(t\) find the heaviest startable job \(B\). If none, wait for a release and return
\State Find the two heaviest startable jobs \(E_1,E_2\) with \(\ell_j<t+p\). Missing weights count as zero
\State In both selections break ties by earliest \(\ell_j\), then smallest original index
\State If \(w_B\ge w_{E_1}+w_{E_2}\), run \(B\); otherwise run \(E_1\)\AlgLine{alg:expiring:choose}
\State Run the choice to completion
\end{algorithmic}
\end{algorithm}

\begingroup
\begin{theorem}\label{w:equal}
For all \(h\ge1\), \ExpiringPairOrHeaviest{} guarantees \(1/2\)
without interruption. For \(1\le h<2\) this is optimal among all
deterministic nonpreemptive algorithms, including those that wait.
\end{theorem}
The proof orders offline starts by release and charges a job already
completed online to its own completion. Each other offline start in
\([t,t+p)\) is charged directly to the job dispatched at \(t\) if it is
that same job or if the offline job has \(\ell_j<t+p\); otherwise the
charge is forwarded to the dispatch at \(t+p\). When a forwarded charge
and a direct charge for an expiring job meet, both jobs expire before the
next dispatch, and the selection test bounds the total charge by twice
the selected weight. For tightness, two heavy jobs arrive just after a
light job starts; when \(h<2\), a nonpreemptive algorithm misses at least
one of them. For comparison, with a distinct unit page per job, the
broadcast guarantee of Fung, Chin and Poon gives \((3-\sqrt5)/2\) for
\(h\ge1\)~\cite[Sec.~3.2, Thm.~2]{fung-chin-poon}.
\par
\endgroup

\subsection{Upper bounds for all deterministic algorithms}\label{w:upper}

We now turn to upper bounds that hold for every deterministic
algorithm. Write \(\alpha=(\sqrt5-1)/2\) and \(\beta=(1+\sqrt{17})/8\).
\begingroup
\begin{theorem}\label{w:forks}
On \(\Dclass_\kappa\), the optimal deterministic ratio is at most
\(n/(n+1)\) if \(n\ge2\) is an integer and \(\kappa>1/n\), at most
\(\beta\) if \(\kappa>4/5\), and at most \(3/5\) if \(\kappa>4/3\).
\end{theorem}
For the bound \(n/(n+1)\), completing all \(n+1\) jobs forces the
original longer job to run last on one leaf and from time zero on the
other.

For the bound \(\beta\) we use a five-job tree in which \(A\) has weight
\(x\in(0,1)\) and jobs \(B\), \(C\) and a final pair each weigh one.
Offline can take all of \(AB\) or \(ABC\) on the two stopping leaves and
all four heavy jobs on the full leaf. Missing either job at the \(AB\)
stop gives at most \(1/(1+x)\); otherwise \(A\) must still be running
just before \(C\) arrives. Missing \(B\) at the \(ABC\) stop then gives at
most \((x+1)/(x+2)\). Earning \(B\) there forces it to be running on
the full leaf just before the final batch, past its latest start.
No heavy job has finished. Completing \(B\) allows at most one more heavy job, and
abandoning it allows at most two (Appendix~\ref{w:forkproof}).
Thus the full leaf in this last case gives at most
\((x+2)/4\), which dominates the middle bound since
\((x+2)^2-4(x+1)=x^2\). The first and last bounds agree at
\(\beta\) for \(x=(\sqrt{17}-3)/2\).
For the bound \(3/5\), use unit weights in family F1 of
Theorem~\ref{front:fork} with \(L\) approaching \(4H/3\) from above.
\par
\endgroup

\begingroup
\begin{theorem}\label{w:paired}
For every rational \(R\in(\alpha,1)\) there is a finite stopping tree of
value exactly \(R\). With batches numbered \(0,\ldots,K=K(R)\), it is
realizable on \(\Dclass_\kappa\) for \(\kappa>K/(K+1)\) and on
\(\Bclass(h)\) for \(1\le h<1+1/K\). Thus
\(\rho_D^*(\kappa)\le\alpha\) for \(\kappa\ge1\) and
\(\rho_B^*(1)\le\alpha\).
\end{theorem}
In the tree, batch \(i\) offers two jobs of weight \(w_i\), and the
prices are defined recursively. Set \(w_0=1\), \(S_{-1}=0\) and
\(S_j=\sum_{i=0}^j w_i\). For \(i\ge1\) propose
\(v_i=(w_{i-1}-RS_{i-2})/(2R-1)\). If \(v_i>w_{i-1}\), set \(w_i=v_i\);
otherwise set \(K(R)=i,\ w_i=w_{i-1}\) and stop. For example, at
\(R=2/3\) the prices are \(1,3,7,13,17,17\), with \(K=5\) since
\(v_5=3\le17\). Each new batch arrives before either job of the previous
batch can finish. After prices \(1,3\), for instance, one job of each
price earns \(4\) against \(6\).
Beating \(R\) forces repeated switches (Appendix~\ref{w:pairproof}).
Hajek's golden-ratio obstruction uses
slotted packets with different lifespans~\cite[Sec.~III, Adversary~\(N\)]{hajek-packets}.
For unit jobs with exactly two feasible integer slots, Chrobak et al.\
obtain the optimal ratio \(1/Q\)~\cite[Thms.~4.2--4.3]{chrobak-jawor-sgall-tichy-buffer}.
\par
\endgroup

\begingroup
\begin{theorem}\label{w:offers}
For \(\kappa>2\), \(\rho_D^*(\kappa)\le 2/(3\sqrt3)\).
For \(0<h<1/2\), \(\rho_B^*(h)\le 2/(3\sqrt3)\).
\end{theorem}
The construction follows a recurrence for tight jobs that D\"urr, Je\.z
and Thang analyze in a model allowing resumption~\cite[Sec.~5.2, Thm.~3]{durr-jez-thang}. Appendix~\ref{w:forkproof}
realizes it with restarts and positive common slack: neighboring offers
conflict, alternate offers fit, and shortening jobs according to their
prices yields a single D-benevolent function.
\par
\endgroup

\begingroup
\begin{theorem}\label{w:reveals}
For each \(1<h<5/3\), there is a public tree of value \(1/\sqrt2\)
on \(\Bclass(h)\) with at most six jobs per leaf.
\end{theorem}
The long leaves differ only in the release time of the final pair.
Normalize the common length to \(1\). On the early leaf, running the
initial job continuously from \(0\) to \(1\) and completing it leaves
room for at most two heavy jobs. If the algorithm beats the bound on that
leaf, it must take all three heavy jobs on the late continuation to beat
the bound there, and it then loses if arrivals stop before the final
pair. Hajek's slotted-packet adversary with mixed lifespans gives the same
constant~\cite[Sec.~III, Adversary One]{hajek-packets}. For \(0<h<1\) a
shorter two-leaf tree gives \(2/3\) (Appendix~\ref{w:bproof}), and for
\(0<h<1/3\) the equal-span, distinct-page construction of Fung, Chin and
Poon gives the stronger upper bound \(3/8\) in the usual deterministic
model~\cite[Sec.~4.1, Thm.~3]{fung-chin-poon}.
\par
\endgroup

%% file: sections/weighted_model.tex
\subsection{Weights}\label{w:model}

In the weighted problem each job reveals a weight \(w_j>0\) at release,
and both \(\ALG\) and \(\OPT\) sum the weights of the completed jobs,
counting each job once. An input is \emph{D-benevolent} if a single
function \(f\) gives \(w_j=f(p_j)\) for all its jobs, where \(f(0)=0\)
and \(f\) is positive and nonincreasing on \((0,\infty)\); shorter jobs
are thus never lighter. For D-benevolent classes the worst case ranges
over both the functions and the inputs. The weaker
\emph{shorter-is-no-lighter} condition \(p_i<p_j\Rightarrow w_i\ge w_j\)
also allows jobs of equal length to have different weights.

Fix \(H>0\). For \(\kappa>0\), let \(\Dclass_\kappa\) be the class of
D-benevolent inputs with \(p_j\le\kappa H\) for every job. For \(h>0\),
let \(\Bclass(h)\) be the class of inputs in which every job has the
common length \(p=H/h\) and the weights are arbitrary positive numbers;
the parameter \(h\) is used only for this equal-length class. We write
\(\rho_D^*(\kappa)\) and \(\rho_B^*(h)\) for the optimal deterministic
ratios of these classes. Scaling all times and lengths by \(c>0\)
preserves both ratios and all weights, replacing \(f(x)\) by \(f(x/c)\).
An algorithm may know \(H\) and \(\kappa\), or \(H\) and \(h\), in
advance. Against our explicit D-benevolent trees it may also know the
common weight function. Public trees are defined after
Definition~\ref{def:ratio}.

%% file: sections/weighted_overview.tex
\begin{table}[tbp]
\centering\small\setlength{\tabcolsep}{4pt}
\caption{Bounds on the optimal strict deterministic ratio at fixed \(H>0\).
In \(\Dclass_\kappa\), \(p_j\le\kappa H\). In \(\Bclass(h)\) the common
length is \(H/h\) and weights are arbitrary. The \(3/8\) bound is cited
and \(1/Q\) transfers a cited two-slot bound. Our explicit trees are
public. D takes the worst case over jobs and functions. For each target
above \(1/4\) without a length cap, one function rules out that target even if announced before
the algorithm is chosen.}\label{w:overview}
\begin{tabularx}{\linewidth}{@{}l l l >{\raggedright\arraybackslash}X@{}}
\toprule
Input class and parameter & Lower bound and algorithm & Upper bound & Source\\
\midrule
\(\Dclass_\kappa,\ 0<\kappa\le4/5\) & \(m/(2m+1)\), \SoonerOnly{}~(\ref{alg:weighted}) & \(n/(n+1)\)
 & Thms.~\ref{w:short}, \ref{w:forks}\\
\(4/5<\kappa<1\) & \(1/3\), \SoonerOnly{}~(\ref{alg:weighted}) & \(\min(\beta,V_D)\)
 & Thms.~\ref{w:short}, \ref{w:forks}, \ref{w:paired}\\
\(\kappa=1\) & \(1/3\), \SoonerOnly{}~(\ref{alg:weighted}) & \(\alpha\) & Thms.~\ref{w:short}, \ref{w:paired}\\
\(1<\kappa\le4/3\) & \(1/C(\kappa)\), \SoonerOrFarDouble{}~(\ref{alg:weighted}) & \(\alpha\) & Thms.~\ref{w:finite}, \ref{w:paired}\\
\(4/3<\kappa\le2\) & \(1/C(\kappa)\), \SoonerOrFarDouble{}~(\ref{alg:weighted}) & \(3/5\) & Thms.~\ref{w:finite}, \ref{w:forks}\\
\(\kappa>2\) & \(1/C(\kappa)\), \SoonerOrFarDouble{}~(\ref{alg:weighted}) & \(2/(3\sqrt3)\) & Thms.~\ref{w:finite}, \ref{w:offers}\\
D, unrestricted lengths & \(1/4\), \DoubleOrSooner{}~(\ref{alg:weighted}) & \(1/4\) & Thm.~\ref{w:baseline}\\
\midrule
\(\Bclass(h),\ 0<h<1/3\) & \(1/C(1/h)\), \EarlyDouble{}~(\ref{alg:early}) & \(3/8\) & Cor.~\ref{w:early}, \cite[Sec.~4.1, Thm.~3]{fung-chin-poon}\\
\(1/3\le h<1/2\) & \(1/C(1/h)\), \EarlyDouble{}~(\ref{alg:early}) & \(2/(3\sqrt3)\) & Cor.~\ref{w:early}, Thm.~\ref{w:offers}\\
\(1/2\le h<1\) & \(1/C(1/h)\), \EarlyDouble{}~(\ref{alg:early}) & \(2/3\) & Cor.~\ref{w:early}, App.~\ref{w:bproof}\\
\(h=1\) & \(1/2\), \ExpiringPairOrHeaviest{}~(\ref{alg:expiring}) & \(\alpha\) & Thms.~\ref{w:equal}, \ref{w:paired}\\
\(1<h<5/3\) & \(1/2\), \ExpiringPairOrHeaviest{}~(\ref{alg:expiring}) & \(\min(1/\sqrt2,V_B)\) & Thms.~\ref{w:equal}, \ref{w:reveals}, \ref{w:paired}\\
\(5/3\le h<2\) & \(1/2\), \ExpiringPairOrHeaviest{}~(\ref{alg:expiring}) & \(1/Q\) & Thm.~\ref{w:equal}, App.~\ref{w:bproof}\\
\(h\ge2\) & \(1/2\), \ExpiringPairOrHeaviest{}~(\ref{alg:expiring}) & \(1\) & Thm.~\ref{w:equal}, \(\ALG\le\OPT\)\\
\bottomrule
\end{tabularx}
\end{table}
In Table~\ref{w:overview}, \(m=\lfloor1/\kappa\rfloor\) and
\(n=\max(2,m+1)\), so \(\kappa=1/2\) gives \(m=2,n=3\).
Here \(\alpha=(\sqrt5-1)/2\), \(\beta=(1+\sqrt{17})/8\), and \(Q\)
is the largest root of \(Q^3+Q^2-4Q+1=0\). For \(V_D,V_B\) take the
infimum of rational \(R\in(\alpha,1)\) satisfying \(\kappa>K/(K+1)\)
and \(1\le h<1+1/K\), respectively, with \(K=K(R)\) from
Theorem~\ref{w:paired}; an empty infimum counts as \(1\). The function
\(C\) is defined in Theorem~\ref{w:finite}. Algorithm~\ref{alg:restricted}
handles the weight restrictions in Proposition~\ref{w:restricted}
(Appendix~\ref{w:restricted-proof}).

%% file: sections/ai_disclosure.tex
\section*{AI use disclosure}
\addcontentsline{toc}{section}{AI use disclosure}

We used AI systems extensively in this work. Their roles were as follows.

\paragraph{Brainstorming and finding the algorithms.}
We used OpenAI's GPT-6.2 Astra for brainstorming, in an interactive
process aimed at finding the algorithms. Over repeated sessions it
proposed candidate online rules and adversarial input families. We
discussed with it why each candidate succeeded or failed on specific
inputs, and refined the rules, the upper-bound constructions and the
ideas behind the proofs through this interaction.

\paragraph{Organization.}
We used Anthropic's Claude Opus 5.5 as the main organizer of the work.
It structured the results and the arguments, planned the arrangement of
the material in the paper, designed and reviewed the checks of statements,
proofs and citations, and decided the final allocation of content between
the main text and the appendices.

\paragraph{Writing.}
We used OpenAI's GPT-6.2 Sol for writing. It turned the organized
statements, proof arguments and worked examples into the written
manuscript, including the algorithm descriptions and the proofs in the
appendices.

\paragraph{Checking.}
Separate runs of OpenAI's GPT-6.3 Astra and GPT-6.2 Sol, which had not
written the passages they checked, audited the statements, proofs,
worked examples and citations, and replayed the decisive computations
in exact arithmetic. GPT-6.3 Astra applied the resulting corrections.

\paragraph{Responsibility.}
The authors take full responsibility for the content of this paper.

%% file: sections/two_lengths.tex
\section{Proof of the two-processing-time guarantee}\label{sec:two}
This appendix proves Theorem~\ref{front:two}. \TwoLength{} chooses
among three subrules, the subroutines of Algorithm~\ref{alg:two}, for the
shorter and longer lengths \(s<L\): SRPT when \(s\ge H\)
(Appendix~\ref{sub:long}), reservations when \(2L\le3s\)
(Appendix~\ref{sub:reserve}) and groups when \(2L>3s\)
(Appendix~\ref{sub:group}). Appendix~\ref{sub:reveal} shows that the
common FIFO prefix lets the algorithm postpone this choice until the
second length arrives. Events and unspecified ties are as in
Section~\ref{sec:model}.

\subsection{When every length is at least the slack}\label{sub:long}
\begin{algorithm}[tbp]
\small\caption{SRPT (\TwoLength{}, with ties as in Section~\ref{sec:model})}\label{alg:earliest}
\begin{algorithmic}[1]
\State At each batch or completion choose a shortest startable waiting job \(j\)
\State If none, continue or wait. If idle with \(j\), start it. Return in either case
\State Otherwise switch to \(j\) if \(t+p_j<F\) and keep the incumbent if \(t+p_j\ge F\)
\end{algorithmic}
\end{algorithm}

\begin{lemma}[Earliest completion]\label{le:long}
If all \(p_i\ge H\) on input \(I\), SRPT with the ties in
Algorithm~\ref{alg:earliest} attains \(\OPT(I)\).
\end{lemma}
\begin{proof}
The empty input gives two zero scores. Otherwise let \(T\) be the last
completion time, initially the earliest release. Omit
credited identities. For every job with \(a_i=\max(T,r_i)\le \ell_i\), put
\(e_i=a_i+p_i\). The next online winner \(g\) minimizes
\((e_i,r_i,\mathrm{ID}_i)\). Jobs already present compete at \(T\). A new job
replaces the incumbent only if it lowers the projected completion. A job that
has already lost this comparison can only finish later if restarted. A future
winner arrives before its projected completion. Hence \(g\) runs successfully
on \([a_g,c)\), where \(c=e_g\).

Take an optimal schedule aligned through \(T\) and let \(h\) be its next
job, finishing at \(F_h\). An empty suffix could be extended if a winner \(g\)
remains. We have \(c\le e_h\le F_h\). If \(g=h\), move its start to \(a_g\).
If \(g\) is absent, replace \(h\) by \(g\). If \(g\) occurs later, then
\[
 \ell_g\le r_g+p_g\le c\le e_h\le F_h\le\operatorname{start}(g)\le \ell_g .
\]
Every inequality is an equality, so \(h\) ends just as \(g\) starts. The tie
gives \(r_g\le r_h\), hence \(a_g\le a_h\), \(p_h\le p_g\) and \(\ell_h\ge c\).
Run \(g\) at \(a_g\) and \(h\) at \(c\). Job \(h\) is released by \(c\), fits
in the old slot of \(g\), and may start at the closed endpoint. This aligns
one further completion. If the remaining offline suffix is nonempty, the
online algorithm has another possible winner. Induction gives equal scores.
\end{proof}

\subsection{Reservations for nearby lengths}\label{sub:reserve}
This subrule allows lengths in \([s,L]\). A batch at the end
of a drained plan opens a new segment. A slot starting exactly now
is still unstarted during batch updates. Process each identity once,
using the lock status immediately before its insertion. The opening
insertion creates the first slot. Physical dispatch follows all updates.
In the proofs the seen prefix includes the incoming job \(J\),
released at \(t\) with length \(p=p_J\).
\begin{algorithm}[tbp]
\small\caption{Reservations (\TwoLength{})}\label{alg:near}
\begin{algorithmic}[1]
\State Open a segment with the shortest job of a batch to an idle machine
\State Process the remaining new jobs \(j\) in order of \((p_j,\mathrm{ID}_j)\) within each batch
\State If unlocked, retain all seen jobs and let \(c\) be the running projection
\State \quad If \(c\le t+H\), reserve \(j\) at \(c\) and lock the pair
\State \quad Else if an old job can start at \(t+p_j\), put \(j\) first and reserve that job next
\State \quad In this case choose latest release, then smallest index, and lock the pair
\State \quad If neither pair works, switch to \(j\) when \(t+p_j<c\), else keep the incumbent\AlgLine{alg:near:earlier}
\State If already locked, let \(F\) be the tail finish. Append \(j\) if \(F\le t+H\)
\State \quad Else replace the earliest unstarted slot longer than \(p_j\), if any, and advance successors
\State \quad Else if no unstarted slot remains and \(t+p_j<F\), replace the running tail
\State \quad Otherwise skip \(j\). Skipped or displaced jobs leave the segment permanently
\State Dispatch after the batch. Close the segment when its plan drains
\end{algorithmic}
\end{algorithm}

\begin{lemma}[Locking a feasible pair]\label{le:pair}
Reservations are feasible. Among jobs seen in an unlocked segment at most one
can be completed. At the instant the opening pair is locked, the optimum on
the jobs seen in the segment is exactly two.
\end{lemma}
\begin{proof}
Before locking, \(c=\min_i(r_i+p_i)\), by initialization and
line~\ref{alg:near:earlier} of Algorithm~\ref{alg:near}. If the old
prefix admits no pair, a newly feasible pair contains \(J\). With \(J\) second,
its predecessor can finish as early as \(c\ge t\), so the test is \(c\le t+H\).
With \(J\) at the head of the schedule, move its start to \(t\). All old jobs are already released,
so it suffices to test \(t+p\) against their original windows, including
previously interrupted jobs. Removing \(J\) leaves at most one success. This
induction also applies within a simultaneous batch. After locking, the old
start \(v\) of a replaced reservation obeys
\(t\le v\le r_{\rm old}+H\le t+H\). Its successors have already been released
by \(t\), and their new starts are no later than before. Replacing the
incumbent starts \(J\) at release. Thus all retained slots are feasible.
\end{proof}

Let \(R\) be the segment's opening time and \(k\) its number of
completed jobs plus jobs still in the plan, including the incumbent.
An append adds one to \(k\); a replacement leaves it unchanged.

\begin{lemma}[Tail time and offline starts]\label{le:tail}
After locking, every identity \(i\) seen in the segment satisfies
\begin{equation}\label{eq:tail}
 F\le R+kL,\qquad F\le r_i+p_i+(k-1)L .
\end{equation}
If \(L\le3s/2\), the segment completes at least two thirds of the jobs
released in it that any global offline schedule completes.
\end{lemma}
\begin{proof}
At the initial lock, keeping the incumbent completes it by \(c\le R+L\), with
\(c\le r_i+p_i\) for each old \(i\). Placing \(J\) in the opening slot ends it by
\(t+p\le t+H<c\le R+L\), since an old job can follow it. The second slot
costs at most \(L\). For \(J\) itself, the tail is at most \(t+p+L\) when
at the head and at most \(R+L+p\le t+L+p\) when second. This proves
\eqref{eq:tail} at the lock.

Only an append can increase \(F\). It adds at most \(L\) and increases \(k\)
by one. For the incoming job the old tail is at most \(R+(k-1)L\le t+(k-1)L\)
with the new \(k\). A replacement leaves at most \(k\) unfinished jobs, one
of length \(p\). If a waiting reservation exists but cannot be replaced, one
waiting job has length at most \(p\). Either case yields
\(F\le t+(k-1)L+p\). With only the incumbent left, the decision ensures
\(F\le t+p\). This proves both bounds at every step.

Consider the last arrival in the segment after locking that cannot be appended.
Use \(F,k\) \emph{before} this job is processed, so \(t+H<F\).
For a fixed global offline schedule, let \(n\) count its successes on the
prefix through this insertion. This includes the incoming job if the schedule
completes it. These successes may occur after the segment ends.
Their starts are at most \(t+H\). For \(n\ge3\), let \(u\) be the earliest such
start. Among the opening \(n-1\) jobs choose an already processed \(i\) with
\(r_i\le u\). The opening job suffices unless it is the incoming job, in which
case \(u\ge t\) and another predecessor has already been processed by \(t\).
The \(n\)th start satisfies
\[
 r_i+p_i+(n-2)s\le u+p_i+(n-2)s
 \le \text{\(n\)th start}\le t+H<F\le r_i+p_i+(k-1)L .
\]
Hence \(n\le 1+\lceil(k-1)L/s\rceil\le
1+\lceil3(k-1)/2\rceil=\lfloor3k/2\rfloor\). For \(n\le2\) use \(k\ge2\).
This failed append leaves \(k\) unchanged. Each later arrival adds one online
job and at most one offline job. If all appends succeed, start with the two
jobs at the lock from Lemma~\ref{le:pair}. An unlocked segment is covered by
the same lemma. Partitioning offline successes by their release segment
counts every identity once.
\end{proof}

\subsection{Groups for separated lengths}\label{sub:group}
Throughout this subsection \emph{short} and \emph{long} refer to the shorter
length \(s\) and the longer length \(L\), respectively, with
\(s\le H\) and \(2L\ge3s\). Both may be below \(H\). A group begins
when the machine is free and a job can start. Each length-\(s\) job
that starts runs to completion.
\begin{algorithm}[tbp]
\small\caption{Grouping (\TwoLength{})}\label{alg:separated}
\begin{algorithmic}[1]
\State At an idle group start \(a\), put \(c=a+L\); choose the oldest startable jobs of each length
\State If no long job can start, finish the oldest short and end the group
\State Otherwise propose the oldest long \(g\). Until committed, check all startable shorts
\Statex \quad at \(a\) and after each batch strictly before \(c\)
\State \quad If a startable short has \(\ell_j<c\), finish the oldest short and end the group
\State \quad At the earliest \(b\) with two shorts startable through \(c\), let \(e=\ell_{(2)}\) be the second oldest latest start
\State \quad If \(b+2s\le c\) or \(e<a+2L+s\), finish the two oldest shorts from \(b\); end the group\AlgLine{alg:separated:pair}
\State \quad Otherwise commit to \(g\); at \(c\) start and finish the oldest short\AlgLine{alg:separated:commit}
\State \quad At \(c+s\), if two shorts can start, finish the two oldest consecutively; end the group\AlgLine{alg:separated:continue}
\State If neither test fired before \(c\), finish \(g\), then the oldest startable short if any\AlgLine{alg:separated:ordinary}
\State End the group; retain unfinished startable identities, including interrupted long jobs
\end{algorithmic}
\end{algorithm}

\begin{lemma}[Feasibility and exchange]\label{le:exchange}
Group reservations meet their start windows. Let a feasible comparison
schedule contain no online-credited identity and start no earlier than the
previous group end. It has no start during an online idle interval before
\(a\). Each group can be charged by deleting jobs from this comparison
schedule and retaining a feasible suffix with the same properties.
\end{lemma}
\begin{proof}
If two shorts are chosen at \(b=a\), the second has latest start at least
\(a+L>a+s\). If \(b>a\), the second oldest was released at \(b\), since previously
at most one relevant short was startable. Its start \(b+s\) is at most \(b+H\).
In line~\ref{alg:separated:commit} of Algorithm~\ref{alg:separated},
the earliest short can wait until \(c\) while \(g\) runs.
All other relevant shorts, including later arrivals, have latest start
at least \(\ell_{(2)}\ge a+2L+s>c+2s\). This includes the last reservation. While
the online machine is idle, each job available to the comparison schedule
would also be an online candidate.

For group end \(f\), write \(E\) for the jobs with successful comparison starts
\emph{strictly} before \(f\). Remove their slots. A slot at \(f\) can survive.
Suppose the group selects the \(u\) oldest relevant identities of one length
and \(E\) contains \(q\) of that length. Here each unselected identity
available to the comparison has release no earlier than the selected ones,
allowing ties. Of the \(q\) identities, let \(v\) have been selected. At most
\(u-v\) selected identities still occupy late slots. Fill those slots, one
for one, with up to \(q-v\) distinct unselected identities from \(E\). A
replacement has already been released and its latest start is no earlier than
the displaced job's. Equal lengths preserve the rest of the schedule. A
selected identity absent from the comparison costs nothing. The net loss for
this length is at most \(q+\max(0,u-q)=\max(q,u)\). The next lemmas check
the required release ordering in each application.
\end{proof}

\begin{lemma}[Singletons and ordinary long completion]\label{le:ordinary}
A one-short or one-long group costs at most one comparison job.
A long followed by a short at \(c\) under line~\ref{alg:separated:ordinary}
of Algorithm~\ref{alg:separated} costs at most three.
\end{lemma}
\begin{proof}
\emph{One short \(g\).} If urgent, \(\ell_g<c\), so no comparison long can
finish before the comparison starts \(g\). A short started at \(a\) ends at
\(f=a+s\), no later than the earliest comparison completion. If the urgent-short test triggers at \(b>a\), then \(g\) has just arrived. An earlier urgent short
would already have intervened. An earlier nonurgent short would have latest
start at least \(c\), and every later release an equally late or later window.
Thus no earlier short is available to the comparison. The comparison's earliest short finishes
at or after \(b+s=f\), and the earliest long finishes at or after \(c>\ell_g=b+H\ge f\).
When the group starts with no startable long, the bound \(a+s\) on the earliest
comparison completion follows directly from lengths.

If \(g\) is absent or opens the comparison, remove the opening job if one exists. If \(g\) is later
and the opening job is a short \(h\), then \(r_h\ge r_g\).
Move \(h\) into the old slot of \(g\) and clear the opening slot. When no long
could start at \(a\), the comparison may wait for a future long to run before
\(g\). Every comparison identity \(i\) then has \(r_i\ge r_g\), by
unavailability of longs and oldest-short selection at \(a\). Move \(g\) to \(a\)
and shift the whole preceding comparison prefix to the right by \(s\). Its
former starts \(u_i\), and the former start \(u_g\), satisfy
\[
 u_i+s\le u_i+p_i\le u_g\le r_g+H\le r_i+H .
\]
All shifted jobs meet release and window constraints, remain disjoint, and
finish by \(u_g+s\). Remove \(g\) at the front. All starts left are at least
\(a+s\) and the net loss is one.

\emph{One long.} A comparison short start before \(c\) would have triggered
an urgent switch or remained startable at \(c\). No short is startable at \(c\)
in this branch. Thus \(E\) contains at most one long. The selected long is
the oldest relevant long. Lemma~\ref{le:exchange} charges at most one.

\emph{Long followed by short.} At most one relevant short was released before
\(c\), or an urgent or two-short decision would already have intervened.
At most one job can start in \([c,c+s)\). An opening long job ends no earlier than
\(c\). A short followed by a long ends no earlier than \(c+s\). If the opening
two jobs are short, the second starts at or after \(c\). Thus
\(|E|\le2\). Let \(e_L,e_s\) count the two types in \(E\).
The oldest relevant job of each type was selected, so the loss is at most
\(\max(e_L,1)+\max(e_s,1)\le3\).
\end{proof}

\begin{lemma}[Switching to two shorts]\label{le:switch}
A group that immediately switches to two shorts costs at most three jobs.
\end{lemma}
\begin{proof}
The second comparison short cannot start before \(b\). This follows from
the group start if \(b=a\), and from the availability of at most one earlier
short if \(b>a\). Let \(f=b+2s\). Four starts before \(f\) require three
finishes before \(f\). If a long is among the opening two, the opening three
require \(L+2s\) work and finish at or after \(c+2s>f\). If the third is the
earliest long, it finishes at or after \(b+s+L>f\). If all three are short, the
third finishes at or after \(b+2s=f\). Thus \(|E|\le3\).

The two chosen shorts are the oldest relevant shorts. Any previously usable
short remains startable at \(b\), and future shorts have later windows. If
\(e_L\le1\), the loss is at most \(e_L+\max(e_s,2)\le3\). Otherwise the second
long cannot start before \(c\), hence \(f>c\). The switch could only have been
triggered by \(\ell_{(2)}<a+2L+s\) in line~\ref{alg:separated:pair}. With \(|E|=3\), these three take at least \(2L+s\)
time, too late for either selected short to occupy a later slot. With
\(|E|=2\), both early jobs are long. If both selected shorts were later, the
second would start at or after \(a+2L+s>\ell_{(2)}\). In either case clearing the
early slots and the necessary selected identities costs at most three.
\end{proof}

\begin{lemma}[Keeping the long after two shorts appear]\label{le:keep}
In the commitment branch (lines~\ref{alg:separated:commit}--\ref{alg:separated:continue}
of Algorithm~\ref{alg:separated}), a long and one short cost at most three
jobs. A long and three shorts cost at most six.
\end{lemma}
\begin{proof}
If \(f=c_s=c+s\), every relevant short other than the earliest one has latest start
later than \(c+2s\). At most two relevant shorts have been released by \(c_s\),
or two would still be startable. Four starts before \(c_s\) would require a
long among the opening three, which could finish no earlier than \(a+L+2s>c_s\).
A third long can start only at or after \(a+2L>c_s\). Thus \(|E|\le3\) and
\(e_L,e_s\le2\). The two selected jobs are oldest in their classes. The loss
is at most \(\max(e_L,1)+\max(e_s,1)\le3\).

If \(f=c+3s\), then \(b+2s>c\). Two initial comparison shorts cannot finish
before \(b+s\) since the second cannot start before \(b\). If one of the two
is long, the two need at least \(L+s\) time. In either case the sixth finish
is at least \(b+5s>f\), so \(|E|\le6\). A fourth long cannot start before
\(a+3L\ge c+3s=f\), using \(2L\ge3s\). Thus \(e_L\le3\). The chosen long is
oldest. The earliest short can wait until \(c\) and the others until \(c+2s\),
so the chosen three are the oldest relevant shorts.

If \(e_L\ge1\), the loss is at most
\(e_L+\max(e_s,3)=\max(|E|,e_L+3)\le6\). If \(e_L=0\) and \(e_s\le5\), the loss is at
most \(1+\max(e_s,3)\le6\). It remains to consider six early shorts. Here
\(b>a\), since \(b=a\) would imply \(L<2s\) and \(f-a=L+3s<5s\), too short
for six starts. At most one of the six was released before \(b\). Begin by filling
all needed late short slots as in Lemma~\ref{le:exchange}. At most three of
the six are selected or have just been used as replacements. At least three
remain, at least two released at or after \(b\). If the selected long \(g\)
has a late slot, put one such unused short in it. Its earlier start proves
it has arrived, its release satisfies \(r_i\ge b>a\ge r_g\), and it fits
inside the longer slot. If \(g\) has no
late slot, no extra deletion is needed. The net cost in both cases is six.
\end{proof}

Start with an optimal schedule and apply Lemmas~\ref{le:exchange}--\ref{le:keep}
until the comparison suffix is empty. Each nonempty group completes a job
in finite time. A future start in the comparison suffix would also enable
the algorithm to open another group, since it retains unfinished identities.
If \(m_j\) counts groups completing \(j\) jobs on input \(I\), the bound for this algorithm is
\begin{equation}\label{eq:sum}
 \OPT(I)\le m_1+3m_2+6m_4\le\tfrac32(m_1+2m_2+4m_4)=\tfrac32\ALG(I) .
\end{equation}

\subsection{When the second length appears}\label{sub:reveal}
\begin{lemma}[A common equal-length prefix]\label{le:fifo}
As long as all revealed jobs have one length \(p\), each applicable algorithm
executes FIFO. Whenever free, start the oldest startable unfinished job
and run it to completion. FIFO attains \(\OPT(I)\) on an entirely equal-length
input \(I\).
\end{lemma}
\begin{proof}
With equal lengths, continuing a job after positive work always gives an
earlier finish than a fresh start. Ties at release use the fixed order. The
grouping algorithm dispatches oldest shorts one by one for \(p=s\), and oldest longs
one by one for \(p=L\). For reservations before locking, \(c\le t+p\) rules out
a switch for earlier completion. If appending fails, every old latest start
is at most \(t+H<c\le t+p\), so a reversed pair also fails. Once locked,
equal lengths permit neither shortening a waiting slot nor strictly advancing
the running tail's finish. Each new job is appended in order or skipped.
A skipped job has \(F>t+H\) with the machine fully occupied through \(F\)
by earlier reservations whose slots never move up. FIFO would find that job
expired on reaching it. Thus the actual starts and identities agree.

From a dispatch time with an already aligned optimal prefix, an interval
without any startable identity is also idle for its suffix. The FIFO choice
\(g\) can finish no later than its opening job \(h\). If \(g=h\), move \(g\)
forward. If \(g\) is absent, replace \(h\) by \(g\). Otherwise \(h\) has
release no earlier than \(g\) and fits in the former slot of \(g\). Move \(g\)
to the FIFO start and \(h\) to that later slot. This preserves releases,
windows and score. Iterate over completions.
\end{proof}

\begin{proof}[Proof of Theorem~\ref{front:two}]
Consider the replay in line~\ref{alg:two:replay} of Algorithm~\ref{alg:two}.
The replay ends at \(T^-\). Credit any completion and reveal the
whole batch at \(T\) just once. By Lemma~\ref{le:fifo}, physical runs match by identity and start,
including a run that crosses \(T\). The replay therefore recovers
the chosen subrule's state, including pending reservations and
the start of any incumbent. A mixed initial batch has an empty
replay. Counting each physical completion once makes the subsequent
schedule exactly that of the selected subrule from the beginning.
Its guarantee follows from Lemmas~\ref{le:long},
\ref{le:pair}--\ref{le:tail}, and
\ref{le:exchange}--\ref{le:keep} with \eqref{eq:sum}.
An input revealing only one length is optimal by Lemma~\ref{le:fifo}.
Both scores vanish on the empty input.
Theorem~\ref{ub:two}, scaled to this \(H\), gives the reverse
inequality even for an announced pair.
\end{proof}

%% file: sections/app_pw.tex
\section{The pairwise-sum region}\label{pw:section}

This appendix proves Theorem~\ref{front:pair}. We first state
\RaceReserve{} in full. Appendix~\ref{pw:group-section} bounds the
offline loss of a single group (Lemma~\ref{pw:group}),
Appendix~\ref{pw:sum} sums over the groups and proves the matching bound
on each menu, and Appendix~\ref{pw:threshold} proves
Corollary~\ref{front:threshold}.

Put \(A=\ALG(I)\) and \(O=\OPT(I)\).
A low job has \(2p_j<H\). There can be only one low length; record
it as \(x\) when a batch reveals it. Always record batches,
including during commitments, and retain the set of short lengths seen.
Use the event order of Section~\ref{sec:model}. At a group end clear the group state and reconsider all unfinished
identities. If idle with no startable job, wait. The cancellation test
finds a pair whenever one is feasible: the oldest can occupy the
earlier slot, and a job displaced from it has no earlier latest start.
There is no dispatch event at a stored cutoff solely because time reaches it.
\begin{algorithm}[tbp]
\small\caption{\RaceReserve{}: Race and Cancel}\label{alg:race-cancel}
\begin{algorithmic}[1]
\State At group start or an uncommitted race arrival \(t\), rank incumbent and startable waiting jobs by \(F\)
\State On ties prefer the incumbent, then release and index. Let \(g,f\) be the leader and its projection
\State If \(f<\ell_g\), take the earliest-ranked \(J\) with \(p_J>p_g\) and \(C=F_J\le\ell_g\), if any
\State Without a reservation, run or continue \(g\), committing if low. Its finish ends the group
\State Otherwise store \((\tau,g,f,C)=(t,g,f,C)\) and start or continue \(J\)
\State At \(b=\tau\) and each later batch \(b<C\), if \(x\) is known and
\State \quad either \(\{x\}\) is the set of short lengths seen or \(b+x<C\), test the pair below. Else keep \(J\)\AlgLine{alg:race-cancel:gate}
\State \quad Take the oldest startable low \(u\) at \(b\), then the oldest other low \(v\) startable at \(b+x\)
\State \quad If both exist, run \(u,v\) at \(b,b+x\) and end the group. Otherwise keep \(J\)
\end{algorithmic}
\end{algorithm}
\begin{algorithm}[tbp]
\small\caption{\RaceReserve{}: Keep}\label{alg:keep}
\begin{algorithmic}[1]
\State At completion \(C\) minimize \(r_j+p_j\) over \(r_j\in(\tau,C]\) satisfying \(r_j+p_j<f\)
\State If none, use \(j=g,F=f\). Otherwise set \(F=r_j+p_j\). Set \(E_0=C+p_j\)
\State At \(C\) and each later arrival while running \(j\), if \(x\) is known,
\State \quad \(x<p_j<H\) and \(E_0>F+2x\), set \(R=E_0-2x\) and apply the following event tests
\State \quad At \(C\), check for a replacement once before dispatch\AlgLine{alg:keep:completion}
\State \quad After \(C\), check only at an arrival with \(C<t<R\)\AlgLine{alg:keep:arrival}
\State In either check, choose the oldest startable low job with \(r_i<R\), if any
\State If a replacement is chosen, run it from scratch to completion. In all other cases start or continue \(j\)
\State End the group at the second completion
\end{algorithmic}
\end{algorithm}

\subsection{Comparing one group}\label{pw:group-section}

\begin{lemma}[\RaceReserve{} group bound]\label{pw:group}
Start a group at time $T$ with no inherited attempt or
reservation and with the true history of revealed lengths,
original windows, and already completed identities. Let $D$
be its end, and let $G$ be the set of its successful identities.
Let $Q$ be any feasible schedule with all starts at or after $T$
that excludes every identity completed online in a preceding
group, including any completion credited at $T$ before the new
group starts. There is a feasible schedule $Q'$ using only
identities of $Q$ outside $G$, with all starts at or after $D$.
Thus $Q'$ excludes every identity completed online through this
group, and
\[
 |Q|-|Q'|\le
 \begin{cases}1,& |G|=1,\\3,& |G|=2.\end{cases}
\]
\end{lemma}

Throughout the proof of the lemma, remove the unsuccessful attempts
from $Q$. For each identity not completed online in a preceding
group, define
$v_i=\max(T,r_i)$. Call it comparable if $v_i\le \ell_i$, including
identities yet to be revealed. Put $e_i=v_i+p_i$ and
$F=\min_i e_i$ over the comparable jobs. Write $s_i$ for the
$i$th start of $Q$. The second start $s_2$, if present,
satisfies $s_2\ge F$. A start strictly before $D$ is early, and a start
at or after $D$ is late. We delete early slots and remove online
identities in late slots, exchanging uncompleted identities of $Q$
into late slots where necessary.

\paragraph{Ordinary completion.}
The running projection in the race equals the smallest $e_i$
of the comparable jobs seen to date. At $T$ all startable
candidates become usable in this group. At a later event
the projection of an old candidate restarted now can only go
up, and newly released jobs can start at their $v_i$. The tie
preserves the running attempt. Thus a successful ordinary job
started at $v_g$, and it completes at $F$. Committing to a
race winner with the smallest length preserves the
invariant, since no later arrival can improve its projection.

For a one-point group, write $a=v_g$ and $z=F$. There can be
at most one early slot. If there is no early slot or if $g$
has no late slot, delete the required slots directly at cost
at most one. Otherwise let $B$ be the early job. Then
\[
 z\le e_B\le\operatorname{end}_Q(B)
 \le\operatorname{start}_Q(g)\le \ell_g .
\]
Suppose $g$ was an uncommitted race winner. If
$p_B\le p_g$ and $r_B\ge r_g$, replace $g$ in its late slot by
$B$. If $z=\ell_g$, all inequalities in the chain are equalities.
The case $v_B<a$ is impossible, because the earlier projection
at most $z$ would have prevented a tie from changing to $g$.
If $v_B>a$ then $B$ is shorter and released later. If
$v_B=a$ the lengths coincide, and the tie by earliest
release gives $r_B\ge r_g$. These cases permit the exchange.

Suppose now $z<\ell_g$ and the direct exchange fails. If $a=T$
and $r_B\le T$, a shorter job, or a job of equal length
released earlier, would have won the initial race. Thus $B$
is longer and its projection is at most $\ell_g$, so a reservation
would result. If $a=r_g>T$ and $r_B<a$, the new $g$ must
strictly beat the running projection, which is at most
$e_B\le \ell_g$. The running job must have a larger full length
than $g$, because even its remaining work exceeds $p_g$.
It would induce a reservation. If $a=r_g=r_B>T$, failure of
the direct exchange means $B$ is longer, again causing a
reservation. If $r_B>a$, it arrives no later than its own early
slot and therefore during the attempt of $g$. It must be
longer for the exchange to fail, and $r_B+p_B\le \ell_g$ would
cause a reservation when it arrives. Each case contradicts
the one-point group.

If $g$ was a committed low job, consider all its predecessors
$B$ in $Q$. Each completes by $\ell_g$. Each has $r_B\ge r_g$
and original start at least $a$. Indeed, if $a=T$ and
$r_B<r_g$, a same-length job would win the tie, and a longer
one would trigger the reservation since
$F=T+x<T+p_B\le \ell_g$. If $a=r_g>T$ and $r_B<a$, the
running projection argument just given applies. Move $g$
to start at $a$. Keep its predecessors' order, starting each
at the larger of its old start and the completion of its
new predecessor. Inductively each starts at most $x$ later
than before. Since all lengths are at least $x$, its new
start is at most its old completion, hence at most the old
start of $g$ and at most $\ell_g\le \ell_B$. The last moved job
finishes by the old completion of $g$, so later jobs stay
unchanged. Delete the moved $g$. All retained starts are
at least $a+x=D$ and the loss is one.

\paragraph{Reservation inequalities.}
At creation of a reservation,
\[
 \tau<F\le f<C\le \ell_g\le\tau+H.
\]
All seen completions exceed $\tau$, as do the earliest
completions of future jobs. If $J$ was running, a projected
tie at $f$ would have made it win. Otherwise its full length
exceeds $p_g$, and its projection $C$ exceeds
$\tau+p_g\ge f$. If \RaceReserve{} keeps the reservation through $C$,
it considers every improving arrival in $(\tau,C]$.
A job released after $C$ has $e_i>C>f$ and cannot
improve the minimum. Thus the $F$ recorded at $C$
is the minimum of the $e_i$. If $j=g$, $F=v_g+p_g$ and $C\le \ell_g$.
If $j\ne g$, then
$\tau<r_j<F\le f<C\le\tau+H<\ell_j$, and
$r_j+p_j<f\le\tau+p_g$, so $p_j<p_g$. In either case,
\begin{equation}\label{pw:reservation}
 F=v_j+p_j,\qquad p_j\le p_g<H,\qquad
 C\le \ell_j\le F+H-p_j,\qquad E_0\le F+H .
\end{equation}
Here $p_g<H$ follows from $f=v_g+p_g<\ell_g$.
In particular the planned second start at $C$ is feasible.

If the input has no low jobs, a two-point group keeps the
reservation and ends at $D=E_0$. The opening job has
$p_J>p_g\ge H/2$, so
$\ell_J\le C+H-p_J<C+H/2\le D$, and $J$ has no late slot.
The fourth start of $Q$ is at least $F+H\ge D$.
With three early slots the third job also finishes at or
after $F+H>\ell_j$, leaving no late occurrence of $j$.
With at most two early slots, deleting one additional
late occurrence costs at most three.

\paragraph{The release bound for low jobs.}
For the remaining cases let $x<H/2$ be the low length
in the full input, and put $m=H-x$ and $B=C-H$.
Every nonlow job needs at least $m$, and $2m>H$.
In particular $s_3\ge F+x$ and $s_4\ge F+2x$. For
all comparable identities in a reservation group,
\begin{equation}\label{pw:age}
 p_i=x\ \Longrightarrow\ r_i\ge B,\qquad
 p_i\ne x\ \Longrightarrow\ e_i\ge C-x .
\end{equation}
As $\tau\ge B$, consider jobs released strictly before
$\tau$. If $\tau=T$, $v_i\ge B$ gives the nonlow
bound. If any comparable old low job exists then all
such jobs are startable at $T$, and $g$ is the oldest
low job. Thus $r_i\ge r_g\ge C-H$ for the old low jobs.

Suppose $\tau>T$ and $g$ is starting from scratch.
The running projection $P$ just before creation must
satisfy $P\ge C$. Otherwise $g$ strictly beats the
running job, whose remaining work already exceeds
$p_g$. The running job would qualify for reservation
with projection $P<C\le \ell_g$, ahead of $J$. The race
projection invariant gives $e_i\ge P\ge C$ for earlier
comparable jobs. An earlier low job would have
$e_i\le\tau+x\le f<C$, which is impossible.
If instead $g$ was already running at $\tau>T$,
it was not committed as a low winner, so $p_g\ge m$.
With $a=v_g$, $C\le \ell_g\le a+H$ gives $a\ge B$.
Earlier nonlow jobs have $e_i\ge f=a+p_g\ge C-x$.
Earlier comparable low jobs have $v_i+x\ge f>a+x$,
so $r_i=v_i>a\ge B$. For jobs released at or after
$\tau$ both bounds follow from $\tau\ge B$. This proves
\eqref{pw:age}. In particular each comparable low job's
latest start is at least $C$.

\paragraph{Canceling a reservation.}
Suppose cancellation starts $u,v$ at $b,b+x$, ending
at $D=b+2x$. We show that $s_2\le b$ forces the
opening job of $Q$ to be $u$, and that $s_2<b$ forces
its second job to finish strictly after $b+x$.
When $b=\tau$ we have $s_2\ge F>b$.

If $b>\tau$ and the history includes another short
length, the gate in line~\ref{alg:race-cancel:gate}
of Algorithm~\ref{alg:race-cancel} requires $b+x<C$. No nonlow job
can finish by $b$, by \eqref{pw:age}. There is at
most one comparable low job released strictly
before $b$. Otherwise the two would be known at
$\max(\tau,r_i,r_j)<b$ with latest starts at least $C$,
so they could already run consecutively and the gate
would have allowed cancellation. This sole old low
job, if any, is $u$. With $s_2<b$, the second job
can only be nonlow and finishes no earlier than
$B+x+m=C>b+x$.

If $b>\tau$ and $x$ is the only short length known at
$b$, the trigger $g$ has length $x$, while $J$ is long,
with length at least $H$. There is no comparable low
job released before $\tau$. For $\tau>T$ this follows
from the bound $P\ge C$ for a trigger starting from
scratch. For $\tau=T$, a reservation of a long job from
an empty machine gives $C=T+H$, $r_g=T$, and $g$ is
the oldest low job. Earlier long jobs cannot finish
before $C$, by the bound $P\ge C$ or by the $H$
units required at group start. Long jobs released
from $\tau$ also take at least $H$. Two low jobs
released strictly before $b$ would have triggered
cancellation when both were known. The older can
wait until $C$, and the newer can start $x$ after
its own release. Hence $s_2\le b$ again forces the
opening job to be the sole old low job $u$. When $s_2<b$,
the second job is long and completes at or after
$\tau+x+H\ge C+x>b+x$.

If $s_2\ge b$, then $s_4\ge b+2x=D$. If $s_2<b$,
the second job finishes after $b+x$, also giving
$s_4>D$. There are thus at most three early slots.
Deleting them suffices if no late slot repeats an
online job. With one repeated job and at most two
early slots, delete that late slot too. For three
early slots and one late repetition, the third early
job must finish by the late job's latest start, at most
$b+H$.

\begin{itemize}
\item If $s_2>b$, the second and third jobs must both
be low, since otherwise their work is at least
$m+x=H$. For late $u$, use an uncompleted early
low job among these two. If it is released by $b$,
it is startable at $b$, so it has release no earlier
than $r_u$ by the oldest rule. If it arrives later,
the order is immediate. For late $v$, use the third
early job if it is distinct from $u$. Its early
start is after $b+x$, so it either arrives after $b$
or was startable for the second slot at $b+x$ and
has release no earlier than $r_v$. If the third job
is $u$, its latest start makes any second
early low job released by $b$ startable at $b+x$,
because $u$ is oldest. Use that second job in
place of $v$.

\item If $s_2=b$, the opening job is $u$, so the only
late repetition is $v$. At least one of the second
and third early jobs is low, since $2m>H$.
The uncompleted low job has release at least $b$
because there was at most one earlier low job.
It can replace $v$.

\item If $s_2<b$, the opening job is $u$, the second
finishes after $b+x$, and the third must be low to
finish by $b+x+m=b+H$. This uncompleted low job
also has release at least $b$ and can replace $v$.
\end{itemize}

Each replacement has the same length as the repeated job,
arrives by its own original early start and has a latest start
at least as late as the repeated job's. It therefore fits the
late slot. Finally suppose both $u,v$ occur in late
slots. The earlier of those starts is at most $b+H-x=b+m$,
since the other is at least $x$ later. If $Q$ has a
second early slot then $s_2>b$, for otherwise its
opening job would be $u$, already late. The second
and any third early job must finish by the earlier
late start. They must be low, as a nonlow one
starting after $b$ could not finish by $b+m$. By
the oldest order the second early low job can replace
$u$, and the third, if present, can replace $v$ since
it starts after $b+x$. They are distinct and both
released before either late slot. With zero, one,
two, or three early slots this restores respectively
zero, zero, one, or two late slots, leaving a loss
of at most three.

\paragraph{Keeping the reservation with a low second job.}
From the reservation we have $p_J>p_g\ge x$ and hence
$p_J\ge m$ and $\ell_J\le C+x$. When $j$ has length $x$,
the group ends at $D=C+x$. If $s_4<D\le F+H$, the
second and third jobs must be low, since they start
at or after $F$. Then $s_2<C-x$ and
\eqref{pw:age} implies the opening job is also low.
The opening two jobs both have latest starts at least
$C$ and would be known by
$\max(\tau,r_1,r_2)\le s_2<C-x$, where the indices
here are in offline order. At that event two low
starts were feasible and the gate allowed cancellation.
Thus there are at most three early slots.

If there are three early slots and $j$ occurs late,
$\ell_j\le F+H-x$ forces the second and third early
jobs to be low. The planned $j$ is among the oldest
comparable low jobs. If $j\ne g$, then
$F=r_j+x$ with $r_j>\tau\ge T$, and an older comparable
low job would decrease $F$. If $j=g$, the initial
race at $T$ chooses the oldest, or it wins by starting
from scratch at $\tau>T$, where there are no older
comparable low jobs by the argument for \eqref{pw:age}.
Thus an uncompleted early low job can replace late $j$.

If $J$ occurs late, the inequalities force
$p_J=m$, $\ell_J=D=C+x$, and $r_J=C-m$.
Since $p_g<p_J$, the trigger must be low. It is not
an already committed race winner, so $F=f=\tau+x$,
$j=g$, and $C\le\tau+m$. The late slot of $J$ is
exactly $D$ and cannot coexist with a late slot of
$j$. Such a slot would need to follow $J$ and start
at or after $D+m=C+H>\tau+H\ge \ell_j$, since $r_j\le\tau$.
If there are
three early slots, the second and third jobs have
combined work at most $D-F=C-\tau\le m$. Both
must be low. At creation, $\tau+x<C$, and every
comparable low job can wait until $C$. Among the comparable
low jobs only $j$ can be known then, since a pair would have
caused cancellation. Thus one of the two early low jobs
is distinct from $j$ and released after $\tau\ge r_J$.
It can fill the slot of $J$ at $D$, using less work
and meeting its start window. In all cases the loss
is at most three.

\paragraph{Keeping the reservation with a nonlow planned second job.}
Here $p_J>p_g\ge p_j\ge m$. Hence $\ell_J<C+x\le D$,
so the only possible late repetition is the job actually
completed second. From \eqref{pw:reservation} we obtain
\begin{equation}\label{pw:late}
\begin{gathered}
 T\le F-p_j<F-x,\qquad C\le F+H-p_j\le F+x,\\
 r_i\ge F-x,\qquad \ell_i\ge F+m>C\quad\text{for every comparable }i\text{ with }p_i=x.
\end{gathered}
\end{equation}
The low release bound uses $v_i+x\ge F$ and $T<F-x$.

If the algorithm completes $j$, the condition
$E_0\le F+2x$ immediately excludes a fourth early
slot. Otherwise a fourth start strictly before
$E_0\le F+H$ would force the second and third jobs
to be low, with the second one's release no later than
$s_2<E_0-2x=R$. If already released at $C$, it can
start there by \eqref{pw:late}, so line~\ref{alg:keep:completion}
of Algorithm~\ref{alg:keep} checks it even if $R\le C$.
If released later, its arrival is before $R$ and line~\ref{alg:keep:arrival}
checks it. In either case it triggers a replacement, a contradiction. Three
early jobs also exclude a late $j$, because the
third finishes at or after $F+2x>\ell_j$.

If $j$ is replaced by $k$ at $C$, the end is
$D=C+x\le F+2x$, so there are at most three early
slots. With three and a late $k$, its latest start
satisfies $\ell_k<R+H=E_0-2x+H\le F+2m$.
Since $s_2\ge F$, the second and third early jobs
cannot both be nonlow. Take an uncompleted low
job $q$ among them. If it was released by $C$ and
its release is less than $R$, it was startable by
\eqref{pw:late}, so $r_q\ge r_k$ by the oldest
choice. If it arrives after $C$, or its release is at least $R$,
this order holds as well. It fits the late slot
of $k$.

If replacement occurs at $C<t<R$, then
$R\le F+H-2x<F+m$. All comparable low jobs are
released at or after $t$. Otherwise they would
have triggered an earlier replacement at $C$
(line~\ref{alg:keep:completion} and \eqref{pw:late})
or at their own earlier arrival (line~\ref{alg:keep:arrival}).
If the second offline job is low, it finishes at
or after $t+x$. If nonlow, it finishes at or after
$F+m\ge R+x>t+x$. Thus at most two jobs start
before $D=t+x$. One late repetition still gives
a loss of at most three. This exhausts the cases of
Lemma~\ref{pw:group}.

\subsection{Summation and a matching fixed-menu bound}\label{pw:sum}

Start with an optimal offline schedule. After each group,
Lemma~\ref{pw:group} leaves a comparison that excludes every
identity completed online through that group, including a
completion at the next group start if the groups abut. No
unfinished job can start during an idle gap, so every retained
start is at or after the next group start. At the end no such
job remains. If $n_1,n_2$ are the
numbers of one- and two-point groups, respectively, then
\[
 O\le n_1+3n_2,\qquad A=n_1+2n_2,\qquad 3A-2O\ge n_1 .
\]

For the upper bound, fix a menu as in Theorem~\ref{front:pair}
and put $s=y$. Since $x<y$ and $x+y\ge H$, we have
$H/2<s<H$. Set
\[
 b=L-H+(H-s)/2,\qquad a=b+2s-H,\qquad
 r_*=L+s-H,\qquad c=(a+r_*)/2 .
\]
Then $L-H<b<L-s$, $0<b<a<c<r_*<L$, and $r_*<b+s$.
A common prefix releases $(0,L),(b,s),(a,L)$, where a
pair denotes release and length. The early branch
adds $(c,s)$ and the late branch adds $(r_*,L)$.

On the early branch, the two short jobs and the long job
released at $a$ can start at $b,b+s,a+H=b+2s$. If either
of the opening two jobs in a three-success schedule were
long, the third would start at or after $L+s=r_*+H>c+H$,
beyond every latest start. Thus both short jobs must come
before either long job, and the final long job's latest start is at most
$b+2s$. This forces the earlier short job to run from $b$,
followed immediately by the second. On the late branch
the initial long job, the only short job, and the long
job released at $r_*$ can start at $0,L,L+s$. In any
three-success schedule the opening two jobs need at least
$L+s$, and the latest possible third start is $r_*+H=L+s$.
This forces the earlier long job to run from zero and the
short job to follow it. Four successes are impossible
in either branch since the opening three jobs would take
more time than the last possible start. The two forced
successful schedules require different jobs running
through $(b,c)$ on the common history. A deterministic
algorithm therefore earns at most two points on at least one
branch, even with interruptions and restarts available.

To make every length appear, add an isolated
length-$x$ job at the outset. Then append $N$ copies of the two-branch
construction. Separate the copies so that each starts after
the latest possible completion of any previous job. For a
fixed deterministic algorithm, choose the worse branch from its
actual history at the start of each copy. This specifies
one finite input, with $A\le1+2N$ and $O=1+3N$.
Any strict ratio above $2/3$ fails for sufficiently large
finite $N$, proving the claimed equality.

\subsection{A lower threshold on all lengths}\label{pw:threshold}

\begin{proof}[Proof of Corollary~\ref{front:threshold}]
Any two distinct processing times sum to at least \(4H/3>H\).
Hence every such input lies in \(\mathcal P\). Theorem~\ref{front:pair}
gives \(\ALG\ge(2/3)\OPT\) for \RaceReserve{}, with additive loss zero.

For the converse, measure time in units of \(H/24\), so the slack is
\(24\). Use the fork in Appendix~\ref{pw:section} with
\((x,y,L)=(16,20,24)\). Only the last two lengths are needed.
The common jobs \(A,B,C\) have
\((r_j,p_j)=(0,24),(2,20),(18,24)\), respectively.
Add \(D=(19,20)\) on the early branch or \(E=(20,24)\) on the late branch.
Feasible schedules are \(B\at2,D\at22,C\at42\) and
\(A\at0,B\at24,E\at44\), where \(J\at s\) denotes a start at \(s\).
Four successes would require the fourth successful attempt to start
at or after \(60\), past every latest start.

On the early branch a length-\(24\) job among the first two successes
would force the third start to be at least \(44>43\). The two
length-\(20\) jobs must therefore finish by the last possible start
of a length-\(24\) job, \(42\), forcing \(B\) to run from \(2\).
On the late branch the first two successes need at least \(44\) units
by time \(44\), forcing \(A\) to run from zero. These uninterrupted
attempts conflict on \((2,19)\), before the branches can be distinguished.

Space the blocks \(69\) units apart, past every deadline in the
preceding block. For any deterministic rule and any integer \(m\ge1\),
choose a branch giving at most two successes in each block from the
actual history so far. This defines a finite input. The blocks have
disjoint scheduling intervals, so \(\ALG\le2m\) and \(\OPT=3m\).
For every \(\rho>2/3\) and fixed \(b\ge0\), taking
\((3\rho-2)m>b\) violates \(\ALG\ge\rho\OPT-b\).
\end{proof}

%% file: sections/app_ub.tex
\section{Upper bounds from common release histories}
\label{ub:section}

We prove the upper bounds in Theorems~\ref{front:two}
and~\ref{front:fork} by forcing different actions on a common history,
and then prove Proposition~\ref{front:quota} by following the algorithm
on two inputs. Appendix~\ref{ub:two-section} treats two lengths
(Theorem~\ref{ub:two}), Appendix~\ref{ub:six-construction} the six-job
fork behind the \(3/5\) cap (Theorem~\ref{ub:six}),
Appendix~\ref{ub:families-section} the menu families F1--F3
(Theorem~\ref{ub:families}) and Appendix~\ref{ub:quota} the quota rules.
Throughout, $J@s$ denotes a successful, uninterrupted attempt on job $J$
starting at time $s$.

\subsection{Two lengths}\label{ub:two-section}

\begin{theorem}\label{ub:two}
For $H=50$, even with lengths $24$ and $30$ announced, every
deterministic algorithm has a three-job input $I$ on which $\ALG(I)\le\tfrac23\,\OPT(I)$.
Both lengths appear on each such input in the construction. Scaling
gives $\rho^*_2\le2/3$ for every fixed $H>0$.
\end{theorem}

\begin{figure}[htbp]
\centering
\input{figures/fork2.tex}
\caption{At \(H=50\), the two three-job leaves force
different actions on the shared interval \((2,3)\)
(Theorem~\ref{ub:two}). The shared releases are \(r_A=0\)
and \(r_B=2\), with lengths \(30\) and \(24\).
Each \(J\at s\) marks a start of \(J\) at \(s\). Early adds a length-\(24\) job at \(r_C=3\). Late adds one
length-\(30\) job at \(r_D=4\). Stop illustrates a schedule for
the shared prefix. Early requires \(B\) throughout the marked
interval and Late requires \(A\). The final starts are
\(\ell_A=50\) and \(\ell_D=54\), respectively.}
\label{ub:two-figure}
\end{figure}
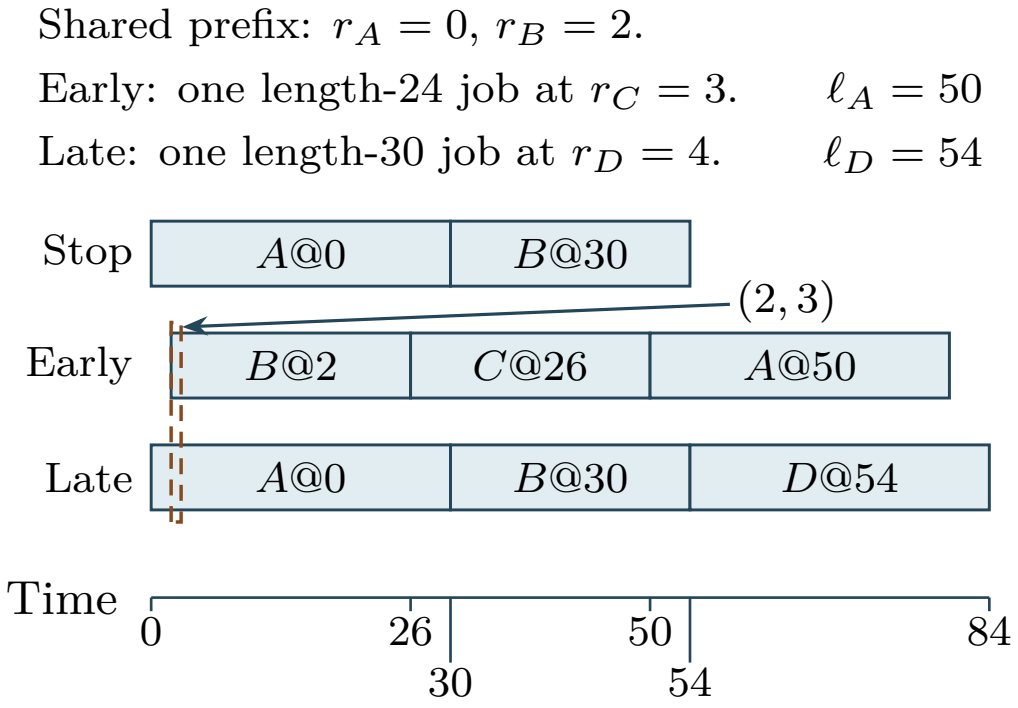

\begin{proof}
Both leaves begin with $A$ of length $30$ released at zero and $B$ of
length $24$ released at two. The early leaf adds $C$ of length $24$
at three. The late leaf adds $D$ of length $30$ at four.

On the early leaf, a full schedule must put $A$ last. If $A$ goes
at the head of the schedule, the last short job starts no earlier than $54$, after the latest starts of both
short jobs. If $A$ goes second, the last short job starts no
earlier than $56$. With $A$ last, the two short jobs must finish by
$50$. This requires $B@2,C@26,A@50$. On the late leaf, the earliest
last starts in the orders $ADB,BAD,BDA,DAB,DBA$ are respectively
$60,56,56,64,58$, all beyond the corresponding latest starts
$52,54,50,52,50$. The only remaining full order $ABD$ forces
$A@0,B@30,D@54$. Thus the two leaves require different jobs throughout
$(2,3)$, during which their observations coincide.

The two full schedules just described attain three each, and each
leaf contains only three jobs. A deterministic algorithm can realize
at most one of the required actions and therefore earns at most two
on some leaf. See Figure~\ref{ub:two-figure}.
\end{proof}

\subsection{Three lengths}\label{ub:six-construction}

\begin{theorem}\label{ub:six}
For $H=25$, the announced menu $M=\{8,12,39\}$ has $\rho^*(M)\le3/5$.
At most six jobs suffice without a requirement that all three lengths
appear. The bound remains valid when each complete input contains
all three lengths. Scaling gives $\rho^*_3\le3/5$ for any fixed
$H>0$.
\end{theorem}

\begin{proof}
In the following table a pair $(t,p)$ specifies a release and its
length. The stopping leaf contains only $A,B$. Both
continuations add $C,D$ and then their respective final batch.
\[
\begin{array}{c|c|c|c}
 A,B & C,D & \text{Early batch }X_1,X_2 & \text{Late batch }Y_1,Y_2\\
 \hline
 (0,39),(14,12)&(26,12),(27,8)&(28,8),(28,8)&(33,12),(33,12)
\end{array}
\]

\paragraph{Stopping leaf.}
Completing $B$ before $A$ would miss $A$'s latest start $25$,
since $B$ cannot finish before $26$. Completing both therefore
forces $A@0$ followed by $B@39$, the last legal start for $B$.
An algorithm that cannot earn both loses on the stopping leaf.
Otherwise it has executed $A$ continuously through time $26$,
and $A$ cannot be restarted from that time. If $A$ is abandoned,
successful short attempts start at or after $26$.

\paragraph{Required actions on the continuations.}
If $A$ completes, a third short after it cannot start before $55$
on the early leaf or $59$ on the late leaf. The latest short starts
are $53$ and $58$, respectively. On the early leaf without $A$,
a length-$12$ job among the opening three short jobs would force the
fourth start to be at least $26+12+8+8=54$, after the latest start of every short
job on that leaf. Four successes therefore require the three
length-$8$ jobs at the head of the schedule, followed by a length-$12$ job with latest
start at most $51$. The three length-$8$ jobs consume
$24$ units and the earliest available one is $D$ at $27$, so $D@27$
is forced. On the late leaf the opening three of four short jobs
consume at least $32$ units. The fourth starts by $58$, so the opening
job must start by $26$. It is $B$ or $C$, running from $26$ to
$38$. The leaves therefore require different jobs throughout
$(27,28)$.

\paragraph{Common history.}
The earliest differing release is at $28$. Before that release both
leaves reveal the same identities at the same times. Determinism
forces the same actions throughout $(27,28)$, leaving one
continuation with at most three completions.

\paragraph{Offline optima.}
The stopping optimum is two by the displayed forced order. The
early leaf attains five with
$B@14,D@27,X_1@35,X_2@43,C@51$.
The late leaf attains five with
$B@14,C@26,D@38,Y_1@46,Y_2@58$.
All five starts on each list lie in the original windows.
Every short job's earliest completion exceeds $25$, so an offline
schedule that includes $A$ starts it before all short successes.
The capacity bounds for the two continuations then show that it
cannot obtain six. Without $A$ there are just five jobs. Thus the ratio
is at most $1/2$ on a bad stopping leaf and at most $3/5$ on a bad full leaf.
The all-lengths statement follows from the construction below.
\end{proof}

\paragraph{From one strict obstruction to an asymptotic upper bound.}
For any fixed $H>0$, scale the tree by $H/25$ and use the same menu
in $N$ blocks spaced $71H/25$ apart. The largest unscaled deadline is
$70$, so each block starts with the machine empty. From the algorithm's
actual history at each block choose a leaf with
$A_i\le3O_i/5$, where $A_i,O_i$ are its online and offline counts.
The selected leaves define a finite input in $\mathcal I_3$.
Offline optima add, by restriction and concatenation, so
$\ALG\le3\OPT/5$ and $\OPT\ge2N$. For any $\rho>3/5$ and fixed
$b\ge0$, choose $2N(\rho-3/5)>b$. Then $\ALG<\rho\OPT-b$.
This proves the asymptotic cap on $\mathcal I_3$ and $\mathcal I_\infty$.
The six-job restriction is per block.

\subsection{Menu families}\label{ub:families-section}

\begin{theorem}\label{ub:families}
For each of the following families of announced menus $M=\{x,y,L\}$,
we have $\rho^*(M)\le3/5$, including when each complete input contains
all three lengths.
\begin{enumerate}[label=(\roman*)]
\item $y=3x/2$, $4H/13<x<H/3$, and $L>2H-2x$.
\item $H/3<x<y$, $x+y<H$, and $L>H+x$.
\item $5x/3<y<2x$, $3x<H<(5x+y)/2$, and $L>2H-2x$.
\end{enumerate}
\end{theorem}

\paragraph{One construction for (i) and (iii).}
In both families $3x<H<(5x+y)/2$ and $x<y<2x$. Choose $v$ and
$\epsilon$ with
\[
 \max\{H,L+y-H\}<v<L+2x-H
\]
and
\[
 0<\epsilon<\min\left\{H-3x,5x+y-2H,
 \frac{L+2x-H-v}{2},\frac{x}{2},
 \frac{2y+x-H}{2},\frac{y+3x-H}{2}\right\}.
\]
These intervals are nonempty by $L>2H-2x$, $y<2x$, and the stated
slack bounds. Set
\[
 b=v-y,\quad t_D=v+\epsilon,\quad c=t_D-H+3x,\quad
 u=t_D+\epsilon,\quad z=v+2y+x-H .
\]
Release $A$ of length $L$ at zero, and $B$ of length $y$ at $b$.
The stopping leaf ends there. Both continuations release $C$ of
length $y$ at $c$ and $D$ of length $x$ at $t_D$, then either two
length-$x$ jobs $X_1,X_2$ at $u$ or two length-$y$ jobs $Y_1,Y_2$
at $z$. The inequalities imply
\[
\begin{gathered}
 0<b<c<v<t_D<u<z,\qquad H<t_D<u<L,\qquad c+y>u,\\
 u+H<c+y+2x,\qquad u+H<L+2x .
\end{gathered}
\]
Indeed, $c<v$ follows from $\epsilon<H-3x$, and $b<c$ from
$H<y+3x$. The upper bounds on $2\epsilon$ place $u$ before $z$
and before $L+2x-H<L$. The bound $\epsilon<5x+y-2H$ gives
$u+H<c+y+2x$.

\paragraph{Stopping leaf.}
The earliest finish of $B$ is $v>H$. To finish both jobs the
algorithm must therefore start with $A$ no later than
$b+H-L<c$. Its successful attempt cannot finish before $L>u$.
If the algorithm earns both on the stopping leaf, determinism
forces this same run up to $c$ on both continuations.

\paragraph{Required actions on the continuations.}
On the early leaf, completing $A$ leaves at most two short
successes, because $L+2x>u+H$ is too late for a third start.
Without $A$, four successes require the opening three jobs to
be length $x$. With one length-$y$ job among them, the fourth
start is at least $c+y+2x>u+H$. The fourth job must be $B$ or
$C$, whose latest start is at most $c+H=t_D+3x$. This forces
$D@t_D$ to begin the run of three consecutive small jobs,
since $X_1,X_2$ arrive at $u>t_D$. Thus four successes
require $D$ throughout $(t_D,u)$.

On the late leaf, if four successes include $A$, it must start
by $H<t_D$ and finish after $u$. If they consist entirely of
short jobs, the opening three use at least $2y+x$. As the
last start is at most $z+H=v+2y+x$, the opening job must start by
$v$. It is $B$ or $C$, starts at or after $c$, and finishes
no earlier than $c+y>u$.

\paragraph{Common history.}
The two continuations agree strictly before $u$. The early
leaf requires $D$ throughout $(t_D,u)$, and the late leaf
requires $A$, $B$, or $C$ in that interval. A deterministic
algorithm fails to earn four on at least one leaf.

\paragraph{Offline optima.}
The stopping leaf admits $A@0,B@L$ because $b<L<b+H$.
The early leaf admits
$B@b,D@t_D,X_1@(t_D+x),X_2@(t_D+2x),C@(t_D+3x)$,
where $u<t_D+x$ and $t_D+3x=c+H$.
The late leaf admits
$B@b,C@v,D@(v+y),Y_1@(v+y+x),Y_2@(v+2y+x)$.
Here $t_D<v+y\le t_D+H$ and $z<v+y+x$ with the last start
equal to $z+H$. All listed starts are legal.
No short job can finish by $H$, since $B$ cannot finish before
$v>H$ and each other short job comes later. If
offline takes $A$, it must schedule it before the others. For the early leaf
the bound $L+2x>u+H$ then excludes three short successes.
For the late leaf, taking all five shorts after $A$ would require the
last to start no earlier than $L+3y+x>z+H$. Without $A$ only five
identities are available. Thus the scores are $2,5,5$.
Figure~\ref{fig:front-fork} gives a separate endpoint timing example
for family F3, with \(H=31\) and \((x,y,L)=(10,17,46)\).
It uses \(v=32=L+y-H\) and \(\epsilon=1=H-3x\) at equality.
The displayed schedules attain \(2,5,5\), and the exclusion of six
successes above still applies. Stop forces \(A\) at zero. In Early,
abandoning \(A\) still permits four jobs only if \(D\) starts by \(33\):
after \(D\), the two length-\(10\) arrivals and one length-\(17\) job
must fit before their latest starts. In Late, four jobs including \(A\) require it to
run through \((33,34)\), since \(A\) starts by \(31\) and cannot finish
before \(46\). With four shorts, the opening three need at least
\(2(17)+10=44\) units and the last starts by \(76\). Thus the opening
job starts by \(32\), must be \(B\) or \(C\), and cannot finish before
\(c+17=49\) after abandoning \(A\). The histories agree until \(34\).
For comparison, \(v=33\), \(\epsilon=1/2\) satisfy the strict choices
for this menu.

\paragraph{The construction for (ii).}
Choose $x+y<w\le H$ with $w<L+y-H$, which is possible since
$L>H+x$. Let $b=L-w$ and choose
$0<\eta<\min\{y-x,w-x-y\}$. In this construction write dates
relative to the release of $B$, at absolute time $b$.
Let
\[
 c=y,\qquad t_D=y+\eta,\qquad u=t_D+3x-H,\qquad z=3y+x-H .
\]
Release $A$ of length $L$ at absolute time zero and $B$ of length
$y$ at relative time zero. This gives the stopping leaf. On both
continuations release $C$ of length $y$ at $c$ and $D$ of length $x$
at $t_D$. The early leaf releases three further length-$x$ jobs
$X_1,X_2,X_3$ at $u$. The late leaf releases two length-$y$ jobs
$Y_1,Y_2$ at $z$.
The assumptions give $b+c>H$, $c<t_D<u<z$, and $t_D+x<w$.
In addition $t_D<2x$ follows from $t_D+x<w\le H<3x$,
and $t_D<2y$ from $\eta<y-x$.

\paragraph{Stopping leaf.}
The earliest finish of $B$ is at absolute time $b+y>H$.
To obtain both jobs the algorithm must start with $A$ no later than absolute
time $H-w$. Its earliest finish is at relative time $w>c$.
Therefore an algorithm that earns both continues this same attempt
until $c$ on both continuations. Abandoning it at or after $c$
precludes a successful restart.

\paragraph{Required actions on the continuations.}
Keeping $A$ on the early leaf allows at most two further
successes, since the third short start would be at least
$w+2x>t_D+3x=u+H$. Without $A$, four successes require the opening
three shorts to be small. A medium job among them would put the
fourth start at or after $c+y+2x>t_D+3x$. After three small jobs
the fourth start is at least $t_D+3x>c+H$, so the fourth must
also be small. The four small jobs must run consecutively from
$t_D$, starting with $D$.

If four successes on the late leaf include $A$, they keep
it at least until relative time $w$. Otherwise the opening three
short jobs use at least $2y+x$, and the final start is at most
$3y+x=z+H$. Thus the opening start is by $c=y$. The forced
prefix makes it exactly $c$, on $B$ or $C$, with completion
at $2y$.

\paragraph{Common history.}
The earliest differing release is at $u$. The interval
$(t_D,\min\{u,z,t_D+x,2y,w\})$ has positive length. Throughout
it a four-success run on the early leaf requires $D$,
and a four-success run on the late leaf requires one of
$A,B,C$. The shared history therefore prevents attaining
both scores.

\paragraph{Offline optima.}
The stopping optimum is two, by starting $A$ at absolute
time zero and $B$ at relative time $w\le H$. The early leaf
attains five with $B@0,D@t_D,X_1@(t_D+x),X_2@(t_D+2x),X_3@(t_D+3x)$
in relative time. The earlier $X$ is already released since
$u<t_D+x$, and the last starts at $u+H$. The late schedule
$B@0,C@y,D@(2y),Y_1@(2y+x),Y_2@(3y+x)$ attains five,
with $Y_1,Y_2$ released by their starts and the last at $z+H$.
If the early schedule obtains $A$, it must place it before the others
because no short can finish by absolute time $H$. It then
obtains at most three in total by $w+2x>u+H$. Without $A$,
six short successes would require a last start at least $5x$,
which exceeds $t_D+3x$. On the late leaf, placing $A$ before all
five short jobs would require the last start at least
$w+4x>3y+x$, where we use $w>x+y$ and $y<2x$. Excluding $A$
leaves only five jobs. So this construction also has offline
scores $2,5,5$. For example, take $H=25$, $x=12$, $y=51/4$,
$L=38$, $w=25$ and $\eta=1/8$.

\paragraph{Requiring all three lengths.}
This argument applies to Theorem~\ref{ub:six} and all three
families. A block is one chosen leaf. Start each new block
after the last possible completion of any job in the preceding
block, even if it starts at its latest legal date. The successes
in different blocks are then independent for the offline
algorithm, and the online algorithm may carry arbitrary memory
between blocks. For any such entry history, the stopping and
common-history arguments produce a bad local leaf. They apply
to a hypothetical local stop by considering that prefix followed
by a separated continuation. Thus the algorithm need never be shown
a complete input violating the promise.

If the bad leaf from the initial block is a full continuation, it already uses three
lengths and gives at most $3/5$. If it is a stop, append a second
block and apply the same argument in the state left by the preceding block.
A bad full second leaf gives at most $(1+3)/(2+5)=4/7$. If both
blocks are bad stops, append one separated job of length $x$,
the missing length. The score is at most $(1+1+1)/(2+2+1)=3/5$.
Every resulting complete input has three lengths. Each input
is fixed once the deterministic algorithm is fixed.

\subsection{Public-prefix quotas}\label{ub:quota}

\begin{proof}[Proof of Proposition~\ref{front:quota}]
The rule uses only \(H\), the revealed history, the physical state
and any announced class information. All ties left open in the
statement may depend on the entire history, even across segments.
In particular, the second bound leaves the choice between continuing
and starting afresh unrestricted when both minimize the target time.

At every decision compute \(O\) from scratch on the segment prefix,
including jobs already credited or past their start windows.
For \(B_t\) and the target, plan only with distinct uncredited jobs.
The incumbent can continue past \(\ell_j\). Every fresh attempt,
including a restart after interruption, must start in \([r_j,\ell_j]\)
and takes the full \(p_j\). Call the first action of a plan its
\emph{head} and the time of its \(k\)th success its \emph{score}.
All jobs in a plan have arrived. Keep any successful continuation
in place. For a fixed order, delete failed attempts and idle time and
start each fresh job as soon as the machine is free. This preserves
the closed windows and can only advance the target finish. Restarting
the incumbent first loses its positive progress, so continuation
strictly improves any such plan. These comparisons cover real start times.

For \(O=1,2,3,4,6\), respectively, \(q=\lceil\beta O\rceil\) equals
\(1,2,2,3,4\) throughout the stated range, since
\(\lfloor O/2\rfloor+1=\lceil 2O/3\rceil\) in each case.
In every decision listed below, \(q>c\) and we exhibit a plan for
\(q-c\) further successes. This proves \(B_t\ge q\), so \(k=q-c\).
At the last batch we allow arbitrary subsequent decisions. We count
only successful attempts, so any further wasted work can only delay
the starts we bound.

\paragraph{Three processing times.}
Measure time in units of \(H/20\). The slack is \(20\), and the
last column represents three distinct jobs.
\[
\begin{array}{@{}lrrrrrrrrr@{}}
\toprule
j & A&B&C&D&E&F&G&L&X_1,X_2,X_3\\
\midrule
r_j    &0&20&31&45&51&54&54&54&55\\
p_j    &40&13&13&7&40&7&13&40&7\\
\ell_j &20&40&51&65&71&74&74&74&75\\
\bottomrule
\end{array}
\]
All releases precede \(d_A=60\), so there is one segment. The table
lists every decision before the last batch. A running job named as
head continues until the next event.
\[
\begin{array}{@{}lrrrrrrr@{}}
\toprule
t &0&20&31&40&45&51&54\\
\midrule
O &1&2&2&2&3&4&6\\
c &0&0&0&1&1&1&1\\
k &1&2&2&1&1&2&3\\
\text{Head} &A&A&A&B\text{ or }C&D&C&C\\
\text{Score} &40&53&53&53&52&71&78\\
\bottomrule
\end{array}
\]
For the prefix counts, \(A\) at zero permits \(B\) at \(40\).
To earn all of \(A,B,C\), job \(A\) would have to go first since
neither other job can finish by \(20\). The third start would then
be at least \(53>51\). Each of \(D,E\) adds at most one success by
deletion, and \(B,C,D,E\) at \(20,33,46,53\) attain both increases.
At \(54\) take \(B,C,D,F,G,L\) at \(20,33,46,54,61,74\).
Only five jobs then have length below \(40\), so a seventh start
would be at least \(40+5\cdot7=75>74\).

The rule starts \(A\) at zero. At \(20\), starting \(B\) would miss
\(\ell_A=20\), so the rule keeps \(A\) for the pair \(A,B\). At \(31\)
this pair still ends at \(53\), whereas two fresh jobs need until at least
\(31+2\cdot13=57\). Credit \(A\) at \(40\). Either \(B\) or \(C\)
finishes at \(53\), with \(B\) starting exactly at its latest start
if chosen. At \(45\) the new job \(D\) finishes at \(52\), beating
both continuations and every other fresh start. Thus in either history
\(B\) can no longer start and \(C\) has no retained work.

At \(51\) keeping \(D\) to \(52\) leaves only \(E\) as a follower,
ending at \(92\). Starting \(E\) leaves no follower. The rule discards
six units of work on \(D\) because starting \(C\) at \(\ell_C=51\)
and restarting \(D\) at \(64\) gives \(71\).
At \(54\), after the entire batch \(F,G,L\) arrives, keeping \(C\)
and then running \(D,F\) gives \(64+7+7=78\), best possible with
that head. Three fresh jobs need at least \(7+7+13\) units, until
\(81\). Thus \(C\) is still running at \(55\), with one credit so far.

Suppose four more jobs succeed. If the current attempt on \(C\)
succeeds, the last of the four starts no earlier than \(64+7+7=78\).
If it ever fails, all four must start afresh, pushing the last start
to at least \(55+3\cdot7=76\). Both exceed \(75\), so \(\ALG\le4\).
Offline takes \(B,C,D,F,X_1,X_2,X_3\) at
\(20,33,46,54,61,68,75\), including the closed endpoint.
An eighth success would need seven finishes by \(75\). If any of
the seven has length \(40\), they need at least \(40+6\cdot7=82\)
units. Otherwise they start no earlier than \(20\) and need at least
\(5\cdot7+2\cdot13=61\) units. Hence \(\OPT=7\).

\paragraph{Four processing times.}
Now use units of \(H/124\), so the slack is \(124\). Again there
are three distinct jobs in the last column, and there is one segment
since all releases precede \(d_A=252\).
\[
\begin{array}{@{}lrrrrrr@{}}
\toprule
j&A&B&C&D&E&X_1,X_2,X_3\\
\midrule
r_j &0&4&62&82&93&120\\
p_j &128&68&44&40&128&44\\
\ell_j &124&128&186&206&217&244\\
\bottomrule
\end{array}
\]
The rule starts \(A\) at zero. The table gives scores by head before
the last batch. A dash means the head is absent or cannot reach \(k\).
There are no credits yet.
\[
\begin{array}{@{}rrrcrrrrrc@{}}
\toprule
t&O&k&\text{Running}&A&B&C&D&E&\text{Choice}\\
\midrule
4 &2&2&A&196&200&-&-&-&A\\
62&3&2&A&172&174&174&-&-&A\\
82&3&2&A&168&190&166&166&-&D\\
93&4&3&D&-&245&305&294&-&B\\
\bottomrule
\end{array}
\]
For the first two rows, offline takes \(A,B\) at \(0,128\) and
\(B,C,A\) at \(4,72,116\). Next, \(B,C,D,E\) at \(4,72,116,156\) give three
and then four. At \(82\) all four jobs need \(280\) units by \(252\),
and at \(93\) all five need \(408\) by \(345\).

At \(4\), keeping \(A\) lets \(B\) start at \(\ell_B=128\), whereas
\(B,A\) finish at \(200\). At \(62\) the best pairs by head are
\(AC,BC,CB\). At \(82\) they are \(AD,BD,CD,DC\).
In each case the follower is a shortest job still startable at the
first finish. Only \(CD\) and \(DC\) tie for the minimum at \(82\).
Both heads are fresh, and \(D\) finishes at \(122\), earlier than
\(C\) at \(126\). This is where the tie restriction is needed.

At \(93\) either \(A\) or \(E\) first ends at \(221\), too late for
a follower. Job \(B\) finishes at \(161\) and the two shortest
followers \(C,D\) fit at \(161,205\), ending at \(245\).
Job \(C\) first ends at \(137\), too late for \(A,B\). Only \(D,E\)
in that order fit after \(C\), ending at \(305\).
Keeping \(D\) to \(122\) precludes
taking both \(B\) and \(C\). Taking \(B\) next misses \(\ell_C\)
since \(190>186\), and taking \(C\) next misses \(\ell_B\) since
\(166>128\). Thus a triple starting with \(D\) needs a length-\(128\)
job. It must go last since it would finish second at \(250>217\).
The best triple keeping \(D\) is \(D,C,E\), ending at \(294\).
Thus the rule switches to \(B\).

At \(120\) there is still no credit. If \(B\) succeeds on this
attempt, a fourth success cannot start before \(161+40+44=245\).
If the attempt fails, the fourth start is at least
\(120+40+44+44=248\). Every window closes by \(244\), so
\(\ALG\le3\). Offline takes \(B,C,D,X_1,X_2,X_3\) at
\(4,72,116,156,200,244\). Even the seven shortest jobs need
\(40+4\cdot44+68+128=412>345\) units, so \(\OPT=6\).

\paragraph{Repetition.}
Repeat each example separately. Use spacing \(114\) for three lengths
and \(345\) for four, the largest deadlines in the respective units.
At equality any old completion is credited before the new batch
starts a segment. No old attempt or start window survives.
Thus the bounds apply after every history. Offline optima add by
restriction to the blocks and concatenation of their schedules.
Write \((a,o)=(4,7)\) or \((3,6)\), respectively. For every integer
\(m\ge1\), \(m\) copies give \(\ALG\le ma\) and \(\OPT=mo\)
at the same slack and with the same menu. One copy gives the strict
bound. For every \(\rho>a/o\)
and fixed \(b\ge0\), an integer \(m>b/(\rho o-a)\) gives
\(\ALG<\rho\OPT-b\). The argument covers every allowed tie choice
even when the menu is known.
\end{proof}

%% file: figures/fork2.tex
\begin{tikzpicture}[x=1mm,y=1mm,font=\fontsize{8}{10}\selectfont,inner sep=1pt]
  \begin{scope}[shift={(10mm,0mm)},x=.66mm,y=10mm]
    \node[anchor=west] at (-12,4.55) {Shared prefix: $r_A=0$, $r_B=2$.};
    \node[anchor=west] at (-12,4.13) {Early: one length-24 job at $r_C=3$.};
    \node[anchor=west] at (-12,3.71) {Late: one length-30 job at $r_D=4$.};
    \node[anchor=east] at (84,4.13) {$\ell_A=50$};
    \node[anchor=east] at (84,3.71) {$\ell_D=54$};
    \node[anchor=east] at (-1.2,3.055) {Stop};
    \jobslot{0}{30}{2.84}{run}{$A@0$}
    \jobslot{30}{54}{2.84}{run}{$B@30$}
    \node[anchor=east] at (-1.2,2.315) {Early};
    \jobslot{2}{26}{2.10}{run}{$B@2$}
    \jobslot{26}{50}{2.10}{run}{$C@26$}
    \jobslot{50}{80}{2.10}{run}{$A@50$}
    \node[anchor=east] at (-1.2,1.575) {Late};
    \jobslot{0}{30}{1.36}{run}{$A@0$}
    \jobslot{30}{54}{1.36}{run}{$B@30$}
    \jobslot{54}{84}{1.36}{run}{$D@54$}
    \draw[cut] (2,1.28) rectangle (3,2.60);
    \draw[across] (58,2.72) -- (3.1,2.57);
    \node[anchor=west] at (58,2.74) {$(2,3)$};
    \draw[draw=runink,line width=.5pt] (0,.78)--(84,.78);
    \foreach \t in {0,26,50,84} {
      \draw[draw=runink,line width=.5pt] (\t,.78)--(\t,.69);
      \node[below] at (\t,.69) {$\t$};
    }
    \foreach \t in {30,54} {
      \draw[draw=runink,line width=.5pt] (\t,.78)--(\t,.35);
      \node[below] at (\t,.35) {$\t$};
    }
    \node[anchor=east,font=\fontsize{9}{11}\selectfont] at (-2.7,.78) {Time};
  \end{scope}
  \pgfresetboundingbox
  \path[use as bounding box] (0,0) rectangle (68,49);
\end{tikzpicture}%

%% file: sections/app_regions.tex
\section{Guarantees for three-length regions}\label{app:regions}

This appendix proves the three guarantees of
Section~\ref{sec:front-regions}: Theorem~\ref{front:y} in
Appendix~\ref{y:section}, Theorem~\ref{front:z} in
Appendix~\ref{z:section} and Theorem~\ref{front:short} in
Appendix~\ref{s3:section}. Each part begins with the algorithm it
analyzes.

\input{sections/app_y}
\input{sections/app_z}
\input{sections/app_s3}

%% file: sections/app_y.tex
\subsection{Two short lengths in the Y region}\label{y:section}

\begin{algorithm}[tbp]
\small\caption{\VisiblePlan{}}\label{alg:visible}
\begin{algorithmic}[1]
\State At group start or a batch in the long phase propose the running long job, if any
\State Among startable waiting long jobs, if any, let \(j\) minimize \(F\)\Statex \quad Propose \(j\) if no proposal exists or \(F_j\) is strictly earlier
\State Enter the short phase if at least two short jobs are startable
\State \quad or if one short \(j\) is startable and (no proposal exists or its finish exceeds \(\ell_j\))
\State Otherwise run the proposed long job if any, or wait
\State In the short phase rank feasible back-to-back plans of distinct startable short jobs
\State Maximize count, then minimize total work, then minimize the length sequence lexicographically
\State At each slot use the oldest startable identity of its length; finish the opening job\AlgLine{alg:visible:order}
\State At a long or short completion, if a startable short job was released strictly earlier,
\State \quad enter or continue the short phase with all startable shorts, including the new batch
\State Otherwise end the group and reconsider all startable jobs
\end{algorithmic}
\end{algorithm}

We prove Theorem~\ref{front:y} using Algorithm~\ref{alg:visible} and
the events and start windows of Section~\ref{sec:model}.
When an older job of the same length is startable at a slot, it can
take the newer job's place. If the older job was to be run later,
the newer job can take that later slot because it has no earlier
latest start. This justifies the identity order in line~\ref{alg:visible:order}.

\subsubsection{Groups and the offline remainder}

\begin{lemma}[Group boundaries and exchange]\label{y:group}
For arbitrary short lengths, at a group start $T$, every startable short job has release at least
$T$. A group with a short phase starting at $t_0$ completes
$q\in\{0,1\}$ long jobs and $n\ge1$ short jobs. Before $t_0$, at
most one short job is released in the group. Every short release
in the group is at least $t_0-H$, strictly greater if $q=0$.
Let $Q$ be a feasible offline remainder with all starts at or
after $T$. Assume that $Q$ excludes every identity completed
online in an earlier group. When the group has a short phase,
each long job in $Q$ completes at or after $t_0$, strictly later
if $q=0$.

For a group ending at $F$ after a short phase, delete from $Q$
all successful short jobs released in the group and all long jobs
starting strictly before $F$. The retained schedule starts at or
after $F$ and excludes every identity completed online through
the end of the group.
A group with no short phase completes one long job and can
obtain the same continuation property by paying at most one
offline point.
\end{lemma}

\begin{proof}
The closure tests ensure that no old startable short job passes a group
boundary. A long job $i$ in $Q$ was not already completed online.
Write $v_i=\max(T,r_i)$ for its earliest possible start in $Q$.
If $r_i\le T$, feasibility of $Q$ ensures that $i$ is startable at $T$,
so it is among the candidates \VisiblePlan{} considers. If $r_i>T$ and $i$
arrives during the long phase, \VisiblePlan{} considers it upon release.
At the group start \VisiblePlan{} chooses the smallest $v_i+p_i$ among
all startable long jobs. Subsequently, the forecast
changes only when a newly released long job strictly improves
it. Previously seen candidates can finish no earlier if restarted
later. Thus before the short phase, the current forecast is the
minimum of the earliest completions of the startable long jobs
seen so far. A future long job released after $t_0$ must finish
after $t_0$. At a switch before the forecast, the realized offline
long completions are all strictly after $t_0$. After a long
completion at $t_0$, they are all at least $t_0$.

A short job that reaches the long phase and does not trigger a
switch is startable until the forecast. The forecast can only move
earlier. A second short arrival before it would cause an immediate
switch, so at most one short arrival precedes $t_0$. Its latest start
was at least the forecast when it arrived and is thus at least
$t_0$, strictly greater if the long attempt is interrupted at
$t_0$. Short jobs released at or after $t_0$ satisfy the same release
bound since $H>0$.

In a group with a short phase the deletion removes every
offline start before $F$. A short job from an earlier group is
either already completed online and thus absent from $Q$, or is
no longer startable at $T$ and cannot start at or after $T$. A short
job from a later group has release at least $F$. An online long
job in this group starts
before its own completion and has $p_i\ge H$. Its latest restart
is at most its online completion, hence is strictly before $F$.
It has therefore been removed if present. All retained identities
are feasible as scheduled.

In a pure long group, no short job is startable for the
remainder before $F$. Every offline long completion is at least
$F$, so at most one offline job starts strictly before $F$.
Let $g$ be the online completion. If $g$ also starts in the
offline schedule at or after $F$, the inequalities
$F\le r_g+H\le r_g+p_g\le F$ force $p_g=H$,
$r_g=F-H$, and the offline start of $g$ equal to $F$.
If there is also an earlier offline slot for a job $j$, that slot
must finish exactly at $F$ and $v_j+p_j=F$. If $v_j<r_g$,
a forecast at most $F$ already existed when $g$ arrived, and
the algorithm would not switch to $g$ on a tie. If $v_j>r_g$,
then $p_j\ge H$ makes the completion later than $F$.
Hence $v_j=r_g$ and $p_j=H$. When $r_g>T$, this gives
$r_j=r_g$. When $r_g=T$, the earliest-release tie at the group
start excludes $r_j<T$. The two jobs have the same release,
length, and window. Delete the early slot and replace $g$ at
$F$ by $j$, losing one point. If only the late $g$ or only an
early slot occurs, delete that slot. Gaps between groups contain
no startable unfinished job, so a feasible remainder also waits
through them.
\end{proof}

\paragraph{Capacity from the short-phase start.}
For a short phase starting at $t_0$, use the remainder $Q$ from
Lemma~\ref{y:group}. From $Q$ select any subset of the group's
short releases and the long jobs scheduled in $Q$.
Suppose $N$ of the selected jobs start strictly before $t_0+D$
for $D>0$, and at most $a$ have length $x$. Write $\Delta=y-x$.
At most one of these $N$ starts can be before $t_0$, unless it is
possible to start the unique old short job and then one long job
before $t_0$. In the latter case the short job has length
$p\in\{x,y\}$, release at least $t_0-H$, and latest start at least
$t_0$. The long job finishes at or after $t_0+p$, since it
requires at least $H$ work. Delete that long job and move the
short start to $t_0$, preserving all later selected starts. In
the former case simply delete the one pre-$t_0$ start, if any.
In either case at least $N-1$ actual identities can start
legally in $[t_0,t_0+D)$. This operation preserves the times of
every retained long job. Counting the work of all but the
last start in this half-open interval gives
\begin{equation}\label{y:capacity}
 N\le1+\left\lceil D/x\right\rceil,\qquad
 N\le1+\left\lceil(D+\Delta a)/y\right\rceil .
\end{equation}
For the second inequality each selected job uses at least $y$
except that each length-$x$ job saves $\Delta$.

\subsubsection{The visible short plan}

For the visible short plan, an arrival means the virtual insertion
of a newly released \emph{short} job. Long arrivals leave this plan
unchanged and are excluded from the insertion counts and cutoffs.

\begin{lemma}[Monotonicity of the visible plan]\label{y:monotone}
Include the completed short prefix, the running short attempt
if any, and an optimal visible continuation according to \VisiblePlan{}.
If the combined plan contains $k$ positions, $s$ of length $x$,
its tail is $G=t_0+ky-s\Delta$. During the short phase each virtual
insertion of a new short job leaves $k$ unchanged or increases it by one. The count
$s$ never decreases. If a new length-$x$ job increases $k$,
it also increases $s$. When $k$ is unchanged, $G'\le G$ and
$G>t+H$ at the release date $t$ of the new identity. When $k$
increases, $G'-G\le y$.
\end{lemma}

\begin{proof}
For the analysis insert the short jobs of each batch one at a time
before locking a new physical start. Within a length use original
index order. Begin with the unique old short job if one exists,
then insert short jobs released at $t_0$ and later.
Locking the job chosen to open the plan preserves the objective value of the
plan, since a better continuation would have improved the
plan that chose it. Each arrival preserves the old plan's
feasibility. Removing the new identity from a feasible plan
and shifting the later jobs earlier preserves feasibility
before the addition, since all such jobs were already
released. Thus $k'-k$ is zero or one.

If $k'=k$, minimum work gives $G'\le G$, and an addable
tail $G\le t+H$ would instead give $k'=k+1$. If $k'=k+1$
and the new job can append, minimum work gives
$G'-G\le p_{\rm new}\le y$. If it cannot append, the last
unstarted position of the new plan starts at or before
$t+H<G$, since all visible jobs have latest starts at most $t+H$.
Hence $G'-G<y$. In the two cases use
$G'-G=(k'-k)y-(s'-s)\Delta$. This gives $s'\ge s$,
and forces $s'>s$ when the new job has length $x$ and
$k$ grows.
\end{proof}

\begin{lemma}[Tail after the last unchanged count]\label{y:tail}
Let $(k,s,G)$ be the plan immediately before the last
virtual short arrival at which $k$ is unchanged. All short
identities through this arrival have latest starts strictly
before $G$. There are $m=n-k$ later short arrivals, each
increasing $k$. The $j$th of these arrives strictly before
$G+(j-1)y$, and the group ends at $F\le G+my$.
If $B$ is the tail immediately after the unchanged-count update,
the bounds for the $j$th later short arrival and for $F$ also hold
with $B$ replacing $G$. The early latest starts are strictly below $G$.
\end{lemma}

\begin{proof}
Any short release after the short phase starts that belongs to
the same group occurs strictly before the current nonempty
plan's tail. At the end of that plan all old startable short jobs could
otherwise have appended by their closed windows. If the plan
ends at or before another release, the old group therefore
closes before processing that release. At the last unchanged-count update
Lemma~\ref{y:monotone} gives $t+H<G$, which bounds the
latest starts of all short identities through that update. Then start
from either the preceding tail $G$ or the updated tail $B\le G$.
Each later arrival increases the count by one and the tail
by at most $y$. The stated bounds follow inductively.
\end{proof}

\subsubsection{Counting small jobs by layers}

\begin{lemma}\label{y:small}
In any virtual prefix of the short phase ending at a plan
with $s$ length-$x$ positions, at most $2s$ of the
length-$x$ arrivals that leave $s$ unchanged can succeed
in an offline schedule.
\end{lemma}

\begin{proof}
Fix a count $s=j$ with such an arrival, and let $t_j$ be
the earliest such date. It also leaves $k$ unchanged by
Lemma~\ref{y:monotone}. All unstarted positions before it
have length $x$. Otherwise the new job could replace a
length-$y$ reservation at its old start and shift later
jobs earlier, improving work without reducing the count.
Let $v$ be the next free time, let $b$ be the number of
unstarted positions, and put $B_j=v+bx$. Then
\begin{equation}\label{y:layer}
 b\ge2,\qquad B_j-x\le t_j+H<B_j,\qquad B_j-t_j\le y+bx.
\end{equation}
The last old position respects its job's latest start, which is at
most $t_j+H$. The new job cannot append. If $b\le1$, the
residual work is at most $y+x\le H$, allowing the append.

At this snapshot all known length-$x$ jobs have latest starts
before $B_j$. While $s=j$, consider the earliest possible new
length-$y$ start before the initial $b$ small positions
have been used. Before that choice, whenever $k$ has grown,
at least one length-$y$ position remains unstarted. A new
length-$x$ job then cannot leave $s$ unchanged. If $k$ has
not grown, the tail is still $B_j$, and an arrival that
leaves $s$ unchanged has its latest start before $B_j$. This
includes any virtual updates in the batch at the proposed
length-$y$ start. Thus all known small jobs' latest starts remain
before $B_j$. With $b'>0$ small positions left, the proposed
length-$y$ job starts at $v+(b-b')x$. Keeping $b'$ small
positions after it would force the last to start at or
after $B_j-x+y>B_j$. Therefore the opening $b$ positions
are all started as small jobs while the layer lasts.
Once they start, all $j$ small positions are locked, and
another unchanged-count arrival cannot have the two
waiting positions in \eqref{y:layer}. The offline starts
for the unchanged-count identities at this layer thus
belong to $[t_j,B_j)$.

Take consecutive layers $i<j$ with unchanged-count
arrivals and let $g=j-i$. At the second snapshot, use the
jobs known just before the virtual update that opens layer
$j$, including earlier updates in the same batch. At most
$g$ of these small jobs have latest starts at or after $B_i$.
Any such job must have increased $s$ between the
snapshots. If the second snapshot has $b>g$ unstarted
positions, at least $b-g$ of those positions have
latest starts before $B_i$. The last of these starts at
or after $B_j-(g+1)x$, so $B_j<B_i+2gx$.
Join these two layers in the same interval. If $b\le g$,
start a new interval. Its width by \eqref{y:layer} is at
most $y+bx\le(g+2)x\le 2gx$, since $g\ge2$ and $y\le2x$.
For the initial layer use $g=j$, which also has $b\le g$.
The maximum tail reached in any interval lies at most
$2x\sum g$ beyond its earliest release date. The interval
is right-open, so successful small starts separated by at
least $x$ number at most $2\sum g$. Each identity belongs
to one layer even if intervals overlap. The sum of all
increments $g$ is at most $s$, yielding the claim.
\end{proof}

For the early short identities of Lemma~\ref{y:tail}, the
number $a$ of successful small jobs satisfies $a\le3s+1$.
At most $s$ arrivals before the cutoff increase $s$, at
most $2s$ unchanged-count jobs succeed, and the cutoff
itself can contribute one more job if it increases $s$.
For the final snapshot of a group, use $a\le3s$ since
there is no additional cutoff identity.

\subsubsection{The three remaining integer cases}

Begin by counting offline successes from the early short jobs and
the long jobs starting before $G$. For a final snapshot
$(k,s,G)=(n,s,F)$ with $k\ge2$, count all charged jobs
and assume they all start before $F$.
Write $E$ for the count under consideration. In the
early comparison the short starts are before $G$ by
Lemma~\ref{y:tail}. When $s\ge2$, \eqref{y:capacity} with
$D=G-t_0$ gives
\begin{align}
 E
 &\le\min\{1+2k-s,\ 1+k+\lceil(2s+1)\Delta/y\rceil\}\notag\\
 &\le\min\{1+2k-s,\ k+s+2\}.\label{y:small-exceptions}
\end{align}
The first estimate uses $(k-s)y+sx\le(2k-s)x$. The second
uses $\Delta/y\le1/2$. For both integer bounds to exceed
$5k/3$ requires $2k/3-2<s<k/3+1$, hence $k<9$.
For $2\le s\le k\le8$, only $(4,2),(5,2),(7,3)$ remain.

When $s\le1$, \eqref{y:layer} precludes unchanged-count
small arrivals. Thus $a\le s+1$ in the early comparison
and \eqref{y:capacity} gives $E\le k+2$, enough if
$k\ge3$. In an early comparison with $k=2$, the condition
$G>t+H\ge t_0+x+y$ implies $s=0$, so the plan uses two
length-$y$ jobs. The cutoff arrival cannot be of length
$x$. Such a job could start between the two old jobs at
$t_0+y$, since $t<t_0+2y-H<t_0+y$. The second length-$y$ job
can start at $t_0+y+x\le t_0+H$. It was released at or
after $t_0$, since any sole old length-$y$ job is chosen
ahead of the later one by the earliest-release tie. This would give three
positions instead of two. Thus $a=0$ and $E\le3$.
A one-position early plan always permits appending
because $y<H$. For the final snapshot with $s\le1$ all
the group's small jobs have been completed online.
Then $a\le s$, and \eqref{y:capacity} gives $E\le k+1\le5k/3$
for $k\ge2$. The one-short case is treated in the group charge below.

For each of the three exceptions, fix the count. In an early
comparison with $(4,2)$, if the cutoff job is an arrival $x_*$
that increases $s$, use the tail $B=G'$ after its update as
the cutoff for long starts. In every other early comparison
use $B=G$. In either case count successful short identities
through the same virtual arrival. A final snapshot uses its own
tail $G$ and has no cutoff arrival. Suppose the count with this
choice is at least $7$, $9$, or $12$, respectively.
All counted jobs start before $G$, since $B\le G$ in the early
case. The capacity proof shows there are at least $m+1$ distinct
legal slots $t_1<\cdots<t_{m+1}$ in $[t_0,G)$, with
the following parameters.
\[
\begin{array}{c|c|c|c}
 (k,s)&G-t_0&\text{Assumed count}&m\\ \hline
 (4,2)&2y+2x&7&5\\
 (5,2)&3y+2x&9&7\\
 (7,3)&4y+3x&12&10
\end{array}
\]
The opening $m$ slots all have length $x$, because
$(m-1)x+y\ge G-t_0$ in every row. Layer 2 must contain
an unchanged-count small arrival. For $s=2$, its absence
would permit only the two earliest increasing arrivals and
one cutoff job. For $s=3$, without layer 2 the only
possible nonempty layer is layer 3, where \eqref{y:layer}
gives width at most $5x$. That allows at most $3+1+5=9$
small jobs. For $s=3$, layer 3 must also be nonempty.
Without it there are at most four unchanged-count jobs
from layer 2 and at most four from increasing arrivals
and the cutoff, fewer than ten.

At the earliest unchanged-count event of layer 2, exactly
two small identities have arrived previously, since the
two earliest small arrivals must increase $s$. Both are
waiting by \eqref{y:layer}. If the machine were idle,
the tail would be only $2x$ units away and the new job
could append. A length-$y$ job is therefore running,
with start $u=t_0+iy$ and finish $v=u+y$, where the $i$
previous jobs also have length $y$. The plan count at
this event is $i+3$, and $B_2=v+2x$. All small jobs so
far and all unchanged-count arrivals of layer 2 have
latest starts strictly before $B_2$. This event also requires
$H<y+2x$ by the strict append failure.

In all three rows,
\[
 t_2<G-(m-1)x\le t_0+y,\qquad
 t_3<G-(m-2)x\le t_0+2y .
\]
If $i\ge2$, three small identities are already released
before $u$, contradicting that the third arrives during
the running length-$y$ job. If $i=1$, both initial
small identities are startable at $u=t_0+y$. The job
$y_2$ started there and these two small jobs form a
feasible three-job continuation, using the same feasible start
positions as before the third small arrival.
A four-job continuation would make the subsequent
virtual count exceed $i+3$. If the latest start of $y_2$ is at
least $u+x$, ordering the three jobs as $x,y_2,x$
would improve the lexicographic tie. Otherwise
$r_{y_2}<u+x-H\le t_0$, so $y_2$ is the only old
short job and would have been chosen as the opening
length-$y$ job at $t_0$. Both outcomes contradict
$i=1$. Thus $i=0$ and $B_2=t_0+y+2x\le t_0+4x$.

\begin{itemize}
\item For $(5,2)$ there can be at most four small starts
in $[t_0,B_2)$ and one further cutoff identity. That
cannot give seven small starts.
\item For $(7,3)$, consecutive nonempty layers 2 and 3
give $B_3<B_2+2x\le t_0+6x$. All small jobs known
at the start of layer 3 and all its unchanged-count
jobs have latest starts before $B_3$. With one possible
additional cutoff identity there are at most seven
small starts in the slots under consideration,
fewer than ten.
\item For $(4,2)$, the fifth small start is at least
$t_0+4x$. Only the cutoff job $x_*$ can fill it.
The opening medium job was already running at the earliest
layer-2 event and is part of the locked prefix. The update
keeps four positions and increases the small count from two,
so exactly three are small. Thus $t_0+4x\le B=t_0+y+3x\le t_0+5x$
and $G-B=y-x\le H$.
The sixth start is at least $t_0+5x$, so it is outside
the long cutoff. It cannot be another small job.
It must be a medium job $y_*$ with latest start
at least $t_0+5x$. Since it belongs to the same early
short set, it was already revealed in the virtual
plan by the $x_*$ update. It differs from the opening
length-$y$ job, whose latest start is at most
$t_0+H<t_0+2x+y\le t_0+4x$.
At the arrival $t$ of $x_*$ we have
$t<G-H\le t_0+y+x$. At the initial layer-2 event the opening
two small identities could occupy $t_0+y,t_0+y+x$ in
earliest-release order, with input index breaking ties.
If $t\le t_0+y$, neither small start is locked during
the virtual insertion. If $t_0+y<t<t_0+y+x$, the layer-2
argument ensures that one small job started at $t_0+y$.
Both original small jobs were startable there, and the
oldest-job rule chose the earlier of the two in release and index
order, since no later virtual small arrival precedes it in that order. Keep that opening small-job start and the second small
slot at $t_0+y+x$. In either case the plan
$y,x,x,x_*,y_*$ uses starts
$t_0,t_0+y,t_0+y+x,t_0+y+2x,t_0+y+3x$. The last two jobs have
arrived by $t$, and their starts are at most $t_0+4x$
and $t_0+5x$, their respective latest-start lower bounds.
Thus five jobs fit while preserving the locked prefix, in
contradiction to the unchanged count of four.
\end{itemize}

Thus the early charge with its appropriate long cutoff
is at most $5k/3$. The same bound holds for a final
snapshot with $k\ge2$ and all charged starts before
the end.
In that case there is no cutoff identity $x_*$, so the
modified-cutoff case cannot occur.

\subsubsection{Tail charges and completion of the proof}\label{y:tailcharges}

If there is a last unchanged count, use the long cutoff
$B$ just proved and write $m=n-k$. For $m=0$, the
group has already been paid, since $F\le B$. For
$m\ge1$, each later short job arrives strictly before
$B+(j-1)y$ and $F\le B+my$ by Lemma~\ref{y:tail}.
If at most $\lceil(m-1)y/H\rceil$ charged long jobs
start in $[B,F)$, that count is at most
$\lfloor2m/3\rfloor$, since $y/H\le2/3$.
Adding the $m$ later short jobs to the early charge
gives $C\le5n/3$, where $C$ is the total charge of
Lemma~\ref{y:group}. Otherwise, the last long job
in that interval starts at or after $B+(m-1)y$.
Its completion is later than every later short job's
latest start and every earlier short job's latest start, since
the earlier ones are before
$G\le B+H$. Thus all charged starts occur before $F$.
Apply the final-snapshot bound with $n\ge k\ge2$, since
a one-position plan always permits appending.

If there is no unchanged count, \VisiblePlan{} completes all
$n$ short jobs released in the group. When $n=1$
and $q=0$, the sole short job is released at $t_0$.
At that time there is either no startable long job or
each feasible long completion is later than $t_0+H$.
Any future long job also finishes later than $t_0+H$.
If the offline schedule completes the short job,
every charged long job would have to start after
it finishes, at or after $F$. If it skips the short
job, at most one long job starts before $F$,
because the earliest long job finishes after $t_0+H>F$.
Thus $C\le1$. When $n=1$ and $q=1$, the charge is
at most three. Indeed, no long job finishes before $t_0$,
and at most one long job can start in $[t_0,F)$ because
$F-t_0\le y<H$.

For $n\ge2$, if all charged starts are before $F$,
\eqref{y:capacity} with the actual number of small
jobs gives $C\le n+1$. Otherwise a successful short job
starts at or after $F$. At most
$\lceil(n-1)y/H\rceil\le\lfloor2n/3\rfloor$ long jobs
can start in $[t_0,F)$. Each subsequent short arrival precedes the
current tail and extends it by at most $y$. Thus all short releases
precede $t_0+(n-1)y$. With more long starts the last long completion
would come after every short job's latest start.
There is at most one long start before $t_0$. If the
offline schedule skips at least one short job, or if
$q=1$, the counts now give $3C\le5(n+q)$.

It remains to consider $q=0$ and an offline schedule
that takes all short jobs. Suppose its second charged
long job starts at $v<F$. Let $P$ be the total work
of this group's short jobs scheduled before it.
Then $v>t_0+P$. If the earliest long job precedes those
short jobs, its completion is strictly after $t_0$.
If any such short job precedes the earliest long
job, its release is strictly after $t_0-H$ and the
time through $v$ contains all $P$ units of short work and at
least $H$ units of long work. Induct along the short-job order of \VisiblePlan{}.
If the previous online short jobs all precede the
second long job offline and their work is $P'$, the
next job's latest start is at most $t_0+P'+H$. Since the
second long job finishes at or after $v+H>t_0+P+H$,
and $P\ge P'$, the next job must also precede it.
Induction puts every short job before the second
long job, forcing $v>F$. Hence $C\le n+1$.

In every group with short jobs we have $3C\le5(n+q)$.
Pure long groups pay at most one point per online
completion by Lemma~\ref{y:group}. The initial optimal
schedule satisfies the lemma at the initial group start.
After each group the retained schedule excludes every
identity completed online through that group and has all
starts at or after its end. If the next group starts
later, no retained job can start in the idle gap, so
the same conditions hold at the next group start.
The final remainder is empty because no uncompleted
job can still start. Summing proves Theorem~\ref{front:y}.
Both bounds $x+y\le H$ and $y\le2x$ allow equality.
In particular their intersection $y=2x$, $H=3x$
still has $y/H=2/3$.

%% file: sections/app_z.tex
\subsection{Two short lengths with ratio greater than two}
\label{z:section}

We prove Theorem~\ref{front:z}. We first bound the number of short
jobs that fit, then test the parameter ranges and finally construct
the failure examples.

Write $r=y/x$ and $h=H/x$ for the normalized parameters. We use $x$
as the time unit, so a short job has length $1$ or $r$. We call these
jobs small and medium, respectively. Every long job has length at least
$h$ in these units. Each original start window is closed. The online
algorithm is \VisiblePlan{} from Algorithm~\ref{alg:visible}. In this appendix
$A=\ALG(I)$ and $O=\OPT(I)$ denote the two completion counts.

\begin{theorem}[\VisiblePlan{} in the Z region]\label{z:main}
Suppose $2<r<5$ and $h>1+r$. Every short job has length $x$ or $y$,
and long jobs may have arbitrary lengths at least $H$. Starting from
an empty machine, \VisiblePlan{} is strictly $\tfrac35$-competitive on finite inputs if any
of the following conditions holds.
\begin{enumerate}
\item \textbf{Table.} Some pair $(R,m)$ in Table~\ref{z:table} satisfies
      $r\le R$ and $h\ge r+m$.
\item \textbf{General tests.} Let $b=\lfloor h-r\rfloor+1$ and
      $c=\lceil r\rceil$. Assume $h\ge 2r$ and either
      \begin{enumerate}
      \item $b\ge5$ and
      \begin{equation}\label{z:quadratic}
      (5-r)b^2\ge [c(3r-5)+8r+2]b+5c,
      \end{equation}
      or
      \item $b\ge3$ and the following finite test passes. Set
      $\alpha=1+c/b$, $D=3r-5$, $C=2r-D\alpha$ and
      $B=8r+5\alpha-3$. Require $C>0$. For every integer
      $b\le k<\lceil B/C\rceil$, set
      \[
      T_k=\lfloor2k/3\rfloor-1,\qquad
      s_k=k-\left\lfloor\frac{T_k}{r-1}\right\rfloor-1.
      \]
      Whenever $s_k\ge b$, require
      \begin{equation}\label{z:menu}
      (s_k+c\lfloor s_k/b\rfloor+1)(r-1)\le rT_k.
      \end{equation}
      \end{enumerate}
\end{enumerate}
No processing-time menu is needed by \VisiblePlan{}.
\end{theorem}

In the finite test, the group bound for \(k\ge\lceil B/C\rceil\)
follows from \(Ck\ge B\). For example, at \((r,h)=(4,54)\) the finite
test passes for \(51\le k<77\) while the quadratic test fails since
\(2601<3182\).

\begin{table}[htbp]
\centering
\caption{For $r=y/x$ and $h=H/x$, each pair $(R,m)$ guarantees $3/5$
for \VisiblePlan{} throughout $2<r\le R$, $h\ge r+m$ (Theorem~\ref{z:main}).}
\label{z:table}
\begin{tabular}{@{}rr@{\qquad}rr@{\qquad}rr@{\qquad}rr@{}}
\toprule
$R$ & $m$ & $R$ & $m$ & $R$ & $m$ & $R$ & $m$ \\
\midrule
$9/4$ & 4 & $25/8$ & 16 & $40/11$ & 31 & $9/2$ & 142 \\
$12/5$ & 6 & $13/4$ & 20 & $15/4$ & 36 & $19/4$ & 312 \\
$13/5$ & 8 & $10/3$ & 21 & $23/6$ & 40 & $49/10$ & 822 \\
$14/5$ & 9 & $31/9$ & 25 & $4$ & 50 & $99/20$ & 1672 \\
$17/6$ & 11 & $7/2$ & 26 & $17/4$ & 87 &  &  \\
$3$ & 13 & $18/5$ & 30 & $108/25$ & 100 &  &  \\
\bottomrule
\end{tabular}
\end{table}

\begin{figure}[!htb]
\centering
\begin{tikzpicture}
\node[inner sep=0,anchor=south west] at (0,0) {\includegraphics{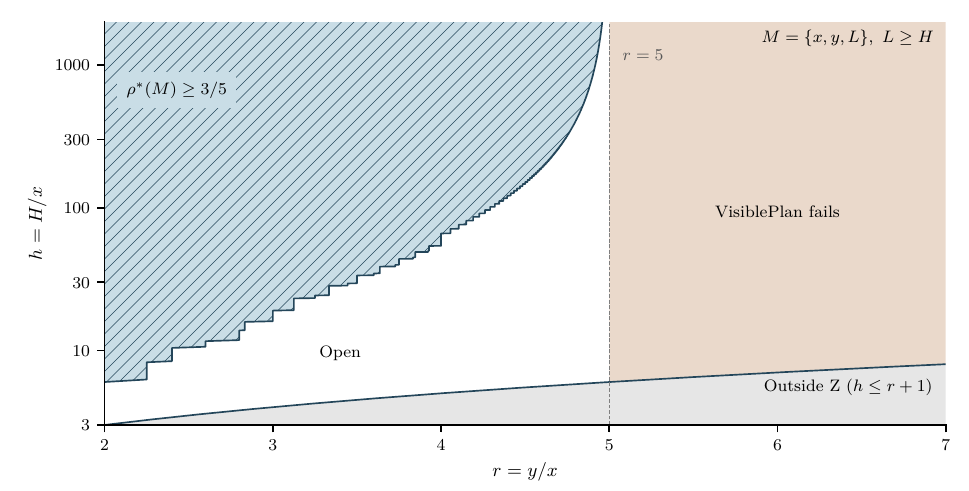}};
\node[fill=white,inner sep=1bp,font=\footnotesize] at (197bp,65.2bp)
  {Uncertified by Theorem~\ref{z:main}};
\end{tikzpicture}
\caption{In Z, $r=y/x>2$ and $h=H/x>r+1$, with $h$ on a log scale.
Hatching marks a $3/5$ guarantee for \VisiblePlan{} by the bands
of Table~\ref{z:table}, the quadratic test~\eqref{z:quadratic} or
the finite test~\eqref{z:menu} of Theorem~\ref{z:main}.
White marks points left undecided by these tests. The area on and below
the solid curve $h=r+1$ lies outside Z. Within Z, on and to the right
of the dashed line $r=5$, \VisiblePlan{} fails
(Proposition~\ref{z:failure}). Our bounds leave the optimum there undetermined.}
\label{z:region}
\end{figure}

\subsubsection{Counting the small jobs in the offline schedule}
\label{z:small}

Take a \VisiblePlan{} group with a short-job phase, and put time zero at the start
of that phase. The grouping, the group-start exchange, and the capacity
bounds in \eqref{y:capacity} apply here. They use the common start
windows and long lengths at least $h$, and the capacity argument uses
short lengths $1$ and $r$ with $1<r<h$. In particular, the offline
remainder has all starts at or after the group start and excludes
every identity already completed online in a preceding group. We
charge its completed short identities from this group and its long
identities that start strictly before the end of the group.

At every observation, include the completed short jobs and the running
short job in the locked prefix, and append an optimal visible short
plan. With $k$ total jobs and $s$ small jobs, this plan ends at
$G=kr-s(r-1)$. Lemma~\ref{y:monotone} applies to these two short lengths
because inserting a short job permits at most one extra completion,
and replacements and left shifts in the unstarted suffix use only
released jobs. Only short jobs enter the virtual insertion counts
and cutoffs. Insert these jobs one at a time within a batch, keeping
the physical prefix locked until the full batch is
visible. The count $s$ never decreases, and an arriving small job that
raises $k$ also raises $s$. 

\begin{lemma}\label{z:layers}
Take any prefix whose visible plan contains $s$ small jobs. Among
the small arrivals that left $s$ unchanged, an offline schedule can
complete at most $s+c\lfloor s/b\rfloor$, where $c=\lceil r\rceil$
and $b=\lfloor h-r\rfloor+1$. If such an arrival occurred in
the prefix, then $s\ge b$.
\end{lemma}

\begin{proof}
For a fixed value $j$ of $s$, let $t_j$ be the earliest such arrival at
that value. It leaves $k$ unchanged. The old plan has only small jobs
in its unstarted suffix. Otherwise the new small job could replace an
unstarted medium job, preserving the count and reducing the processing
time. The new job is already released at every candidate slot in the
suffix, and moving later slots to the left respects their windows.

Let $v_j$ be the earliest time available after the locked prefix, and
let $b_j$ denote the number of unstarted small jobs. The old plan ends
at $B_j=v_j+b_j$. The old last slot is legal and the new job cannot be
appended. The locked job has at most $r$ time remaining. Hence
\begin{equation}\label{z:initial-layer}
 B_j-1\le t_j+h<B_j\le t_j+r+b_j,\qquad b_j\ge b .
\end{equation}
Here all previously released small jobs, including the ones outside the
plan, have latest start at most $t_j+h$.

Every later small arrival that leaves $s=j$ unchanged has latest
start strictly below $B_j$. To see this, follow the layer up to the
earliest actual start of a new medium job, or until all $b_j$ small
positions have been locked. While $k$ stays at its value at $t_j$, the
plan ends at $B_j$, so failure to append gives the bound. If $k$ grows
and no new medium job has been locked, an unstarted medium slot must
remain in the plan. A small arrival can replace it and increase $s$.
Now suppose a new medium job starts while $b'>0$ of the $b_j$ small
positions remain. Its earliest possible time is $B_j-b'$, and the
last of the $b'$ required small jobs would start at
$B_j-b'+r+b'-1>B_j$. All small jobs known before this choice have
latest start below $B_j$, a contradiction. Once all $b_j$ positions
are locked, all $j$ small jobs are locked. Another small arrival
with $s$ unchanged would require at least $b$ unstarted positions by
\eqref{z:initial-layer}. This proves that every counted identity of this
layer can start offline only in $[t_j,B_j)$.

At the earliest event of layer $j$, let $a_j$ be the number of actually
started medium jobs, including a medium job still running. Every
medium job in the plan at that event belongs to the locked prefix.
Because the group runs continuously from time zero,
\begin{equation}\label{z:locked-end}
 B_j=j+r a_j .
\end{equation}
The integer $a_j$ never decreases across layers. For consecutive
nonempty layers $i<j$ let $e=j-i$. Just before the virtual update
opening layer $j$, at most $e$ previously revealed small identities
can have latest start at or after $B_i$. This snapshot includes earlier
virtual updates in the same batch. Each such identity arrived after
the earliest event of layer $i$ and increased $s$. If
$b_j>e$, the last slot of at least $b_j-e$ small jobs with earlier
latest starts is no earlier than $B_j-e-1$. This forces
$B_j-B_i<e+1$. By \eqref{z:locked-end}, $B_j-B_i=e+r(a_j-a_i)$,
so $a_j=a_i$ and the right endpoint advances by exactly $e$.

Place these two layers in the same segment when $b_j>e$. If
$b_j\le e$, start a new segment with $[t_j,B_j)$, of length at most
$e+c$ by \eqref{z:initial-layer}. Use $e=j$ for the earliest nonempty
layer, which also satisfies $b_j\le e$. Each new segment consumes at
least $b$ of the increases in $s$. All counted offline starts assigned
to a segment lie in a right-open interval of length at most the sum of
its $e$ values plus $c$. Distinct unit jobs start at least one unit
apart, so an integer upper bound on interval length also bounds the
number of starts. Each identity belongs to just one layer and segment,
even when two segments overlap in time. The sum of all $e$ values is
at most $s$, and the number of segments is at most $\lfloor s/b\rfloor$.
\end{proof}

\subsubsection{From group charges to an integer inequality}
\label{z:charging}

In a short-job phase with a count tie, take $(k,s,G)$ just before
the last short arrival that leaves $k$ unchanged. Count all offline
successes on short identities up to and including that arrival, and
the charged long jobs starting before $G$. Call this count $E$ and
let $z$ be the number of small jobs among those successes. The early
short identities all have latest start strictly before $G$ because
the last tied arrival cannot be appended. We will also use the
same bounds with the final plan when every charged job starts strictly
before the group end. The capacity bounds in \eqref{y:capacity} give
\begin{equation}\label{z:capacity}
 E\le 1+\lceil G\rceil,\qquad
 E\le 1+\left\lceil\frac{G+z(r-1)}{r}\right\rceil .
\end{equation}
The extra unit is the boundary exchange in \eqref{y:capacity}. If two jobs start
before the short phase, drop the long job and move the sole older short job to time zero.
The retained long starts stay fixed.

There are at most $s$ arrivals that strictly increased $s$ in the
prefix and at most $s+c\lfloor s/b\rfloor$ offline successes from
the other small arrivals, by Lemma~\ref{z:layers}. The last tied
arrival can add one more small job. Thus if the prefix has any small
arrival that leaves $s$ unchanged, then $s\ge b$ and
$z\le 2s+c\lfloor s/b\rfloor+1$. Substituting
$G=k+(k-s)(r-1)$ into the first bound of \eqref{z:capacity} and
$G=kr-s(r-1)$ into the second shows that $E\le\lfloor 5k/3\rfloor$
whenever
\begin{equation}\label{z:count}
 \min\left\{(k-s)(r-1),
      \frac{(s+c\lfloor s/b\rfloor+1)(r-1)}{r}\right\}
      \le \lfloor2k/3\rfloor-1 .
\end{equation}
If the prefix has no small arrival that leaves $s$ unchanged, then
$z\le s+1$. The second bound of \eqref{z:capacity} gives $E\le k+2$.
A count tie implies $G>h\ge2r$ and so $k\ge3$. The same $k\ge3$
bound applies to the final plan of a phase with a count tie. In both
cases $k+2\le\lfloor 5k/3\rfloor$.

The tail charge uses $r/h\le2/3$, which follows from $h\ge2r$.
After the last count
tie the $w$ remaining arrivals each increase $k$. The $i$th such
arrival precedes $G+(i-1)r$ and the phase ends at $F\le G+wr$ by
Lemma~\ref{y:tail}. If $w=0$, the early bound pays for the group.
If $w>0$ and at most $\lceil(w-1)r/h\rceil\le\lfloor2w/3\rfloor$
charged long jobs start in $[G,F)$, add these jobs and the $w$ late
short identities to $E$. Otherwise the last charged long job starts
at or after $G+(w-1)r$ and finishes after the latest start of every
short job in the group. All charged starts then precede $F$.
Apply \eqref{z:capacity} and the prefix count to the final plan,
whose count is $n=k+w$.

If there is no count tie, the algorithm completes every short identity. Apply the
no-tie comparison in Appendix~\ref{y:tailcharges}, with the short phase starting at time zero,
maximum short length $r$ and minimum long length $h$. It uses the common start
windows, growth of the visible tail by at most $r$ per arrival, and
$r/h\le2/3$ (here $r/h\le1/2$). For one short it charges at most one job
when $q=0$, and at most three when $q=1$. For $n\ge2$, all charged starts
before $F$ cost at most $n+1$ by \eqref{z:capacity} with the actual small
count. Otherwise at most $\lfloor2n/3\rfloor$ long jobs can start in $[0,F)$.
In the only remaining case ($q=0$ and every short job taken offline), the same
induction on the online short order puts every short job before a second charged
long job, forcing that long job to start after $F$. Thus the comparison there applies
for each value of $n$ and $q$ used here.

A pure-long group pays for at most one offline completion by the
group-start exchange in Lemma~\ref{y:group}. Each other group, with
$n$ completed short jobs and $q$ completed long jobs, pays for at most
$5(n+q)/3$ by the preceding bounds. Start with an optimal offline
schedule. By Lemma~\ref{y:group}, the retained remainder has all
starts at or after the group end, excludes all identities completed
online so far, and can serve as the comparison for the next group.
Summing over groups bounds the total offline count. It therefore suffices to verify
\eqref{z:count} for all integers $k\ge s\ge b$ under the conditions
of Theorem~\ref{z:main}.

\subsubsection{Certifying the parameter region}
\label{z:certificate}

For a fixed $r$ and $b$, the two functions in the minimum of
\eqref{z:count} are bounded above by the respective affine functions
$(k-s)(r-1)$ and $(\alpha s+1)(r-1)/r$. The minimum of these affine functions is at most
their common value at the intersection, $(r-1)(\alpha k+1)/(r+\alpha)$.
Since $\lfloor2k/3\rfloor-1\ge(2k-5)/3$, the integer inequality
follows whenever $Ck\ge B$, with $C,B$ as in
Theorem~\ref{z:main}. Requiring $Cb\ge B$ ensures $C>0$ and
$Ck\ge B$ for every $k\ge b$. Clearing denominators gives
\eqref{z:quadratic}.

For $C>0$, the remaining integers satisfy $b\le k<\lceil B/C\rceil$.
The leading term of \eqref{z:count} strictly exceeds $T_k$ exactly
when $s\le s_k$ in its feasible range. The second term is
nondecreasing in $s$, so checking \eqref{z:menu} proves
\eqref{z:count} for this entire range.

For each row $(R,m)$ of Table~\ref{z:table}, $m\ge R$, so
$h\ge2r$. Use $r=R$, $b=m+1$, and $c=\lceil R\rceil$ for the
certificate. For smaller $r$, both terms of \eqref{z:count} can
only decrease, because $r-1$, $(r-1)/r$, and $\lceil r\rceil$
are nondecreasing in $r$. For larger $h$, the actual value of $b$
can only increase, reducing the second term and restricting the
range $s\ge b$.

At each of the 22 corners, $C>0$ and both of the following checks
certify the finite part of \eqref{z:count} in exact arithmetic.
For a direct check, use the cutoff $\lceil B/C\rceil$ and test
every pair $b\le s\le k<\lceil B/C\rceil$. If $R=P/Q$ in lowest
terms, the two simultaneous strict violations to rule out are
\[
 (P-Q)(k-s)>QT_k,\qquad
 (P-Q)(s+c\lfloor s/b\rfloor+1)>PT_k .
\]
For the second check write $k=3n+j$ with $j\in\{0,1,2\}$ and
$T_k=2n+t_j$, where $(t_0,t_1,t_2)=(-1,-1,0)$.
The two violations require
\begin{align*}
 Dn &> (r-1)(s-j)+t_j,\\
 2rn &< (r-1)(s+c\lfloor s/b\rfloor+1)-rt_j .
\end{align*}
Eliminating $n$ and using $\lfloor s/b\rfloor\le s/b$ gives
$Cs<D+2rj-3rt_j$. For each $j$ and integer $s\ge b$ below this
strict cutoff, take
\[
 n=\max\left\{\left\lceil\frac{s-j}{3}\right\rceil,
          \left\lfloor\frac{(r-1)(s-j)+t_j}{D}\right\rfloor+1\right\}.
\]
This is the smallest admissible $n$ violating the leading inequality of
\eqref{z:count}, and gives the best chance of violating the second inequality.
The exact checks find no simultaneous violation. The reduction and
checks prove all the table bands. This completes the proof of
Theorem~\ref{z:main}. For each fixed $2<r<5$, the positive quadratic term
in \eqref{z:quadratic} eventually exceeds its linear right-hand side as $h$ grows.

\subsubsection{Failure at and above ratio five}

\begin{proposition}\label{z:failure}
For every $r\ge5$, every $h>r+1$, and every normalized long length
$L\ge h$, there is a finite input $I$ with these three lengths on which \VisiblePlan{},
starting from an empty machine, has $\ALG(I)<\tfrac35\,\OPT(I)$.
\end{proposition}

\begin{proof}
Define
\[
\begin{aligned}
 N&=\lfloor h/r\rfloor, &T&=(N+1)r, &\sigma&=T-h,\\
 K&=\lfloor h-r\rfloor, &\theta&=h-r-K, &
 \varepsilon&=(1-\theta)/2 .
\end{aligned}
\]
Release one medium job at zero. At $\sigma\in(0,r]$, release $N+1$
medium jobs and one long job of length $L$. Release one small job
at each of $T-K,\ldots,T-1$, and release $\lfloor h\rfloor+1$
small jobs together at $T+\varepsilon$.

The opening medium job finishes at $r$ since $T-K=\sigma+r+\theta>r$.
If $\sigma=r$, the completion is registered before the new batch and the
two or more medium jobs at $r$ trigger the short phase of the new
group. The batch at $\sigma$ has latest medium start $\sigma+h=T$.
For any prefix before the final batch, all revealed short jobs can
be kept by starting the remaining medium jobs in the slots
$r,2r,\ldots,T$, and assigning the early small job released at
$T-K+i$ to $T+r+i$. The latter start is valid since its latest
start is $T+r+i+\theta$. A feasible visible plan that keeps all
remaining medium jobs must use every available medium slot through
$T$, since there is precisely enough time for their consecutive
starts. Thus \VisiblePlan{} locks those medium jobs in order, including the
one at $T$ before the final batch appears.

At $T+r$, the last medium job has finished and the long job's start
window has closed. The latest small start is $T+\varepsilon+h$.
There are exactly $1+\lfloor h-r+\varepsilon\rfloor=K+1$
unit slots, and the final batch suffices to fill them. So
$A=N+3+K$. An offline schedule starts the opening medium job at
zero, each early small job at its release, and all final-batch jobs
in successive unit slots from $T+\varepsilon$. It follows that
$O\ge K+\lfloor h\rfloor+2$. With $z_0=\lfloor r\rfloor$
we have $K\le\lfloor h\rfloor-z_0$ and $\lfloor h\rfloor\ge Nz_0$,
hence
\[
 5A-3O\le 5N+9+2K-3\lfloor h\rfloor
       \le 9-2z_0+N(5-z_0)\le -1 .
\]
\end{proof}

%% file: sections/app_s3.tex
\subsection{Three short lengths}\label{s3:section}

\begin{algorithm}[tbp]
\small\caption{\QueueReplace{}}\label{alg:queue}
\begin{algorithmic}[1]
\State After any credit, process the entire new batch by increasing \((p_j,\mathrm{ID}_j)\)
\State For each \(j\), let \(T\) be the finish of the current plan, or \(t\) if empty
\State \quad If \(T\le t+H\), append \(j\) at \(T\)
\State \quad Otherwise find the earliest longest unstarted reservation
\State \quad If its length exceeds \(p_j\), replace it in place and advance later starts by the difference
\State \quad Otherwise discard \(j\); replaced and discarded jobs never return
\State After the entire batch, start the queue head if idle; finish each started job\AlgLine{alg:queue:dispatch}
\end{algorithmic}
\end{algorithm}

We prove Theorem~\ref{front:short} using Algorithm~\ref{alg:queue}.
Line~\ref{alg:queue:dispatch} ensures updates precede dispatch. An append meets the new window. A replacement starts in
\( [t,r_{\mathrm{old}}+H]\subseteq[t,t+H] \) and advances only starts
of already released jobs, which still start at or after \(t\).
A group starts with an empty plan and ends when it drains,
before processing a coincident batch. Each position earns a point
even if its identity changes before it starts.

\subsubsection{From release histories to counts}

Fix one global offline schedule and charge each success to its
release group, regardless of its start. Within a group, set its start
to zero and use $x$ as the time unit, so $1<u=y/x<R=z/x<h=H/x$.
If every job appends, the group covers its full charge. Otherwise,
take the last failed append at release $t$, including any append
failure resolved by replacement. Just before its update, let
$(a,b,c)$ count all planned positions of lengths $1,u,R$, including
running and completed positions. With $n=a+b$, $k=a+b+c$ and no idle
time within the group, the plan ends at
\begin{equation}\label{s3:tail}
 T=a+bu+cR=kR-(u-1)a-(R-u)n>t+h,\qquad k>h/R>1.
\end{equation}
Jobs through this update are \emph{early}, even if it splits a
batch. The $m$ later jobs append, giving $k+m$ online points
and adding at most $m$ offline points.

Put $w=\lfloor5k/3\rfloor$. If at least $w+1$ early jobs succeed offline,
the earliest $w$ in start order have counts $(a',b',c')$ satisfying
\begin{equation}\label{s3:bad}
 a'+b'+c'=w,\qquad a'+u b'+R c'<T.
\end{equation}
Their work fits before the $(w+1)$st early start at or before $t+h<T$,
even with intervening jobs from other groups. Ruling out
\eqref{s3:bad} bounds the group charge by $w+m\le5(k+m)/3$.
Summing gives $\ALG(I)\ge\tfrac35\,\OPT(I)$.

\paragraph{Thresholds and unchanged counts.}
For $p\in\{1,u\}$, lengths at most $p$ are \emph{low}. The cumulative
low-position count never decreases. It increases by one when a low
arrival appends or replaces a high position. An unchanged count
at a low arrival means appending failed and every waiting position
was low, since a longest high reservation would be replaced.
At least one position waits because the running job alone has
at most $R<h$ time left.

For each count $j$ at which a low arrival leaves the count unchanged
through the cutoff, let $t_j$ be the earliest date of such an arrival.
Use the plan immediately before that update. Let $b_j$ be the number
of waiting positions and $B_j$ the tail of the plan. The remaining
running time is at most $R$. Thus
\begin{equation}\label{s3:bmin}
 t_j+h<B_j\le t_j+R+b_jp,\qquad
 b_j\ge b_p:=\left\lfloor\frac{h-R}{p}\right\rfloor+1.
\end{equation}
All unchanged-count arrivals at count $j$ that succeed offline start
in $[t_j,B_j)$. To see this, follow the $b_j$ low positions then
waiting. Their lengths can only decrease. Any new high position
comes after these positions. As long as a new high position waits,
another low arrival increases the count. After all $b_j$ positions
have started, a low arrival either replaces a waiting high position
or can append because at most a running job remains. Hence an
unchanged-count arrival at count $j$ occurs while one of the original
low positions still waits and all positions behind it are also among
the original low positions. The current tail is at most $B_j$, and
the strict append failure gives a latest start strictly before $B_j$.
The order of virtual updates makes the same reasoning valid inside a
single batch.

\paragraph{A position that remains in the queue.}
For consecutive counts $i<j$ with such arrivals, write $g=j-i$.
Between the two snapshots, exactly $g$ positions become low.
If $b_j>g$, an unstarted low position in the earlier snapshot still
waits in the later one. At the earlier snapshot every high position
has already started. Every later high position forms behind the
surviving position and cannot start before it. At the later snapshot
all waiting positions are low again. The sets of high positions in
the two snapshots are therefore identical, as are their lengths.
All old low positions can only shorten, and each newly low position
contributes at most $p$. Consequently
\begin{equation}\label{s3:survivor}
 B_j\le B_i+gp .
\end{equation}
The argument follows a position through replacements of its identity.
When $b_j\le g$, start a new interval at $t_j$. Use $g=j$ for the
earliest count with an unchanged-count arrival, which also satisfies $b_j\le j$.
The opening interval has width at most $R+b_jp\le R+gp$.
Subsequent counts extend its right endpoint by at most $gp$ by
\eqref{s3:survivor}. In each interval take the largest right endpoint
encountered, so a decrease in a later tail causes no loss. If the
sum of increments assigned to an interval is $G$, its width is at
most $R+Gp$. The sums $G$ over all intervals total at most the
low-position count $n_p$ immediately before the cutoff. Each new
interval costs at least $b_p$ increments by \eqref{s3:bmin}, so there
are at most $\lfloor n_p/b_p\rfloor$. An identity is assigned to a
single interval even when intervals overlap.

\paragraph{At most one waiting low position.}
Suppose $R\le2$ and an interval has $G=1$. It contains a single count
and, at the earliest unchanged-count arrival, exactly one waiting low
position. Let $v$ be its planned start, so $v-t_j\le R$.
For $p=1$, unchanged-count successful starts lie in $[t_j,v+1)$,
whose width is at most three. For $p=u$, suppose four of these
arrivals succeed offline. The opening three in offline order must all
have length $1$. If one had length $u$, their combined length would
be at least $2+u\ge R+u$, so the fourth could not start in
$[t_j,v+u)$. In virtual release order, the earliest length-$1$ arrival
among these successful jobs makes the unique waiting position
length $1$ if it was longer. At the second such arrival, the plan
then ends by $v+1$, so the arriving job has latest start strictly before $v+1$.
Earlier arrivals have windows that close at least as early, since all windows have
slack $h$. All subsequent unchanged-count arrivals see a tail no
later than $v+1$. Thus the four starts belong to $[t_j,v+1)$ after
all. A half-open interval of width at most three admits at most
three starts separated by at least one. This also covers the case
where the arrivals have the same release date, since their latest starts
then coincide.

\subsubsection{The twofold span}

If $R\le2$ and an interval has $G\ge2$, its width is at most
$R+Gp\le2+2G\le3G$. The same bound of $3G$ starts holds for $G=1$
by the single-position argument. Summing over intervals gives at
most $3n_p$ unchanged-count successes for either threshold, even
at small slack $R<h<2R$. There are at most $n_p$ increasing
arrivals before the cutoff and at most one further increasing
arrival at the cutoff itself. For the jobs in \eqref{s3:bad}, this gives
\begin{equation}\label{s3:four}
 a'\le4a+1,\qquad a'+b'\le4n+1.
\end{equation}

\begin{proof}[Proof of Theorem~\ref{front:short}]
For fixed counts, the online work minus offline work in
\eqref{s3:bad} is affine on the closed triangle $1\le u\le R\le2$.
Its value at $(u,R)=(1,1)$ is $k-w\le0$. At $(1,2)$, let
$(s,q)=(n,a'+b')$ be the online and offline counts of length one.
At $(2,2)$ use $(s,q)=(a,a')$. At either vertex, a positive difference
would give $q-s\ge2(w-k)+1$. Since $q\le4s+1$ and $q\le w$, it
would require $3s\ge2(w-k)$ and $s\le2k-w-1$.
For $k=3j$, these are $3s\ge4j$ and $s\le j-1$. For $k=3j+1$
they are $3s\ge4j$ and $s\le j$, with $j\ge1$ since $k\ge2$.
For $k=3j+2$, they are $3s\ge4j+2$ and $s\le j$. Each pair is
inconsistent. The difference is thus nonpositive on the triangle.
By \eqref{s3:bad} and the group comparison, $\ALG(I)\ge\tfrac35\,\OPT(I)$.
\end{proof}

%% file: sections/app_weighted.tex
\section{Proofs for the weighted section}\label{w:app}

This appendix proves the results of Section~\ref{w:section}.
Appendix~\ref{w:charging} sets up the charging argument for
Algorithm~\ref{alg:weighted} and proves the guarantee of
Theorem~\ref{w:baseline}, Theorem~\ref{w:short} and
Proposition~\ref{w:zero}. Appendix~\ref{w:exactproof} proves
Theorem~\ref{w:finite} and Corollary~\ref{w:early}.
Appendix~\ref{w:transfers} transfers integer and zero-slack constructions
to positive slack and builds the finite tree for the upper bound of
Theorem~\ref{w:baseline}. Appendices~\ref{w:forkproof}
and~\ref{w:pairproof} prove Theorems~\ref{w:forks}, \ref{w:offers}
and~\ref{w:paired}. Appendix~\ref{w:bproof} treats equal lengths
(Theorems~\ref{w:equal} and~\ref{w:reveals}), and
Appendix~\ref{w:restricted-proof} treats restricted weights
(Proposition~\ref{w:restricted}).

\subsection{Charging offline starts to the running job}\label{w:charging}

An optimal schedule can omit all unsuccessful attempts. A \emph{chain}
starts when the online machine dispatches after idleness or a completion,
and ends at the next completion. The algorithms in Algorithm~\ref{alg:weighted} switch only at events, so
each chain in a finite input ends. Divide a chain into groups at the
extra weight-based switches of the algorithm, including a switch meeting
both tests. For \SoonerOnly{} the entire chain is one group.

Under the shorter-is-no-lighter condition the heaviest, shortest-on-ties
candidate is shortest among all startable waiting jobs. A switch to finish
earlier requires a strictly shorter job. A switch to a strictly heavier
job cannot increase full length. Running weight therefore never falls
within a chain, and a fresh selection dominates every startable weight,
including that of the displaced incumbent. Within a group the projected
finish \(F(u)\) never increases. After dispatch, every startable job \(X\)
satisfies \(F(u)\le u+p_X\). This follows from line~\ref{alg:weighted:finish} when the
incumbent stays and from minimum length at a fresh start. It persists
between decisions because waiting only delays a fresh finish.

Fix an offline start \(u\) of job \(X\). If online has completed \(X\)
by \(u\), charge \(w_X\) to its own completion. There is at most one such
\emph{identity charge} per chain. Otherwise online is busy, since \(X\)
is startable. Use the post-decision state at an event and charge the
group \([g,b)\) containing \(u\). Then \(u<b\le F(u)\le u+p_X\).
Two intervals satisfying this inequality overlap just before \(b\).
Thus a group receives at most one \emph{ordinary charge}.

\paragraph{Final group and transfer.}
For either algorithm permitting weight-based switches, let \(A\) be the job
completing its chain on \([a,v)\) with weight \(W\). Let \(x\) be the
final group's ordinary charge (zero if absent), and \(e\in\{0,W\}\)
its identity charge. If \(x+e>2W\), the ordinary job \(X\) weighs
\(x>W\). Then \(p_X\le p_A\) and its offline start satisfies
\(u\ge v-p_X\ge a\). If \(r_X\le a\), it would have been startable at
\(a\), preventing the selection of the lighter \(A\). A displaced heavier
incumbent is also impossible. Thus \(r_X>a\ge r_A\).
When \(e=W\), offline starts \(A\) no earlier than \(v\), so
\(v\le\ell_A\le\ell_X\) by ordered latest starts.
When \(e=0\), \(x>2W\). This is impossible for \DoubleOrSooner{}
by line~\ref{alg:weighted:double}.
For \SoonerOrFarDouble{} the arrival of \(X\) would have triggered a
switch by line~\ref{alg:weighted:far} if \(v-r_X>H\), hence \(v\le r_X+H\). In either applicable case,
\(X\) is unfinished and startable at \(v\), including the closed endpoint.
The next chain starts immediately with weight at least \(x\). Send it
\(x+e-2W\le x\). A chain retains at most \(2W\) from these two charges
and can receive a transfer only from its immediate predecessor, bounded
by the receiving chain's initial weight.

\paragraph{The guarantee in Theorem~\ref{w:baseline}.}
For \DoubleOrSooner{}, every ordinary charge in a nonfinal group is
at most twice the group's terminal weight because the doubling test failed
or a dominating candidate just started. For group terminal weights
\(W_0,\ldots,W_k=W\), strict doublings give
\(\sum_{i<k}W_i\le W-W_0\). After transfers the total per chain is
at most \(2\sum_{i=0}^kW_i+W_0\le4W\).
Summing establishes the ordered-slack guarantee. The matching
unrestricted-length tree appears in Appendix~\ref{w:transfers}.

\paragraph{Theorem~\ref{w:short}.}
Write \(P=\kappa H\). If an ordinary charge \(X\) outweighs its chain's
completed job, let \(s\) be the start of the attempt running at its offline start.
Eligibility and the weight comparison force \(r_X>s\).
The chain ends at \(v\le s+P<r_X+P\).
Fix \(z>0\) and call a chain high when its completed weight is at least
\(z\). If \(N_z\) chains are high, they can pay for \(2N_z\) high ordinary
and identity charges. A high ordinary charge \(X\) on a low chain
precedes a run of adjacent high chains, since at \(v\) the waiting \(X\)
is still startable. Each run has at most one such predecessor, with an
idle gap breaking a run. If online completes \(X\) within the run, that
chain's identity-charge position is free because offline already started \(X\).
Otherwise, after \(j\) chains for \(0\le j<m\) the time is at most
\(v+jP<r_X+(j+1)P\le r_X+H\). A further high chain must start.
The remaining preceding charges thus have disjoint runs of at least
\(m\) high chains each. The number of offline weights at least \(z\)
is at most \((2+1/m)N_z\). Integration over \(z>0\) yields the guarantee.

For sharpness choose \(M>1\), \(0<2\delta<P\) and
\((2m+1)\delta<(m+1)P-H\). Give length \(P\) weight one and all
positive lengths below \(P\) weight \(M\), extending by one above \(P\).
Release the light job at zero, then \(m+1\) jobs of length \(P-\delta\)
at \(\delta\). At \(P+i(P-2\delta)\), \(0\le i<m\), add one job of
length \(P-2\delta\). The early batch ties the incumbent's finish.
Each subsequent completion selects the newly released shorter heavy job.
At \(P+m(P-2\delta)>\delta+H\) the early batch has expired, so the algorithm
earns \(1+mM\). Offline runs the entire early batch from \(\delta\)
and then the later jobs in order. Its last early job and every later job
wait \(m(P-\delta)\le H\), giving at least \((2m+1)M\). Let \(M\to\infty\).

\paragraph{Proposition~\ref{w:zero}.}
With \(H=1\), set \(L=\kappa>1\), \(\delta=(L-1)/2\).
Release \((r,p,w)=(0,L,1),(\delta,L-\delta,M)\), where \(M>1\).
A step function drops from \(M\) to one immediately above \(L-\delta\).
The finishes tie. The second job expires at \(\delta+1<L\), and offline
can earn \(M\). Let \(M\to\infty\).

\subsection{The exact guarantee for a real length cap}\label{w:exactproof}

\paragraph{Empty groups.}
Use the charge assignment above for \SoonerOrFarDouble{}. Number a
chain's groups chronologically. In a nonfinal group \(i\) let \(P_i\) be
its initial full length, \(W_i\) its terminal weight and \([g_i,b_i)\)
its interval. The switch at \(b_i\) has remaining time strictly above
\(H\) by line~\ref{alg:weighted:far}. Hence \(F(u)>b_i+H\) throughout and \(b_i-g_i<P_i-H\).
An ordinary charge \(X_i\) weighs at most \(2W_i\). At the last
decision at or before its offline start, \(X_i\) was startable.
If \(w_{X_i}>2W_i\), a fresh choice would weigh at least \(w_{X_i}\),
and an incumbent of weight at most \(W_i\) could not stay since more
than \(H\) work remained. This contradicts the terminal weight \(W_i\).
Equality \(w_{X_i}=2W_i\) is allowed. The next initial weight is strictly
above \(2W_i\), so \(p_{X_i}\ge P_{i+1}\).

Every block of \(s\) consecutive nonfinal groups contains at least
\(\lfloor s/\kappa\rfloor\) groups with no ordinary charge. For a block
\(a,\ldots,c\) with charged ends, disjointness of the offline attempts
gives, with \(u_i\) their start times,
\[
 \sum_{a\le i<c:\,i\ {\rm charged}}P_{i+1}
 \ \le\ u_c-u_a\ <\ \sum_{i=a}^c(P_i-H).
\]
If \(z\) groups are empty, cancellation leaves \(z+1\) lengths, each at
most \(\kappa H\), and gives \(s<\kappa(z+1)\). This also covers a
single charged group. Restoring omitted empty end groups increases both \(s\)
and \(z\) by one per group, preserving the inequality. The bound holds
directly when the block contains no charges.

An incoming transfer forces the receiving chain's initial group to be
empty if that group is nonfinal. Let \(s\) be the chain start and \(u<s\)
the preceding offline start of the job \(X\) causing the transfer.
Since \(X\) is startable at \(s\), \(u\ge r_X\ge s-H\).
The new job is a shortest startable choice, so \(p_X\ge P_1\).
Now \(s+P_1>b_1+H\) implies \(u+p_X>b_1\). Hence offline occupies the
entire group with \(X\), whose start was already charged to its predecessor.

\paragraph{Summing the charges.}
Index the \(n\) nonfinal groups backwards from the completion of weight
\(W\). Their ordinary charges are bounded by \(a_jW=2^{1-j}W\),
\(1\le j\le n\), by strict doublings. The incoming transfer is at most
\(2^{-n}W\). Put
\[
 b_j=1-\lfloor j/\kappa\rfloor+\lfloor(j-1)/\kappa\rfloor,\quad
 S_t=\sum_{j=1}^t a_j b_j,\quad S_0=0,\quad S_\infty=\lim_{t\to\infty}S_t .
\]
If \(N_j\) counts charged reverse positions through \(j\), then
\(N_j\le j-\lfloor j/\kappa\rfloor=\sum_{i\le j} b_i\) (indices
start at 1). Partial summation bounds
\(a_tN_t+\sum_{j<t}(a_j-a_{j+1})N_j\) by \(S_t\).
Without a transfer the nonfinal charge is at most \(S_\infty W\).
With one, reverse position \(n\) is empty, so together they cost at most
\((S_{n-1}+2^{-n})W\) if \(n\ge1\), or \(W\le S_\infty W\) if \(n=0\).
After paying for the final group the factor is therefore bounded by
\[
 2+\max\{S_\infty,\ \sup_{n\ge1}(S_{n-1}+2^{-n})\}. \tag{*}\label{w:charge-factor}
\]

The zero positions in \(b_j\) are \(\lceil i\kappa\rceil\), \(i\ge1\).
For \(\kappa\ge2\) each adjacent pair contains a one, so
\(S_\infty-S_{n-1}\ge 2^{-n}\). Subtracting the weights of the zeros
from \(\sum_{j\ge1}a_j=2\) gives the stated series for \(C\).
For \(1<\kappa<2\), put \(k=\lceil1/(2-\kappa)\rceil\).
The initial \(k-1\) zeros are at \(2,4,\ldots,2k-2\) and the next at
\(2k-1\), since \(1\le k(2-\kappa)<2\), including equality on the left.
Put \(n_0=2k-2\) and \(D_n=S_{n-1}+2^{-n}-S_\infty\).
For \(n<n_0\), \(b_n\) or \(b_{n+1}\) equals one and \(D_n\le0\).
There are no consecutive ones as \(2/\kappa>1\).
The tail from \(n_0+2\) weighs at most \((2/3)2^{-n_0}\), so
\(D_{n_0}\ge2^{-n_0}/3\). Also \(D_{n_0+1}=D_{n_0}-2^{-n_0-1}\),
and \(D_n\le2^{-n_0}/4\) for \(n\ge n_0+2\).
Thus (*) is \(2+\sum_{i=0}^{k-2}4^{-i}+4^{1-k}=(10-4^{1-k})/3\).

\paragraph{Matching inputs for Theorem~\ref{w:finite} and Corollary~\ref{w:early}.}
Normalize \(H=1\) and put \(q=\kappa>1\). Fix \(n\ge1\). Select all
reverse positions \(j\le n\) with \(b_j=1\) for the term \(S_\infty\),
or only such \(j<n\) for the transfer term. For each selected \(j\),
\(\omega_j=j-q\lfloor j/q\rfloor\in[1,q)\), since the floor does not
increase at \(j\). Choose
\[
 \gamma=\tfrac14\min\bigl(\{q-1\}\cup\{q-\omega_j:j\text{ selected}\}\bigr),
 \qquad \delta=\frac{\gamma}{8(n+1)},\qquad \xi=\frac{\delta}{8(n+2)}.
\]
Let \(T=q-1-\delta,\ s_i=iT,\ p_i=q-2(i+1)\xi,\ w_i=(2+\eta)^i\)
for \(\eta>0\), and \(U=n(q-1)+q-\gamma\). Release
\(A_i=(s_i,p_i,w_i)\) for \(0\le i\le n\). At each selected \(j=n-i\),
release \(B_i\) of length \(p_i-\xi\) and weight \(2w_i\) at
\(u_i=U-q(j-\lfloor j/q\rfloor)\). Add \(B_n\) with the same length
and weight formulas at \(U-1\).

The offset \(u_i-s_i=q-\gamma-\omega_j+i\delta\) lies in \((\xi,T)\) because
\(q-\omega_j\ge4\gamma\), \(\omega_j\ge1\), and
\((n+1)\delta<\gamma\). The terminal offset \(q-1-\gamma+n\delta\)
lies in the same interval. Thus \(B_i\) arrives too late to advance the
finish, and its weight ties the strict doubling threshold
in line~\ref{alg:weighted:far}, or line~\ref{alg:early:switch} for equal lengths. At \(s_{i+1}\), however,
\(p_i-T>1\) and \(w_{i+1}>2w_i\), so the algorithm switches at every main
release. It earns only \(w_n\). All remaining latest starts are at most
\(U<s_n+p_n\), since \(n\delta+2(n+1)\xi<\gamma\).
Offline starts each selected \(B_i\) at release and \(B_n\) at its closed
endpoint \(U\). Successive selected values of \(j-\lfloor j/q\rfloor\)
increase by one, starting at one, so these starts are \(q\) apart.
Lengths decrease as \(p_i,p_i-\xi,p_{i+1}\), while
\(w_i<2w_i<w_{i+1}\). One nonincreasing step function supplies all
weights. Without a transfer the displayed offline total divided by
\(w_n\) tends to \(2+S_n\) as \(\eta\downarrow0\). Let \(n\to\infty\).

For the transfer term, shift the construction with \(j<n\) by \(s=q\).
Add jobs \((0,q,\sigma)\), \((s-1,q-\xi,1-\sigma)\) with
\(0<\sigma<1/2\). Their lengths and weights extend the same function.
At \(s-1\) exactly one time unit remains, and \(q-\xi>1\).
The incumbent stays. At \(s\) the algorithm picks \(A_0\) over the weight
\(1-\sigma\) still startable at its endpoint, earning \(\sigma+w_n\)
in total. Offline takes this additional job at \(s-1\), finishing by
\(s+q-1\). Each selected \(B_i\) now has \(i\ge1\) and arrives at
\(s+i(q-1)+q-\gamma-\omega_j>s+q-1\). The terminal start also follows
this time. Sending \(\eta,\sigma\downarrow0\) gives the ratio of offline
to online weight \(2+S_{n-1}+2^{-n}\), attaining \eqref{w:charge-factor} in the limit
with \(n=n_0\) when \(q<2\). Replacing every length by \(q\) preserves the
online decisions and the offline spacings. In the transfer example the
additional job then finishes exactly at \(s+q-1\). This gives sharpness
for \(\Bclass(1/q)\) as well. Multiplying all times by \(H\) restores
the specified slack.

\subsection{Two transfers and a finite unrestricted-length tree}\label{w:transfers}

\paragraph{Rounding on integer inputs.}
Suppose releases, lengths and latest starts are integers. Rounding down
every successful offline start preserves its window and order, since
\(v\ge u+p\) implies \(\lfloor v\rfloor\ge\lfloor u\rfloor+p\).
Conversely any slotted schedule is a continuous schedule. To copy a
continuous deterministic algorithm online, at integer \(t\) reveal the batch
and simulate the algorithm up to, but excluding, \(t+1\). Record the identity
and start \(u\) of the attempt occupying a left neighborhood of \(t+1\),
if one exists. Continue copying that same attempt if already copying it.
Otherwise begin a new copy only when \(t=\lfloor u\rfloor\) is startable.
Idle on a missing record or an identity already completed. Keep the
original simulation independent of these decisions. For a successful
attempt \([u,u+p)\), all \(p\) slots starting at \(\lfloor u\rfloor\)
record it, including the last slot when \(u\) is integral. Thus every
successful identity is copied or already completed. No slot reads the
next batch. For integer releases and lengths and real common slack \(h\),
the slotted latest starts are \(r_j+\lfloor h\rfloor\), by the same argument.

\paragraph{Transferring a finite interval tree.}
Let a public zero-slack tree have integer releases and positive integer
lengths, with the full batch visible on arrival. For a prescribed \(H>0\)
choose an integer \(M>H\) before its root. Replace \((r_i,p_i,w_i)\)
by \((Mr_i,Mp_i,w_i)\), giving each job slack \(H\).
Disjoint original intervals fit at their scaled releases.
If \(r_i<r_j<r_i+p_i\), integrality gives
\(Mr_i+H<Mr_j\) and \(Mr_j+H<M(r_i+p_i)\), so the two successes
conflict in either order. Simultaneous jobs also conflict, since
\(Mp_i>H\). The offline feasible subsets coincide. To copy a restart
algorithm in the original interval model, probe the scaled simulation at
\(Mr+H+\epsilon\), where \(0<\epsilon<M-H\). There is no next batch
before the probe, and a successful job of this batch must be running.
Accept that identity at \(r\) if present, otherwise retain the current
job. Every subsequent overlapping batch has its probe strictly inside
the successful attempt, so the copy never cancels such a job. This
transfers the upper bound even against continuous waiting and restarts.
For a finite rational tree, clear a single denominator for every branch
before applying the construction. Equal lengths stay equal, but this transfer
changes \(H/p\) and generally replaces \(f(x)\) by \(f(x/M)\).
For proportional weights scale weights by \(M\) too.

\paragraph{The finite price tree for Theorem~\ref{w:baseline}.}
At integer slack one, fix \(1<R<q<4\). Choose integers
\(M>Rq/(q-R)\), \(N\ge2\) with \(1+(N-2)(1-q/4)\ge q\).
Let \(K=5^NM,\ G_N=2,\ G_i=KG_{i+1}+3\) for \(1\le i<N\), and
choose integer \(P\) with \(P-K>KG_1+3\).
Price \(j\in\{1,\ldots,K\}\) has length \(P-j\). One common D function
is \(f(x)=\max(1,\min(K,P-x))\) for \(x>0\), with \(f(0)=0\).
A successful slotted attempt on an offer released at \(r\) occupies
\([r+1,r+2)\), whether it starts at \(r\) or \(r+1\).
Call the offer taken if it occupies this slot.

Release \(A_0\) of weight \(w_0=M\) at zero. A missed test stops with
online reward zero. At each continuing stage the algorithm has earned zero,
only the incumbent \(A_i\) of weight \(w_i\) can still succeed, and
offline has retained jobs of total \(S_i\), feasible at their releases
before the next offers (\(S_0=0\)). Stage \(i+1\) offers consecutive
prices \(1,\ldots,K\), spaced \(G_{i+1}\) apart. The opening stage starts
at 2, and its final test starts by \(2+(K-1)G_1+1<P-M\).
If a missed offer \(j\) has \(S_i+j>Rw_i\), stop. Offline appends \(j\)
and the algorithm earns at most \(w_i\). Taking any offer kills the incumbent,
because the test is after its latest start and before its earliest finish.
If \(j<M/R\), stop and compare that offer alone to \(A_0\). Otherwise
\(w_{i+1}=j\ge M/R>1\). The rejected predecessor \(j-1\) did not cause
a stop, so offline can retain it and \(S_{i+1}=S_i+j-1\le Rw_i\).

For the timing induction suppose stage \(i\) ended with a take at \(r\)
of length \(p\). The predecessor was released at \(r-G_i\) with length
\(p+1\). Start the next stage at its finish \(r+p-(G_i-1)\), strictly
after \(r+1\). Its final test begins at most
\((K-1)G_{i+1}+1<G_i-1\) later, before \(r+p\).
Every release follows the preceding test. Thus the retained jobs fit and
no additional online job can have finished along a continuing branch.

Since \(w_{i+1}\le Rw_i+1\le5w_i\), \(w_i\le5^iM\). Before stage \(N\)
ends, refusing every offer through \(K\) forces a stop. For \(i\ge1\)
put \(a_i=w_i-1,\ x_i=S_i/a_i\). We have \(x_1=1\). Since
\(w_i\ge M/R>q/(q-R)\), continuation requires
\(0<a_{i+1}\le q a_i-S_i\), hence \(x_i<q\), and
\[
 x_{i+1}-x_i\ \ge\ 1+\frac{x_i}{q-x_i}-x_i
 =\frac{(x_i-q/2)^2+q(1-q/4)}{q-x_i}\ \ge\ 1-q/4 .
\]
Continuation \(N\) would require \(x_{N-1}<q\), yet
\(x_{N-1}\ge1+(N-2)(1-q/4)\ge q\).
All branches thus belong to one preannounced finite tree, and some leaf
satisfies \(\OPT>R\ALG\). Rounding transfers it to arbitrary continuous
decisions. Multiplying all times and lengths by the prescribed \(H\)
gives that common slack and the function \(x\mapsto f(x/H)\).
Let \(R\uparrow4\). For Corollary~\ref{w:limit}, each such tree has a
finite cap \(K_R=\max_j p_j/H\) and remains admissible for all
\(\kappa\ge K_R\). Theorems~\ref{w:short} and~\ref{w:finite} give the
strict lower bound at every finite cap.

\begin{table}[H]
\centering\small
\caption{Bounds on the optimal strict deterministic restart ratio for
unrestricted lengths. The equal-length row permits a different common
length on each input. D ranges over functions and jobs. For common
\(H>0\) and each target above \(1/4\), one function suffices even if disclosed
before the algorithm is chosen.}\label{w:comparison}
\begin{tabular}{@{}llll@{}}
\toprule
Weight condition & \(H=0\) & Fixed common \(H>0\) & Individual slacks\\
\midrule
Unit & \(1\) W & \([1/2,3/5]\) P,Q & \(1/2\) P\\
Arbitrary & \(0\) I & \(0\) I,T & \(0\) I\\
Proportional \(w_j=p_j\) & \(1/4\) W & \(1/4\) F,T & \(1/4\) F,W\\
Standard C, fixed \(f\) & \(1/4\) W & \(1/4\) B,T & \(1/4\) B,W\\
D, whole class & \(1/4\) W,T & \(1/4\) D\ref{w:baseline},T & \([1/5,1/4]\) B,W,T\\
Equal length, arbitrary weights & \(1/4\) W & \(1/4\) D\ref{w:baseline},T & \(1/4\) B,W\\
\bottomrule
\end{tabular}
\par\smallskip\begin{minipage}{\linewidth}\footnotesize
W denotes Woeginger~\cite[Prop.~2.1, Thms.~3.2, 3.4 and Cors.~4.5, 5.2]{woeginger-intervals}.
P denotes Hoogeveen et al.~\cite[Thms.~1 and~3]{hoogeveen-potts-woeginger}.
Q denotes Theorem~\ref{front:fork}.
I denotes Canetti and Irani~\cite[Thm.~1]{canetti-irani}.
F denotes Fung at zero penalty~\cite[Thm.~1]{fung-penalties}.
B denotes Borodin et al.~\cite[Thms.~7, 9 and~12]{borodin-he-mottu}.
Their \(1/4\) guarantees for standard C and equal lengths hold with permanent
revocation, a legal choice under restarts. Their Theorem~12 gives the
D guarantee \(1/5\). D\ref{w:baseline} denotes Theorem~\ref{w:baseline},
whose weight condition holds vacuously at equal lengths.
T denotes Appendix~\ref{w:transfers}. Standard C requires \(f(0)=0\) and
a strictly increasing function convex on the domain including zero.
Individual nonnegative slacks include zero. With permanent revocation
the unit-weight ratio for individual slacks and unrestricted lengths
is zero~\cite[Cor.~5]{borodin-he-mottu}.
\end{minipage}
\end{table}

\paragraph{The comparison table.}
Canetti and Irani's integer interval witnesses~\cite[Thm.~1, Secs.~2--3]{canetti-irani} transfer by the finite-interval
construction. Their proof reveals all requests for the current time
unit together. After scaling these form the batch at \(Mr\).
The probe at \(Mr+H+\epsilon\) follows its latest start and precedes
the next possible batch.

For the zero-slack D upper bound, take the finite equal-length tree
in Woeginger's construction~\cite[Sec.~4 and Cor.~5.2]{woeginger-intervals}.
We shorten each length \(p\) to \(p-\eta w_j\). Choose one \(\eta>0\)
so small that \(\eta\max_j w_j\) is less than \(p\) and every positive
overlap on every leaf. Disjoint pairs stay disjoint. Copy the shortened
algorithm's starts at release in the original zero-slack model. No new
release falls between a shortened completion and its original finish,
so each shortened success can also finish in the copy. The same
conflicts preserve the offline optimum. The prices extend to a single
D function by monotone interpolation and constant extension at the ends.
Woeginger gives the lower bound~\cite[Thm.~3.4]{woeginger-intervals}.

The same price-tree argument gives fixed-positive-slack upper bounds for
equal lengths and for each prescribed standard C function.
Use integer \(D>H\), \(G_N=D+1,\ G_i=K G_{i+1}+D+2\), and
nondecreasing lengths \(P_j\) with \(P_1>KG_1+3D+3\).
Probe each offer at \(r+H+\epsilon\), where \(0<\epsilon<\min(1,D-H)\).
The opening stage starts at \(D+1\). After a take of rank \(j\)
at \(r\) in stage \(i\), begin the next at \(r+P_j-G_i\). The
retained predecessor finishes by that time, since \(P_{j-1}\le P_j\).
The last new probe is strictly before \(r+P_j\) since
\((K-1)G_{i+1}+H+\epsilon<G_i\). Thus the same stopping and termination
inequalities hold verbatim in ranks. Take all \(P_j\) equal for the
equal-length row, or \(P_j=f^{-1}(Bj)\) for standard C, choosing \(B\)
so large that \(P_1\) meets the bound. Such \(f\) is continuous,
strictly increasing and unbounded by convexity and a positive secant
slope. Rewards are then \(B\) times rank on the entire tree.
This includes \(f(p)=p\). In the individual-slack column the same
upper bounds follow by including the zero-slack inputs.

\subsection{Public trees for length-bounded jobs}\label{w:forkproof}

\paragraph{Two leaves in Theorem~\ref{w:forks}.}
Normalize \(H=1\). For \(n\ge2\) put \(u=2\epsilon,\ v=3\epsilon,\ t=4\epsilon\),
\(b=(1-u)/n,\ a=b+u+t\). Since \(a\to1/n<\kappa\), choose
\(\epsilon>0\) small enough that \(a\le\kappa,\ t<\min(a,u+b)\) and
\(t-u<b\). Release a length-\(a\) job \(A\) at zero and \(n-1\)
length-\(b\) jobs at \(u\). The left leaf adds one short job at \(v\),
the right another length-\(a\) job \(A'\) at \(t\). All weights are one.

On the left, offline can run \(n\) short jobs from \(u\) until
\(u+nb=1\), then \(A\), since \(v<u+b\). If a full schedule ended in a
short job, its start would be at least \(a+(n-1)b=1+t>1+v\). Therefore
\(A\) is last, and uninterrupted short work from \(u\) is compulsory.
On the right, offline runs \(A\) from zero, the short jobs, then
\(A'\) at \(1+t\). The last short job starts at \(1+t-b\le1+u\).
Ending with \(A\) would put its start at or after \(1+t>1\). Ending
with a short job requires \(2a+(n-2)b>1+u\) beforehand. Thus \(A'\) is
last, and the exact predecessor duration \(1+t\) forces \(A\) from zero.
On \((u,v)\) the two required actions conflict, leaving at most \(n\)
of \(n+1\) jobs on some leaf.

\paragraph{Five jobs in Theorem~\ref{w:forks}.}
Choose \(0<\epsilon<1/20\) with \(a=4/5+3\epsilon\le\kappa\), and set
\(b=4/5+2\epsilon,\ c=3/5,\ u=1/5,\ v=4/5+\epsilon,\ t=6/5+2\epsilon\).
Offer \(A=(0,a,x),B=(u,b,1),C=(v,c,1)\), then two copies of
\((t,c,1)\). Here \(0<x<1\), and one D function equals one through
\(b\) and \(x\) thereafter. The stream can stop after each batch.
Offline takes \(A,B,C\), as present, at \(0,a,a+b\), since
\(a\le u+1,\ a+b\le v+1\). On the full leaf it schedules the four
unit weights at \(u,u+b,u+b+c,u+b+2c=t+1\).

Missing \(A\) or \(B\) at the two-job stop gives at most \(1/(1+x)\).
Otherwise \(A\) must precede \(B\), since \(u+b>1\), and its successful
attempt starts by \(u+1-a<v\) and finishes no earlier than \(a>v\).
It is running before \(C\) arrives. Missing \(B\) at the three-job stop
gives at most \((x+1)/(x+2)\). Keeping it requires a successful start
in \([v,u+1]\). As \(u+1<t<v+b\), that attempt is running at the last
reveal. No heavy job has yet completed (\(v+c>t\)). Finishing \(B\)
leaves room for at most one further heavy job, since \(v+b+c>t+1\).
Abandoning it loses \(B\), and \(t+2c>t+1\) permits at most two other
heavy jobs. The full-leaf bound is \((x+2)/4\).
The middle ratio is at most \((x+2)/4\), since \((x+2)^2-4(x+1)=x^2\).
Equating the other two gives \(x=(\sqrt{17}-3)/2\) and
\(\beta=(1+\sqrt{17})/8\).

\paragraph{The unweighted menu in Theorem~\ref{w:forks}.}
For \(\kappa>4/3\) choose \(0<e<\min\{1/39,(\kappa-4/3)/3\}\).
Set \(x/H=1/3-e,\ y=3x/2,\ L/H=4/3+3e\).
Then \(4/13<x/H<1/3\) and \(2-2x/H=4/3+2e<L/H<\kappa\).
These are the F1 conditions in Theorem~\ref{front:fork}. Give each
positive length weight one. The Stop, Early and Late offline scores are
then \(2,5,5\). Missing a job on Stop gives at most \(1/2\). Earning both
fixes the opening attempt on the continuations. Four successes on Early
require the trunk length-\(x\) job throughout the common decision interval,
while four on Late require a length-\(y\) or length-\(L\) job there, as
proved for F1. One continuation therefore gives at most \(3/5\).

\paragraph{Theorem~\ref{w:offers}.}
We use the tight-job recurrence of D\"urr, Je\.z and Thang~\cite[Sec.~5.2, Thm.~3]{durr-jez-thang}. The probes below enforce
the conflicts for positive slack and restarts. For \(1<R<3\sqrt3/2\) put \(w_0=1\),
\(A_{-2}=A_{-1}=0,\ A_i=w_i+A_{i-2},\ w_{i+1}=Rw_i-A_{i-1}\).
Offer only positive weights. While \(w_{i+1}>0\), \(A_{i+1}=Rw_i\)
is the alternate-offer sum. To see that the list terminates, suppose it
continues forever. Then \(w_1=R,\ w_2=R^2-1\), and
\(w_{i+1}=R(w_i-w_{i-2})\) for \(i\ge2\). Ratios \(y_i=w_i/w_{i-1}\)
satisfy \(y_2=R-1/R<y_1\) and \(y_3=R-R/(R^2-1)<y_2\).
The map \(y_{i+1}=R(1-1/(y_iy_{i-1}))\) is increasing in both positive
arguments, so the ratios decrease. Positivity requires \(y_i y_{i-1}>1\),
so their limit \(y\ge1\) solves the recurrence and must exceed one.
Then \(R=y^3/(y^2-1)\), whose derivative has the sign of \(y^2-3\).
Its minimum \(3\sqrt3/2\) contradicts the choice of \(R\).

Fix \(P>2H\) and \(\max(H,P/2)<L<P-H\). Offer job \(i\) at \(iL\)
with length \(P\). Adjacent jobs conflict in either order
(\(L>H,\ P>L+H\)), while alternate jobs fit at release (\(2L>P\)).
Choose \(0<\delta<\min(L-H,P-L-H)\) and probe at \(iL+H+\delta\).
This is before the next release and, for \(i>0\), before the preceding
job's earliest finish. A successful attempt must occupy its probe.
Missing the initial probe permits a zero-reward stop. Taking successive
offers kills all previous jobs with no online completion. Missing offer
\(i+1\) permits a stop with at most \(w_i\) against \(A_{i+1}=Rw_i\).
Taking the final positive offer \(i\) permits a stop with at most \(w_i\)
against \(A_{i-1}\ge Rw_i\). All possibilities are announced prefixes.
For equal lengths set \(P=p\). For D choose \(2H<P\le\kappa H\)
and shorten length \(i\) to \(P-\eta w_i\), with \(\eta>0\) so small
that every length exceeds \(L+H+\delta\). The probes, conflicts and
alternate schedule persist, and one nonincreasing step function realizes
the prices. Let \(R\uparrow3\sqrt3/2\).

\subsection{The value of the paired-batch tree}\label{w:pairproof}

\paragraph{Schedules on the stopping leaves of Theorem~\ref{w:paired}.}
At \(s_i=iT,\ 0\le i\le K\), offer two independent identities of length
\(p_i\) and weight \(w_i\), with nondecreasing prices. Each batch may be
the last. Put \(b=\min p_i,\ P=\max p_i\) and assume
\[
 0<T<b\le P\le H,\qquad 2b>H+T,\qquad (K-1)P\le KT,\qquad H-b<T .
\]
Write \(S_j=\sum_{i=0}^j w_i\), taking \(S_j=0\) for \(j<0\).
The offline values are \(O_0=2w_0,\ O_i=S_{i-2}+2w_i\) for \(i\ge1\).
Indeed, run one job per batch \(0,\ldots,i-2\) consecutively from zero,
and both final jobs at \(s_i,s_i+p_i\). The earlier starts fall between
\(jT\) and \(jP\le jT+H\) because \(K(P-T)\le P\le H\). They finish
before or at \(s_i\), since \((i-1)P\le iT\). In a suffix of batches
\(j,\ldots,i\) with \(a=i-j\ge1\), an \((a+2)\)th start would require
\(s_j+(a+1)b>s_i+H\), as \(2b-H-T+(a-1)(b-T)>0\). The displayed
schedule attains every suffix bound \(a+1\) and both jobs of the terminal
batch. Multiplying suffix counts by the successive nonnegative price
increments (including the base \(w_0\)) proves optimality.

\paragraph{Prices.}
Set \(w_0=1,\ D=2R-1>0,\ v_i=(w_{i-1}-RS_{i-2})/D\).
Use \(w_i=v_i\) while \(v_i>w_{i-1}\). When \(v_i\le w_{i-1}\) set
\(K=i,\ w_K=w_{K-1}\) and stop. Thus \(K\ge2\) as \(v_1=1/D>1\).
For \(1\le i<K\), \(w_{i-1}+w_i=RO_i\), and \(2w_K\le RO_K\).
If the increases continued forever, successive equations would give
\(Dw_i=2Rw_{i-1}-(1+R)w_{i-2}\). For \(q_i=w_i/w_{i-1}>1\),
\[
 q_i-q_{i-1}=-\frac{Dq_{i-1}^2-2Rq_{i-1}+1+R}{Dq_{i-1}} .
\]
The numerator polynomial has positive leading coefficient and
discriminant \(4(1-R-R^2)<0\). The ratios would decrease to a limit
at least one, a root of this polynomial, which is impossible. Thus
\(K\) is finite, with rational prices if \(R\) is rational.

\paragraph{Every branch and the matching algorithm.}
Beating \(R>1/2\) on the opening stop requires completing both jobs.
The earlier successful start is by \(H-p_0<s_1\) and is still running
at \(s_1\). Inductively, if all preceding stops beat \(R\), immediately
before \(s_i\) a batch-\((i-1)\) job is running and online has earned
zero. Retaining it permits at most two jobs on stop \(i\), since it ends no
earlier than \(s_i+b-T\), leaving a third start at or after
\(s_i+2b-T>s_i+H\). Discarding it permits starts only from \(s_i\)
and the third would be at or after \(s_i+2b>s_i+H\).
With at most one current job the two successes together weigh at most
\(w_{i-1}+w_i\). For \(i<K\) an algorithm beating \(R\) must therefore
complete both current jobs. Its earlier successful attempt starts by
\(s_i+H-p_i<s_{i+1}\) and ends after \(s_{i+1}\), continuing the
induction. At \(K\) even two current jobs give at most \(RO_K\).
Conversely, run one job of each batch in order, adding the other job
if batch 0 is alone. Each subsequent arrival precedes the preceding
completion and the batch-\(j\) start is by \(jP\le s_j+H\).
The opening stop is optimal. At intermediate stops the algorithm earns
\(S_i=S_{i-2}+RO_i\ge RO_i\), and at the final stop \(S_K=O_K\) by
the tied prices. This proves the claimed tree value.

\paragraph{Realizing the length promises.}
Normalize \(H=1\). For D choose \(K/(K+1)<P\le\min(\kappa,1)\) and
\((K-1)P/K<T<2P-1\). The interval for \(T\) is nonempty precisely
because \(P>K/(K+1)\). Set \(p_i=P-\epsilon\,\mathrm{rank}(w_i)\),
starting ranks at zero and giving ties the same rank. Small positive
\(\epsilon\) preserves \(2b>1+T,\ T<b\). Since \(K\ge2\) and
\(T>P/2\ge b/2\), also \(1-b<b-T\le T\). The four time inequalities
hold and one D function supplies all prices. Choosing \(P<1\) gives the
same tree with every job strictly shorter than \(H\). For equal lengths,
take \(P=b=1/h\), allowing precisely \(1\le h<1+1/K\) in this
construction. Rescale to the fixed \(H\).
All rational \(R\downarrow\alpha\) are available at \(\kappa=1\) or
\(h=1\), and the D bound extends to \(\kappa\ge1\) by inclusion.

\subsection{Continuous arrivals at one length}\label{w:bproof}

\paragraph{Theorem~\ref{w:equal}.}
Scale \(p=1\) and apply Algorithm~\ref{alg:expiring}.
The following proof also works when each job has at least unit
slack and latest starts are ordered by release.

Take an optimum whose starts are ordered by \((r_j,\ell_j,\mathrm{id}_j)\).
For adjacent reversed jobs \(i,j\) at \(u<v\), the order assumptions
give \(r_j\le r_i\le u<v\le\ell_j\le\ell_i\). Interchanging their
unit slots preserves feasibility and weight. For each offline job \(X\)
starting at \(u\), if it was completed online by \(u\), charge its own
identity. Otherwise online runs some \(J\) on \([t,t+1)\ni u\), since
\(X\) is startable. If \(\ell_X<t+1\), charge \(J\) directly. Job \(X\)
was startable at \(t\), as \(r_X\le\ell_X-1<t\le u\le\ell_X\).
If \(\ell_X\ge t+1\) and \(X=J\), charge \(J\) for itself. In the
remaining case \(X\ne J\) stays startable at \(t+1\), even at equality.
Forward the charge to the job that starts then.

An online job gets at most one charge for itself, one direct charge and
one forwarded charge, since each half-open unit interval contains at most one
offline start. When direct and forwarded charges coexist, the forwarded
job started earlier offline and has no later latest start. Both belong
to the current expiring set. If \(B\) was selected, any single such
charge costs at most \(w_B\), or the two together cost at most \(w_B\)
by line~\ref{alg:expiring:choose}. Its own identity adds at most \(w_B\).
If \(E_1\) was selected, its latest start precedes its completion, so it
has no additional charge for itself. Any offline start of that identity
in its running interval is already direct. Two expiring charges cost at
most \(2w_{E_1}\). A lone forwarded charge is at most
\(w_B<w_{E_1}+w_{E_2}\le2w_{E_1}\), and a lone direct one at most
\(w_{E_1}\). Summation gives \(\OPT\le2\ALG\).

For the converse, fix \(1\le h<2,\ 0<\eta<1\), and an integer \(M\)
with \(1/M<2-h\). Announce one weight-\(\eta\) job at zero. Either stop
there or release two weight-one jobs at \(v=k/M\),
\(1\le k\le\lfloor Mh\rfloor+1\). Never starting the light job gives
zero on the single-job leaf. Otherwise let \(s\in[0,h]\) be its start
there and select \(k=\lfloor Ms\rfloor+1\).
The same start is forced on the continued leaf since \(s<v\le s+1/M\).
The nonpreemptive machine is occupied until \(s+1\), and the second heavy
job could not start before \(s+2>v+h\). Thus online earns at most
\(1+\eta\), while offline takes both at \(v,v+1\). Let \(\eta\downarrow0\).

\paragraph{Two short-window bounds used in Table~\ref{w:overview}.}
For \(0<h<1\) put \(t=(1-h)/2>0\) and keep \(p=1\).
Offer weight 1 at zero and 2 at \(t\), then either weight 2 at \(2t\)
or weight 1 at \(3t\). On the early leaf the only way to earn three
is to run the initial and terminal jobs at \(0,1\): the middle job conflicts
with each, since its latest start is \(1-t\), its earliest finish is \(1+t\),
and the terminal latest start is 1. On the late leaf the only way to earn
three is to run the middle and terminal jobs at \(t,1+t\), since \(1+t\)
is the new terminal latest start. Before \(2t\) these actions conflict.
Some leaf therefore gives at most \(2/3\). For \(1\le h<2\) with
integer releases and \(p=1\), rounding down yields exactly the two
possible integer starts \(r_j,r_j+1\). The online simulation in
Appendix~\ref{w:transfers} therefore transfers the two-slot upper bound
\(1/Q\)~\cite[Sec.~4.1, Thm.~4.2]{chrobak-jawor-sgall-tichy-buffer}.

\paragraph{Theorem~\ref{w:reveals}.}
With \(p=1\) put \(\theta=h-1\in(0,2/3)\).
Offer \(A\) of weight \(a=2-\sqrt2\) at zero, two old jobs of weight one
at \(\epsilon\), and \(C\) of weight \(b=2+2\sqrt2\) at \(c\).
The input may stop after any trunk batch. A final pair, each of weight
\(b\), may arrive at an early or late time \(t_E,t_L\). Choose
\[
\begin{gathered}
 0<\epsilon<\min(\theta,1-\theta,2-3\theta),\\
 \max(\epsilon+\theta,1+\epsilon-\theta)<c<\min(1,2-2\theta),\\
 t_L=2-\theta,\qquad \max(1,c+1-\theta)<t_E<t_L .
\end{gathered}
\]
The bounds on \(\epsilon\) put both lower endpoints for \(c\) below both
upper endpoints. The interval for \(t_E\) is open and nonempty by \(c<1\)
and \(\theta<1\). At \(h=3/2\) one may take
\((\epsilon,c,t_E,t_L)=(1/8,3/4,11/8,3/2)\).

The five offline optima are \(a,2,2+b,3b,a+3b\). The trunk stops
respectively admit \(A\), the two old jobs at \(\epsilon,\epsilon+1\),
and the same two followed by \(C\) at \(\epsilon+2<c+h\).
No more than two or three jobs fit on the latter two stops because
\(\epsilon+h<2\) and \(c+h<3\).
On the early leaf, \(C\) and the final pair fit at \(c,c+1,c+2\) because
\(t_E<t_L<c+1\) and \(c+2<t_E+h<3\). No fourth start fits.
On the late leaf the last start is at most \(t_L+h=3\), so four jobs
require exactly \(0,1,2,3\). These can take \(A,C\) and both final jobs.
Any three weigh at most \(3b\).

If the algorithm runs \(A\) on \([0,1)\) and completes it at \(1\), the early leaf gives at
most \(a+2b\). Otherwise the late leaf admits at most three successes.
If the algorithm misses a weight-\(b\) job there, it earns at most \(1+2b\).
If it takes all three, both final jobs arrive after time 1, so \(C\)
must start in \([c,1]\) to permit three such starts by time 3.
No job could already have completed, since only \(A\) could finish by 1
and doing so would have required running \(A\) on \([0,1)\). Since \(c+1>t_L\), the
algorithm is running \(C\) just before \(t_L\), also on the trunk stop
after \(C\). Both histories include the absence of a release at \(t_E\).
Finishing \(C\) there loses the old jobs (\(c+1>\epsilon+h\)).
Abandoning it from \(t_L\) on allows at most one subsequent start
(\(t_L+1>c+h\)). Thus the three branches respectively give
\[
 \frac{a+2b}{3b}=\frac{1+2b}{a+3b}=\frac{b}{2+b}=\frac1{\sqrt2}.
\]
Conversely, start \(A\) at zero, then \(C\) at 1 if present, else an old
job if present. Take a final job at 2 on either long leaf and another
at 3 on the late leaf, exactly at its latest start. The resulting five
rewards are at least \(a,a+1,a+b,a+2b,a+3b\). Since
\((a+1)/2\ge1/\sqrt2\) and \((a+b)/(2+b)>1/\sqrt2\), the algorithm
attains the tree value. Multiplying these times and lengths by \(H/h\)
restores the prescribed slack.

\subsection{Restricted weights}\label{w:restricted-proof}

This part states and proves Proposition~\ref{w:restricted} for two
algorithms that exploit restrictions on the weights. Fix one variant. For \SegmentReset{} choose \(a>2\) and initialize \(T=1\).
\begin{algorithm}[tbp]
\small\caption{\WeightJump{} and \SegmentReset{}}\label{alg:restricted}
\begin{algorithmic}[1]
\State At each release or completion reset \(T=1\) if \SegmentReset{} just completed a job
\State Choose \(j\) by Algorithm~\ref{alg:weighted}, line~\ref{alg:weighted:choice}. If none, keep the current action and return
\State If idle, start \(j\) and return. Otherwise put \(q=w_j/w_i\) for incumbent \(i\) with finish \(F\)
\State \WeightJump{} switches exactly if \(t+p_j<F\) or \(q>(3+\sqrt{17})/4\)\AlgLine{alg:restricted:jump}
\State \SegmentReset{} switches, marks the switch and resets \(T=1\) if \(q>aT\)
\State \quad Otherwise it sets \(T\gets\max(T,q)\) and switches exactly if \(t+p_j<F\)
\end{algorithmic}
\end{algorithm}

\begingroup
\begin{proposition}\label{w:restricted}
On the empty input both algorithms and \(\OPT\) earn zero.
For nonempty inputs the following guarantees hold.
On \(\Dclass_1\) with at most two distinct weights, \WeightJump{}
guarantees \((5-\sqrt{17})/2\) without knowing their values.
More generally, let \(k\) be the number of weights, and \(v\) the largest
number of jobs in any closed \(H\)-window whose releases and weights
are both strictly increasing. For \(b=\min(v,k-1)\) and \(a>2\),
\SegmentReset{} guarantees
\(\bigl(3-(a-2)/(a^{b+1}-1)\bigr)^{-1}\) whenever \(p_j\le H\)
and shorter jobs are no lighter.
\end{proposition}
Let \(r\) be the larger weight divided by the smaller. The bounds
on \(\OPT/\ALG\) are \(2+(r-1)/(r+1)\) up to the threshold and
\(2+1/(2r)\) above it. At \(r=(3+\sqrt{17})/4\) both expressions
equal \((5+\sqrt{17})/4\).
With at most two release times per closed \(H\)-window, \SegmentReset{}
with \(a=4\) guarantees at least \(63/187\)
(Algorithm~\ref{alg:threshold} below).
\par
\endgroup

Assume the input is nonempty. For either algorithm the first dispatch
starts a chain ending in a completion, so \(\ALG>0\).

\paragraph{Two unknown weights.}
Write \(s=(3+\sqrt{17})/4\) for the threshold on line~\ref{alg:restricted:jump}
of Algorithm~\ref{alg:restricted}.
Let the extreme weights
be \(L,U\) and \(r=U/L\). For \(r\le s\) the algorithm is \SoonerOnly{}.
In its proof (\(m=1\)), let \(n\) count all chains and \(N_z\) the high
chains. The number of high offline jobs is at most
\(2N_z+\min(n-N_z,N_z)\), since each unpaid preceding charge comes from
a low chain and needs a distinct high run. The extra term vanishes for
\(z\le L\). Integrating gives, with \(A=\ALG\),
\(\OPT\le2A+\min(nU-A,A-nL)\le[2+(r-1)/(r+1)]A\), since
the two affine terms coincide at \(n=2A/(U+L)\).

For \(r>s\) a high job immediately displaces a low one. A low job is
never shorter than a high one. Cut each chain where it changes from low
to high. Thereafter earlier-finish switches preserve the weight level.
As in Appendix~\ref{w:charging}, each segment has one possible ordinary
charge, and each completion one possible identity charge. Every ordinary
charge to a low segment is low since a startable high job would be
running. A low completion pays at most \(2L\). A high-service run starts when the machine starts serving a high job
and ends when it starts serving a low job or becomes idle for positive
time. A run completing \(k\) high jobs contains \(k\) high segments.
They pay at most \(2kU\), plus at most \(L\) for an interrupted low
segment at the start of the run. For \(k\ge2\) this is bounded by
\(2kU+kL/2\). For \(k=1\) with such an interruption at \(t\), before
\(t\) the machine was low, and every high job startable during the high
segment must have arrived at or after \(t\). The segment ends by \(t+H\).
Every such unfinished high job would still be startable there and force
another high completion. Thus among the at most three charges only one
can be high, the identity that completed. The cost is at most
\(U+2L\le2U+L/2\), since \(r>s>3/2\). Runs starting without an
interruption have no extra cost. The factor is at most \(2+1/(2r)\)
for \(r>s\). The increasing and decreasing bounds coincide at
\(2s^2-3s-1=0\), giving the stated guarantee.

\paragraph{Increases within one window.}
\begin{algorithm}[tbp]
\small\caption{\SegmentReset{}: threshold update}\label{alg:threshold}
\begin{algorithmic}[1]
\State Initialize \(T=1\) once. Reset it to \(1\) on completion before dispatch
\State Choose \(j\) by Algorithm~\ref{alg:weighted}, line~\ref{alg:weighted:choice}
\State If idle, start \(j\) if present and return
\State If busy without a candidate, keep the incumbent and \(T\), then return
\State Compute \(q=w_j/w_i\) with the incumbent \(i\) before any switch
\State If \(q>aT\), switch to \(j\), reset \(T=1\), and mark the switch\AlgLine{alg:threshold:mark}
\State Otherwise set \(T\gets\max(T,q)\) and switch exactly if \(t+p_j<F\)
\end{algorithmic}
\end{algorithm}

Cut busy time at completions and at the marked switches
on line~\ref{alg:threshold:mark}.
In each segment running weight never falls and the projected finish
never increases, so the duration is at most \(H\). After each event any
startable waiting weight is at most \(T\) times the running weight.
Without a new release the queue can only shrink and the denominator
can only increase. Each strict increase in \(T\) therefore has a newly
released numerator. The successive ratios rise strictly and denominators
weakly rise, so the numerator weights strictly increase from above the
initial running weight, at distinct release times in one \(H\)-window.
There are at most \(b\) increases, each by a factor at most \(a\).
The maximum threshold \(T_*\) on the input satisfies \(T_*\le a^b\).

For segment \(i\) let \(W_i,T_i\) denote its terminal weight and peak
threshold, \(x_i\) its ordinary charge (or zero). The ordinary and
identity charging of Appendix~\ref{w:charging} applies. In particular
\(x_i\le T_iW_i\). If \(x_i>W_i\), its job arrived after the segment
began, since its starting choice dominated all startable weights.
At the segment end, at most \(H\) later, the job is unfinished and
startable, so the next segment starts immediately with weight at least
\(x_i\). Hence \((x_i-W_i)_+\le(1-1/T_i)W_{i+1}\), with zero excess
on the final segment. Put \(S=\sum W_i,\ D=S-\ALG\) and
\(G=W_1+\sum_{i\ge2}W_i/T_{i-1}\). Summing gives \(\sum x_i\le2S-G\).
Exactly the segments ending at marks contribute \(D\) to \(S\).
Each one's successor weighs more than \(aT_iW_i\), so \(G\ge aD\).
Also \(G\ge S/T_*\). Adding the identity charges, at most \(\ALG\),
and writing \(z=D/\ALG\), gives
\[
 \frac{\OPT}{\ALG}\le3+2z-\max\{az,(1+z)/T_*\}
 \le 3-\frac{a-2}{aT_*-1}
 \le 3-\frac{a-2}{a^{b+1}-1}.
\]
The two affine branches attain their joint maximum at
\(z=1/(aT_*-1)\), since \(2-a<0\) and \(2-1/T_*>0\).

%% file: main.bbl
\begin{thebibliography}{12}
\providecommand{\natexlab}[1]{#1}
\providecommand{\url}[1]{\texttt{#1}}
\expandafter\ifx\csname urlstyle\endcsname\relax
  \providecommand{\doi}[1]{doi: #1}\else
  \providecommand{\doi}{doi: \begingroup \urlstyle{rm}\Url}\fi

\bibitem[B{\"o}hm et~al.(2022)B{\"o}hm, Megow, and
  Schl{\"o}ter]{bohm-megow-schloter}
Martin B{\"o}hm, Nicole Megow, and Jens Schl{\"o}ter.
\newblock Throughput scheduling with equal additive laxity.
\newblock \emph{Operations Research Letters}, 50\penalty0 (5):\penalty0
  463--469, 2022.
\newblock \doi{10.1016/j.orl.2022.06.007}.

\bibitem[Borodin et~al.(2026)Borodin, He, and Mottu]{borodin-he-mottu}
Allan Borodin, Changdao He, and Nadim Mottu.
\newblock Revisiting real-time interval and throughput maximization, 2026.
\newblock URL \url{https://arxiv.org/abs/2607.16163v3}.
\newblock arXiv:2607.16163v3, revised December 7, 2026.

\bibitem[Canetti and Irani(1998)]{canetti-irani}
Ran Canetti and Sandy Irani.
\newblock Bounding the power of preemption in randomized scheduling.
\newblock \emph{SIAM Journal on Computing}, 27\penalty0 (4):\penalty0
  993--1015, 1998.
\newblock \doi{10.1137/S0097539795283292}.

\bibitem[Chrobak et~al.(2007{\natexlab{a}})Chrobak, Jawor, Sgall, and
  Tich{\'y}]{chrobak-jawor-sgall-tichy}
Marek Chrobak, Wojciech Jawor, Ji{\v r}{\'i} Sgall, and Tom{\'a}{\v s}
  Tich{\'y}.
\newblock Online scheduling of equal-length jobs: Randomization and restarts
  help.
\newblock \emph{SIAM Journal on Computing}, 36\penalty0 (6):\penalty0
  1709--1728, 2007{\natexlab{a}}.
\newblock \doi{10.1137/S0097539704446608}.

\bibitem[Chrobak et~al.(2007{\natexlab{b}})Chrobak, Jawor, Sgall, and
  Tich{\'y}]{chrobak-jawor-sgall-tichy-buffer}
Marek Chrobak, Wojciech Jawor, Ji{\v r}{\'i} Sgall, and Tom{\'a}{\v s}
  Tich{\'y}.
\newblock Improved online algorithms for buffer management in {QoS} switches.
\newblock \emph{ACM Transactions on Algorithms}, 3\penalty0 (4),
  2007{\natexlab{b}}.
\newblock \doi{10.1145/1290672.1290687}.
\newblock Article 50.

\bibitem[D{\"u}rr et~al.(2012)D{\"u}rr, Je{\.z}, and Thang]{durr-jez-thang}
Christoph D{\"u}rr, {\L}ukasz Je{\.z}, and Nguyen~Kim Thang.
\newblock Online scheduling of bounded length jobs to maximize throughput.
\newblock \emph{Journal of Scheduling}, 15\penalty0 (5):\penalty0 653--664,
  2012.
\newblock \doi{10.1007/s10951-011-0233-1}.

\bibitem[Fung(2014)]{fung-penalties}
Stanley P.~Y. Fung.
\newblock Online scheduling with preemption or non-completion penalties.
\newblock \emph{Journal of Scheduling}, 17\penalty0 (2):\penalty0 173--183,
  2014.
\newblock \doi{10.1007/s10951-013-0321-5}.

\bibitem[Fung et~al.(2005)Fung, Chin, and Poon]{fung-chin-poon}
Stanley P.~Y. Fung, Francis Y.~L. Chin, and Chung~Keung Poon.
\newblock Laxity helps in broadcast scheduling.
\newblock In \emph{Theoretical Computer Science (ICTCS 2005)}, volume 3701 of
  \emph{Lecture Notes in Computer Science}, pages 251--264. Springer, 2005.
\newblock \doi{10.1007/11560586_21}.

\bibitem[Goldwasser(2003)]{goldwasser-patience}
Michael~H. Goldwasser.
\newblock Patience is a virtue: The effect of slack on competitiveness for
  admission control.
\newblock \emph{Journal of Scheduling}, 6\penalty0 (2):\penalty0 183--211,
  2003.
\newblock \doi{10.1023/A:1022994010777}.
\newblock URL \url{https://cs.slu.edu/~goldwasser/publications/JOS2003a.pdf}.

\bibitem[Hajek(2001)]{hajek-packets}
Bruce Hajek.
\newblock On the competitiveness of on-line scheduling of unit-length packets
  with hard deadlines in slotted time.
\newblock In \emph{Proceedings of the 35th Annual Conference on Information
  Sciences and Systems}, 2001.
\newblock URL \url{https://hajek.ece.illinois.edu/Papers/Hajek01_OL.pdf}.
\newblock Author's copy, Section~III.

\bibitem[Hoogeveen et~al.(2000)Hoogeveen, Potts, and
  Woeginger]{hoogeveen-potts-woeginger}
Han Hoogeveen, Chris~N. Potts, and Gerhard~J. Woeginger.
\newblock On-line scheduling on a single machine: maximizing the number of
  early jobs.
\newblock \emph{Operations Research Letters}, 27\penalty0 (5):\penalty0
  193--197, 2000.
\newblock \doi{10.1016/S0167-6377(00)00061-4}.

\bibitem[Woeginger(1994)]{woeginger-intervals}
Gerhard~J. Woeginger.
\newblock On-line scheduling of jobs with fixed start and end times.
\newblock \emph{Theoretical Computer Science}, 130\penalty0 (1):\penalty0
  5--16, 1994.
\newblock \doi{10.1016/0304-3975(94)90150-3}.

\end{thebibliography}
